\documentclass[aps,prd,twocolumn,superscriptaddress,nofootinbib]{revtex4-2} 
\usepackage{amsmath,amssymb,amsfonts}
\usepackage{graphicx}
\usepackage{hyperref}
\usepackage{orcidlink} 
\usepackage{booktabs} 
\usepackage{placeins}
\usepackage{xcolor}

\definecolor{revisionblue}{RGB}{0,70,180}

\AtBeginDocument{%
    \colorlet{red}{black}%
    \colorlet{blue}{black}%
}

\begin{document}

\title{Kaluza–Klein-inspired framework with an environment-dependent vector graviton mass}

\author{Abdelrahman Yasser \orcidlink{0009-0005-9672-4744}}
\email{ayasser@sci.cu.edu.eg}
\affiliation{Department of Physics, Faculty of Science, Cairo University, Giza 12613, Egypt}

\author{Nader Inan \orcidlink{0000-0003-1949-0057}}
\email{ninan@ucmerced.edu}
\affiliation{Clovis Community College, 10309 N. Willow, Fresno, CA 93730, USA}
\affiliation{Department of Physics, California State University Fresno, Fresno, CA 93740-8031, USA}
\affiliation{University of California, Merced, School of Natural Sciences, P.O. Box 2039, Merced, CA 95344, USA}

\author{Kimet Jusufi \orcidlink{0000-0003-0527-4177}}
\email{kimet.jusufi@unite.edu.mk}
\affiliation{Physics Department, University of Tetova, Ilinden Street nn, 1200, Tetovo, North Macedonia}

\author{Emmanuele Battista \orcidlink{0000-0001-5361-7109}}
\email{ebattista@lnf.infn.it}
\affiliation{Istituto Nazionale di Fisica Nucleare, Laboratori Nazionali di Frascati, 00044 Frascati, Italy}

\author{Sebastian Bahamonde \orcidlink{0000-0001-6235-120X}}
\email{Sbahamondebeltran@gmail.com}
\affiliation{Cosmology, Gravity, and Astroparticle Physics Group, Center for Theoretical Physics of the Universe, Institute for Basic Science (IBS), Daejeon, 34126, Korea}

\author{A. Y. Ellithi \orcidlink{0000-0001-7070-5637}}
\email{aliellithi@cu.edu.eg}
\affiliation{Department of Physics, Faculty of Science, Cairo University, Giza 12613, Egypt}

\author{M. Abolmahassen
\orcidlink{00009-0008-9888-900X}}
\email{mfarrag@sci.cu.edu.eg}
\affiliation{Department of Physics, Faculty of Science, Cairo University, Giza 12613, Egypt}

\begin{abstract}
We present a Kaluza--Klein-inspired phenomenological framework containing an environment-dependent massive spin--1 gravitational mode. Its magnetic dependence is encoded by a quasistatic condensate-response coefficient $\Xi_B(\mathcal E)$, rather than by a Wilson coefficient extrapolated to muon energies. We derive the leading tensor and massless unscreened-scalar reference fluxes and adopt a harmonic-by-harmonic phenomenological Proca-luminosity ansatz, with an independent normalization $C_V$, for the vector channel. The compact-binary calculation is performed in a vector-dominated reference limit that assumes a universal effective vector charge and a negligible neutron-star scalar charge.
An unsuppressed extrapolation of the Fermilab magnetic response to the local pulsar environment would make the vector both short ranged relative to the orbit and kinematically inaccessible at the relevant harmonics. For $B_{\rm EM}\simeq1\,\mu\mathrm{G}$, the radiative light branch requires approximately $\mathcal R_B(\mathcal E_{\rm DP})\lesssim2\times10^{-12}$ at the dominant harmonics. The 16-year timing result for PSR J0737--3039A/B therefore yields only the benchmark $1\sigma$ sensitivity $\alpha_B\lesssim7.8\times10^{-5}$ for the normalization choice $C_V=1$ and the fully active limit $\mathcal R_V=1$. This conditional result additionally requires $n\hbar\Omega>m_{v,\rm DP}c^2$, $\lambda_{\rm DP}\gg a$, and $k_nL_m\gg1$ for every contributing harmonic. Independently, the 2025 muon anomalous-magnetic-moment comparison constrains the net physical coupling $g_\mu^{\rm phys}=g_\mu^Y-\epsilon e$. In the light-vector regime $m_v\ll m_\mu$, the result is insensitive to the illustrative Fermilab mass calibration $m_{v,\rm F}\sim10^{-2}\,\mathrm{eV}$ and gives the deliberately conservative phenomenological ceiling $|g_\mu^{\rm phys}|\lesssim4.4\times10^{-4}$. In stellar matter, thermal restoration occurs only where $c_TT^2>\mu_\phi^2+\Xi_B(\mathcal E)B_{\rm EM}^2/2$. Our SN1987A mean-free-path estimate gives $g_\mu^{\rm crit}\simeq4.1\times10^{-5}$ as an order-of-magnitude opacity crossover, rather than an exclusion bound. Core trapping does not imply vanishing exotic luminosity without a photospheric transport calculation. The reported results are therefore conditional phenomenological limits, and a globally viable parameter point requires a joint analysis of environmental profiles, compact-object charges, kinetic mixing, stellar transport, and laboratory and fifth-force constraints.

\end{abstract}
\maketitle
\section{Introduction}

The current era of observational physics is defined by unprecedented precision, seamlessly
spanning the macroscopic scales of gravitational-wave (GW) astronomy to the microscopic
realm of quantum observables. On the macroscopic front, the direct detection of
gravitational waves has transformed gravitational physics into a firmly established
observational science. Since the first observation of a binary black-hole merger by the
LIGO Scientific Collaboration in 2015~\cite{Abbott2016}, subsequent detections by the
global LIGO--Virgo--KAGRA network have established GWs as a robust probe of strong-field
and highly dynamical gravitational phenomena~\cite{PhysRevLett.116.221101, GWTC1_2019,
GWTC2_2021, PhysRevD.112.084080}. Looking beyond the current generation, future
observatories promise to dramatically expand this scientific reach. The space-based Laser
Interferometer Space Antenna (LISA) will open the millihertz frequency
band~\cite{LISAcollaboration2017}, while third-generation ground-based detectors such as
the Einstein Telescope (ET) and Cosmic Explorer (CE) will extend sensitivity by more than
an order of magnitude~\cite{Blanchet2014, Punturo2010, Berti:2015itd}.

This rapid experimental progress elevates gravitational waves to a uniquely powerful tool
for probing fundamental physics and deviations from General Relativity (GR). Such
deviations may manifest through several generic signatures: the existence of additional
polarization modes~\cite{Eardley:1973zz, Nishizawa2009}, modified propagation effects, the
presence of massive graviton modes~\cite{Finn2002, Goldhaber1974, deRham2014,
Jusufi:2024aop, Inan2024, Cembranos:2026v1}, or modifications in the generation of
gravitational radiation~\cite{Blanchet2014, Liu2022_HigherDimGW}. Consequently, extensive
studies have explored gravitational waves in modified gravity, devoting significant
attention to scalar-tensor and vector-tensor theories~\cite{Trestini:2025st, Wagle2019, Lu2020, Moretti2019, Bernard:2022noq, Dong2024}, geometrical
modifications involving torsion~\cite{DeFalco:2024, Battista:2023nbody, Bamba2013,
Bahamonde2021, Battista_2022}, and Lorentz-violating frameworks~\cite{Gong2018_Horava,
Liang2022, Nojiri2020}.

Motivated by this broad landscape, we extend this line of research to theories involving
extra spatial dimensions, which provide a particularly compelling and geometrically
motivated framework. Originally introduced by Kaluza and Klein~\cite{Kaluza1921,
Klein1926}, these theories unify gravity with additional fields through higher-dimensional
spacetime geometry. Upon compactification, the higher-dimensional metric decomposes into a
four-dimensional tensor field, a vector field, a scalar field, and an infinite tower of
massive excitations~\cite{Overduin_1997, Appelquist1987, Jusufi2025KK}. Related quantum signatures of the additional spin-0 and spin-1 KK gravitational sectors have also been investigated through the gravitational Aharonov--Bohm effect, where the corresponding Yukawa-modified potential induces characteristic phase and energy-level shifts~\cite{Jusufi2025AharonovBohm}.

The theoretical necessity of deriving these lower-spin fields from a higher-dimensional
geometric framework, rather than introducing them as ad-hoc 4D modifications, cannot be
overstated. Historically, attempting to formulate alternative gravitational theories
relying on purely 4D scalar (spin-0) or vector (spin-1) mediators encountered severe
physical pathologies. For instance, a purely scalar gravity, such as Nordstr\"om's
model~\cite{Nordstrom:1913}, inherently fails to couple to the traceless energy-momentum
tensor of electromagnetism, predicting zero deflection for photons---a conclusion
decisively falsified by observations~\cite{Dyson:1920cwa, Will2014}. Conversely, a
healthy spin-1 field with like-sign charges mediates a repulsive force; turning it into a
universal attractive mediator by reversing the kinetic sign would introduce a
ghost~\cite{Fierz:1939ix,Weinberg:1964ew}. The
KK zero-mode vector avoids such a wrong-sign construction because its kinetic term
descends from the higher-dimensional metric. Its direct coupling to ordinary matter,
however, is not fixed by the pure-gravity reduction and is introduced below as an explicit
phenomenological assumption of the four-dimensional effective model.

Recent developments have highlighted the potential relevance of massive gravitational
degrees of freedom. In a recent study~\cite{Inan2024}, dark energy was modeled as a
superconducting-like medium in which gravitons acquire an effective mass through their
interaction with the background. In this work, we complete this analogy using
Kaluza-Klein gravity, focusing on the spin-1 vector graviton. Through a cosmic Higgs-like
mechanism driven by the dark energy scalar field, the $U(1)$ gauge symmetry is
spontaneously broken, rendering the vector mode massive.
{\color{blue}At the field level this construction contains two transverse and one
longitudinal Proca polarizations and a Yukawa-modified conservative interaction.  Their
presence does not by itself determine an interferometer antenna pattern: a detector-level
claim requires the direct force on the detector components to be derived separately.}

Simultaneously, the microscopic realm of quantum physics provides an equally rigorous
testing ground for this framework. For decades, the muon anomalous magnetic moment,
$a_\mu = (g-2)_\mu/2$, stood as a compelling hint for beyond the Standard Model (BSM)
physics~\cite{Muong-2:2006rrc, Aoyama:2020ynm}. However, the landscape shifted
dramatically with the convergence between the updated Lattice QCD calculations by the
Theory Initiative (WP25)~\cite{Aliberti:2025WP25} and the final precision results from the
Fermilab Muon $g-2$ experiment~\cite{Aguillard:2025FinalGm2}. These developments have
practically eliminated the long-standing tension. With the Standard Model and experimental
measurements now consistent, $a_\mu$ no longer acts as an anomaly to be resolved, but
rather as a stringent precision laboratory. Any viable framework must now remain
compatible with these tight bounds, as well as the severe constraints from the electron
magnetic moment~\cite{Parker:2018vye, Morel:2020dww}.

{\color{blue}
Crucially, the effective mass of the KK vector is determined by the local environment.  We
describe its low-frequency magnetic dependence through a constitutive coefficient
$\Xi_B(\mathcal E)$ multiplying the physical electromagnetic background.  This is a
quasistatic phenomenological response, not a Wilson coefficient assumed valid at the muon
energy scale.  A microscopic kinetic-mixing completion would introduce additional
electromagnetic-current couplings and would have to satisfy electron, nucleon, stellar,
laboratory-force, and fifth-force limits jointly.  No numerical kinetic-mixing benchmark is
part of the quantitative model used here.

The 1.45~T Fermilab configuration calibrates a reference response with
$m_{v,\rm F}=10^{-2}$~eV, but this amplification is neither needed to obtain the muon
$(g-2)$ ceiling nor sufficient to evade other light-vector constraints.  In stellar
environments, temperature restores the symmetry only when it dominates both the bare and
magnetic terms.
In the Double Pulsar, $B_{\rm EM}=0$ is only a reference idealization.
Even a conservative microgauss-scale local field would make an
unsuppressed continuation of the Fermilab response too massive for the
relevant orbital harmonics; the physical conclusion requires the actual
profiles $B_{\rm EM}(x)$, $T(x)$, and $\mathcal{R}_B[\mathcal{E}(x)]$. The pulsar result is therefore restricted to a
response-suppressed or thermally restored light branch.}

The primary motivation of this paper is to broadly explore the multi-scale phenomenology
of an environment-dependent vector graviton with mass $m_v(B,T)$. We confront this
framework with two extreme physical regimes---the quantum vacuum (muon $g-2$) and
compact-binary dynamics---treating the effective couplings in each sector as complementary
phenomenological parameters. Throughout this work, we treat the macroscopic effective
coupling $\alpha_B$ and the microscopic muonic coupling $g_\mu$ as independent
phenomenological parameters within their respective low-energy regimes; deriving a unified
relation between them from a complete 5D top-down construction is left for future work.

{\color{blue}
The remainder of this paper is organized as follows. Section II outlines the KK reduction,
the complete scalar content, and the quasistatic response defining $m_v(\mathcal E)$.
Section III derives the reference tensor, vector, and scalar fluxes and distinguishes field
polarizations from detector observability. Section IV gives the conservative Yukawa dynamics
and the harmonic massive-vector radiation ansatz. Section V uses the measured Double-Pulsar
environment to define the conditional light, long-range branch and quotes its sensitivity to
$\alpha_B$; no universal $(\alpha_B,\lambda)$ exclusion plot is inferred. Section VI presents
spin-1 propagation kinematics without importing a spin-2 graviton-mass limit. Section VII
computes the one-loop muon result and states the accompanying electron, hadron, and force
consistency requirements. Section VIII gives conditional stellar-production and SN1987A
mean-free-path estimates rather than a complete cooling exclusion. Section IX summarizes
the resulting restricted phenomenological limits.}

\begin{table*}[t]
\centering
\small
\caption{
\label{tab:nomenclature}
Summary of the principal fields, couplings, and environmental parameters used in the KK-inspired framework.
}
\renewcommand{\arraystretch}{1.10}
\setlength{\tabcolsep}{4pt}
\begin{tabular}{@{}p{0.20\textwidth}p{0.74\textwidth}@{}}
\toprule
\textbf{Symbol} & \textbf{Description} \\
\midrule

$\alpha_B$
&
Macroscopic vector coupling in the conditional compact-binary sector
\\

\textcolor{blue}{$C_V$}
&
\textcolor{blue}{Independent order-unity normalization of the phenomenological Proca-luminosity ansatz}
\\

\textcolor{blue}{$g_\mu^Y,\ g_\mu^{\rm phys}$}
&
\textcolor{blue}{Yukawa-aligned and net physical vector--muon couplings, with
$g_\mu^{\rm phys}=g_\mu^Y-\epsilon e$}
\\

\textcolor{blue}{$g_f^Y,\ g_f^{\rm phys}$}
&
\textcolor{blue}{Yukawa-aligned and net physical vector couplings to a fermion $f$}
\\

\textcolor{blue}{$m_v(B_{\rm EM},T;\mathcal E)$}
&
\textcolor{blue}{Local environment-dependent vector mass}
\\

\textcolor{blue}{$g,\ \lambda_\phi,\ v,\ r_g$}
&
\textcolor{blue}{Dark-sector gauge coupling, scalar self-coupling, local VEV, and
$r_g=g/\sqrt{\lambda_\phi}$}
\\

\textcolor{red}{$\phi,\ \varphi$}
&
\textcolor{red}{Jordan-frame geometric radion and canonically normalized Einstein-frame radion}
\\

\textcolor{blue}{$\tilde\phi,\ h,\ m_h$}
&
\textcolor{blue}{Complex symmetry-breaking field, physical radial fluctuation, and its mass}
\\

\textcolor{red}{$U_{\rm ch},\ V_0$}
&
\textcolor{red}{Jordan-frame stabilization potential and its Einstein-frame counterpart}
\\

$c_T$
&
Thermal coefficient entering the local restoration condition
\\

\textcolor{blue}{$\Xi_B(\mathcal E),\ \Xi_{B,F}$}
&
\textcolor{blue}{Local quasistatic magnetic-response coefficient and its Fermilab calibration}
\\

\textcolor{blue}{$\mathcal R_B(\mathcal E)$}
&
\textcolor{blue}{Environmental response ratio
$\mathcal R_B(\mathcal E)=\Xi_B(\mathcal E)/\Xi_{B,F}$}
\\

\textcolor{blue}{$\xi,\ \epsilon$}
&
\textcolor{blue}{Illustrative microscopic response coefficient and kinetic-mixing parameter; when that decomposition is adopted,
$\Xi_{B,F}=\xi\epsilon^2$}
\\

\textcolor{blue}{$\mu_\phi$}
&
\textcolor{blue}{Bare symmetry-breaking mass parameter in the complex-scalar potential}
\\

\textcolor{blue}{$\mu(B,T),\ \lambda$}
&
\textcolor{blue}{Vector inverse-Compton-length parameter
$\mu=m_vc/\hbar$ and local Yukawa range $\lambda=1/\mu$}
\\

\textcolor{red}{$\alpha,\ \beta,\ \alpha_\varphi$}
&
\textcolor{red}{Unscreened scalar-force strength, conformal strength, and
$\alpha_\varphi=d\ln A/d\varphi$}
\\

\textcolor{red}{$L_m,\ k_n$}
&
\textcolor{red}{Environmental mass-gradient length and local wavenumber of the $n$th harmonic}
\\

$\lambda_{\rm GW}$
&
Gravitational-radiation wavelength defining the near zone
\\

{\color{blue}$G_T,G_{\rm bin}$}
&
{\color{blue}Tensor-radiation coupling and timing-calibrated baseline; in the vector-dominated reference branch, $G_T=G_{\rm bin}$}
\\

{\color{blue}$G_{\rm orb},G_{\rm LR}$}
&
{\color{blue}Conservative orbital coupling and its conditional long-range limit, $G_{\rm LR}=G_{\rm bin}(1-\alpha_B)$}
\\

$G_*,G_{\rm obs}$
&
Radion-dependent and unscreened-reference gravitational couplings
\\

\textcolor{blue}{$B_{\rm EM},\ T,\ \mathcal E$}
&
\textcolor{blue}{Physical local magnetic field, temperature, and environmental state}
\\

$P_b,\ \dot P_b$
&
Orbital period and its time derivative
\\

$R_{\rm KK}$
&
Conditional timing ratio
$(\dot P_b)_{\rm KK}/(\dot P_b)_{\rm GR}$
\\

\textcolor{blue}{$\mathcal R_V(e,\mu c/\Omega)$}
&
\textcolor{blue}{Harmonic massive-vector luminosity ratio for an eccentric binary}
\\

$\Theta(x)$
&
Harmonic radiation-threshold function
\\

$\lambda_{\rm mfp}$
&
Mean-free-path transport diagnostic in the SN1987A estimate
\\

\bottomrule
\end{tabular}
\end{table*}
\section{Theoretical Framework and Kaluza--Klein Gravity}

In this section, we establish the theoretical framework underlying our model within the Kaluza--Klein (KK) formalism. The central idea is that compactified extra dimensions naturally give rise to additional gravitational degrees of freedom beyond the massless spin-2 graviton of general relativity. These include a scalar mode associated with the compactification radius and a vector mode originating from the off-diagonal components of the higher-dimensional metric. 

Crucially, we demonstrate that this gravitational vector mode---while maintaining its geometric origin---can acquire a dynamic, environment-dependent mass. Through a cosmic symmetry-breaking mechanism driven by a dark energy background scalar field, the $U(1)$ gauge symmetry is broken. Unlike standard static mass mechanisms, the acquired mass in our framework is intrinsically regulated by local macroscopic variables: ambient magnetic fields ($B$) and temperature gradients ($T$).

Following Refs.~\cite{Jusufi2025KK, Overduin_1997}, we begin with the
five-dimensional pure-gravity action. After reducing its zero-mode sector, we append an
additional four-dimensional complex scalar sector responsible for the phenomenological
mass-generation mechanism.

\subsection{Five-Dimensional Action and the Effective Potential}

The pure-gravity action in five-dimensional KK theory is \cite{Jusufi2025KK, Overduin_1997}
\begin{equation}
\tilde{S}_{\rm grav}=\int\frac{1}{ \tilde{\kappa}^2} \tilde{R}\sqrt{-\tilde{g}}\, d^5x,
\label{5D_Action}
\end{equation}
where $\tilde{\kappa}=\sqrt{\frac{16 \pi \tilde{G}}{c^4}}$ with $\tilde{G}$ being the Newton constant in five-dimensional spacetime, $\tilde{R}=\tilde{g}_{AB} \tilde{R}^{AB}$ is the five-dimensional Ricci scalar, while indices $A, B$ run over the five dimensions $0, 1, 2, 3, 4$. The KK gravity theory can be parameterized in terms of a 4D spacetime geometry $g_{\mu\nu}$, a real scalar radion field $\phi$, and a gauge vector field $A_{\mu}$:
\begin{equation}
  \tilde{g}_{AB} = \begin{pmatrix}
g_{\mu\nu} + \kappa^2 \phi^2 A_\mu A_\nu & \kappa \phi^2 A_\mu \\[2mm]
\kappa \phi^2 A_\nu & \phi^2
\end{pmatrix},
\end{equation}
where $\kappa = \sqrt{\frac{16\pi G}{c^4}}$, and the vector potential $A_\mu$ has been scaled by $\kappa$ in order to obtain the canonical kinetic term in the four-dimensional action below.

To obtain the specific 4D action, we assume the extra dimension is compactified on a circle $S^1$ and impose the cylinder condition $\partial_{5} \tilde{g}_{AB} = 0$. Upon dimensional reduction, the gravitational sector yields:
\begin{equation}
\label{eq:action}
\begin{split}
S_{\mathrm{4D}} &= \int d^4 x \sqrt{-g} \left[ \frac{R \phi}{\kappa^2}
- \frac{1}{4} \phi^3 F_{\mu \nu} F^{\mu \nu}\right]
+ S_{\mathrm{matter}}^{(4)} \, ,
\end{split}
\end{equation}
where $F_{\mu\nu}=\partial_{\mu}A_{\nu}-\partial_{\nu}A_{\mu}$. The action is presented here in the Jordan frame \cite{jordan1955schwerkraft}. Up to a boundary term, the metric ansatz above gives the standard Brans--Dicke form with
\begin{equation}
\omega_{\rm BD}=0,
\label{eq:KK-BD-parameter}
\end{equation}
and hence no explicit Jordan-frame radion kinetic term. This point fixes the radion normalizations used below.

To model the environmental dependence, we append the four-dimensional action
\begin{equation}
 S_{\mathrm{matter}}^{(4)}=\int d^4 x \sqrt{-g} \left[ - (D_\mu \tilde{\phi})^\dagger (D^\mu \tilde{\phi})
- V_{\text{eff}}(\tilde{\phi}, B, T) \right],
\end{equation}
where $D_\mu = \partial_\mu-i g A_\mu$. The complex field $\tilde\phi$ is
an additional four-dimensional field that is phenomenologically charged under the
effective $U(1)$; it is not the $y$-independent zero mode of a five-dimensional scalar.
Indeed, in standard KK theory a $y$-independent scalar zero mode carries no compact
momentum and is neutral under $A_\mu$. The charge $g$ and the environmental interactions
below are therefore assumptions of the four-dimensional EFT rather than automatic
consequences of the pure-gravity reduction.

The core of our mechanism is the effective potential $V_{\text{eff}}$, which includes both thermal corrections and geometric couplings \cite{Linde:1978px, Arnold:1992rz}:
{\color{blue}
\begin{equation}
  V_{\text{eff}}(\tilde{\phi}, B, T)
  =
  -\mu_\phi^2 |\tilde{\phi}|^2
  + c_T T^2 |\tilde{\phi}|^2
  - \frac{\xi}{2} B^2 |\tilde{\phi}|^2
  + \lambda_\phi |\tilde{\phi}|^4 \,.
  \label{eq:veff-kk}
\end{equation}
}
Here, \textcolor{blue}{$\mu_\phi^2>0$} provides the bare mass parameter for baseline symmetry breaking, $\lambda_\phi>0$ is the self-coupling constant, and $c_TT^2$ is the standard finite-temperature correction \cite{Dolan:1974st, Weinberg:1974hy, Kapusta:2006}.

{\color{blue}
For applications involving a physical electromagnetic background, we separate the observable quasistatic magnetic response from any particular microscopic decomposition. We define
\begin{equation}
\begin{aligned}
\mathcal{R}_B(\mathcal{E})
&\equiv
\frac{\Xi_B(\mathcal{E})}{\Xi_{B,F}},
&
\mathcal{R}_B(\mathcal{E}_F)&=1,
\\
\Xi_B(\mathcal{E})
&=
\Xi_{B,F}\mathcal{R}_B(\mathcal{E}),
\end{aligned}
\label{eq:magnetic-response-definition}
\end{equation}
where $\mathcal{E}$ denotes the local environment, $\mathcal{E}_F$ denotes the Fermilab reference environment, and $\Xi_{B,F}$ is the response coefficient calibrated there. The physical-background form of the effective potential is consequently
\begin{equation}
\begin{aligned}
V_{\mathrm{eff}}
(\tilde{\phi},B_{\rm EM},T;\mathcal{E})
={}&
-\mu_\phi^2|\tilde{\phi}|^2
+c_TT^2|\tilde{\phi}|^2
\\
&-
\frac{\Xi_B(\mathcal{E})}{2}
B_{\rm EM}^2|\tilde{\phi}|^2
+\lambda_\phi|\tilde{\phi}|^4 \,.
\end{aligned}
\label{eq:veff}
\end{equation}
Thus $\Xi_B(\mathcal{E})$, rather than $\xi$ or $\epsilon$ separately, is the phenomenological coefficient that controls the response to the physical electromagnetic field.
}

{\color{red}
In the present phenomenological treatment, $c_T$ is a plasma-dependent effective coefficient, whereas $\mu_\phi$, $g$, and $\lambda_\phi$ are independent low-energy parameters. The vacuum relation
$m_{v,0}=g\mu_\phi/\sqrt{\lambda_\phi}$ constrains only the combination
$g\mu_\phi/\sqrt{\lambda_\phi}$; for a specified value of $\mu_\phi$, it fixes only the ratio $g/\sqrt{\lambda_\phi}$ and does not determine $g$ or $\lambda_\phi$ separately. Neither $\mu_\phi$ nor $\lambda_\phi$ is therefore individually anchored by the observed cosmological vacuum energy. The latter is imposed on the renormalized total vacuum contribution, including the bare field-independent term $\Lambda_{\rm bare}$, as discussed below.
}

{\color{blue}
In terms of the physical electromagnetic response, thermal restoration requires
\begin{equation}
c_TT^2
>
\mu_\phi^2
+
\frac{\Xi_B(\mathcal{E})B_{\rm EM}^2}{2}.
\label{eq:thermal-restoration-condition}
\end{equation}
In the minimal kinetic-mixing calibration at Fermilab one has
$\Xi_{B,F}=\xi\epsilon^2$, but Eq.~\eqref{eq:thermal-restoration-condition} does not assume that this decomposition can be extrapolated unchanged to a different environment. Thus, the estimate $c_T\gtrsim10^{-8}$ obtained after neglecting the magnetic term is not a universal stellar criterion and, in particular, cannot be applied to a magnetized neutron star without inserting its local $B_{\rm EM}$, $T$, and $\mathcal{R}_B(\mathcal{E})$ profiles.
}

{\color{red}
Accordingly, we do not assume a single environment-independent numerical value of $c_T$. For specified local values of the temperature and magnetic field, the minimum coefficient required for thermal restoration is
\begin{equation}
c_{T,\min}(B_{\rm EM},T;\mathcal{E})
=
\frac{
\mu_\phi^2
+\Xi_B(\mathcal{E})B_{\rm EM}^2/2
}{T^2}.
\label{eq:cT-minimum}
\end{equation}
All restored-phase results in the stellar analysis are therefore conditional on
$c_T>c_{T,\min}$ in the region under consideration. A numerical interval for
$c_T$ would require a microscopic model for the coupling of $\tilde{\phi}$ to
the relevant plasma constituents and is not assumed in the present
phenomenological analysis.
}

We treat the magnetic term in \eqref{eq:veff} as a phenomenological
quasistatic response. At fixed temperature and fixed positive
$\Xi_B$, a stronger magnetic field increases the equilibrium
condensate in the broken phase. Dimensional analysis requires the coupling $\xi$ to have mass dimension $[M]^{-2}$. While the simplest tree-level Kaluza--Klein reduction would suggest
$\xi\sim1/M_{\rm KK}^2\sim10^{-24}\,\mathrm{eV}^{-2}$ for $M_{\rm KK}\gtrsim$~TeV, the illustrative decomposition used below corresponds to a much larger value.

{\color{blue}
We do not interpret this large value of $\xi$ as an ordinary Wilson coefficient that remains valid at muon energies. Instead, only the calibrated combination $\Xi_{B,F}$ is assigned phenomenological significance as a quasistatic response of the condensate to the imposed Fermilab magnetic background. In the illustrative kinetic-mixing decomposition, $\Xi_{B,F}=\xi\epsilon^2$. The associated scale $\Lambda_\xi\equiv\xi^{-1/2}\simeq2\times10^{-4}$~eV explicitly shows why $\xi$ cannot be extrapolated as a conventional local EFT coefficient to the muon scale. A microscopic or UV derivation of the constitutive response $\Xi_B(\mathcal{E})$ is beyond the scope of the present work. Importantly, the $(g-2)_\mu$ constraint derived later depends on the direct effective muon coupling and is independent of the magnetic amplification mechanism.
}

To connect the geometric KK field to laboratory electromagnetic fields, we introduce a small kinetic mixing between the KK vector and the Standard Model photon, described by
$\mathcal{L}\supset-\frac{\epsilon}{2}F_{\mu\nu}^{\rm KK}F^{\mu\nu}_{\rm EM}$.
Diagonalizing the kinetic terms yields
$F_{\mu\nu}^{\rm KK}\supset\epsilon F_{\mu\nu}^{\rm EM}$, so that, in the minimal reference decomposition, a background electromagnetic field contributes as
$B^2\simeq\epsilon^2B_{\rm EM}^2$. The induced coupling of the diagonalized massive vector to the ordinary electromagnetic current is
$g_{\rm EM}\sim\epsilon e$.

{\color{blue}
Numerically, $\epsilon=10^{-6}$ gives $g_{\rm EM}\simeq3.0\times10^{-7}$, rather than a value below $10^{-7}$. Moreover, in the minimal environment-independent light-vector theory, solar production gives approximately $\epsilon\lesssim4\times10^{-12}\,\mathrm{eV}/m_v$ below the eV scale, or $\epsilon\lesssim4\times10^{-10}$ at $m_v=10^{-2}$~eV~\cite{RedondoRaffelt2013}. Because the present mass and response vary with the environment, importing that limit unchanged would not be justified; a dedicated recast including the local mass profile is required. Until such a recast is performed, $\epsilon=10^{-6}$ is only an illustrative decomposition of the Fermilab response and is not claimed to be an allowed kinetic-mixing benchmark. The induced electron, nucleon, stellar, laboratory, and fifth-force couplings must all be included in a complete constraint analysis~\cite{AnPospelovPradler2013}.
}

{\color{blue}
For the illustrative vacuum values
$\mu_\phi=10^{-20}\,\mathrm{eV}$ and
$m_{v,0}=10^{-22}\,\mathrm{eV}$, the ratio
\begin{equation}
r_g
\equiv
\frac{g}{\sqrt{\lambda_\phi}}
=
\frac{m_{v,0}}{\mu_\phi}
=
10^{-2}
\label{eq:rg-definition}
\end{equation}
is fixed, although $g$ and $\lambda_\phi$ remain individually unspecified. Requiring
$m_{v,F}=10^{-2}\,\mathrm{eV}$ at
$B_{\rm EM,F}=1.45$~T, corresponding to
$B_{\rm EM,F}\simeq283.5\,\mathrm{eV}^2$ in natural units where
$1\,\mathrm{T}\simeq195.5\,\mathrm{eV}^2$, gives
\begin{equation}
\begin{aligned}
\Xi_{B,F}
&=
\frac{2}{B_{\rm EM,F}^2}
\left[
\left(\frac{m_{v,F}}{r_g}\right)^2
-\mu_\phi^2
\right]
\\
&\simeq
2.5\times10^{-5}\,\mathrm{eV}^{-2}.
\end{aligned}
\label{eq:Fermilab-response-calibration}
\end{equation}
One illustrative decomposition is
$\epsilon=10^{-6}$ and
$\xi=2.5\times10^7\,\mathrm{eV}^{-2}$, for which
$\Xi_{B,F}=\xi\epsilon^2$. This split does not by itself satisfy the light-vector constraints described above and is not treated as a globally allowed microscopic parameter point. No UV inference is drawn from the numerical proximity of $\Lambda_\xi$ to the dark-energy scale, and no warped or clockwork completion is assumed.
}

{\color{blue}
Likewise, magnetic amplification cannot by itself be asserted to evade electron, nucleon, or fifth-force constraints: those limits depend on the induced couplings and on the mass profile in the corresponding experimental environment, and must be recalculated jointly.
}

{\color{blue}
The illustrative choice of $\mu_\phi$ does not directly set the observed dark-energy density, which is imposed on the renormalized vacuum contribution including the bare field-independent term $\Lambda_{\rm bare}$. The vacuum mass
$m_{v,0}=r_g\mu_\phi$ remains at the ultralight reference scale
$10^{-22}\,\mathrm{eV}$ through the perturbative ratio $r_g=10^{-2}$. This mass relation does not determine $g$ and $\lambda_\phi$ separately.
}

This choice is motivated by analogy with magnetic catalysis
in fermionic systems~\cite{Miransky:2015ava, Gusynin:1994re, Elmfors:1994iw}. Notably, while the thermal correction mirrors the behavior of a standard superconductor near its critical temperature---where heating destroys the condensate and restores the gauge symmetry---the magnetic term acts in the opposite sense, deepening the potential well and amplifying the mass. This dual behavior reflects two distinct physical regimes of the same underlying mechanism.

This environment-dependent mass generation shares profound conceptual parallels with established screening mechanisms in cosmology, most notably the Chameleon~\cite{Khoury:2003rn, Khoury:2003aq} and Symmetron~\cite{Hinterbichler:2010es} models. While those frameworks rely on local matter density ($\rho$) to dynamically alter the effective potential and hide light scalars from fifth-force constraints, our mechanism utilizes macroscopic magnetic fields and thermal plasma to modify the vector-graviton mass across disparate laboratory and astrophysical environments.

{\color{blue}
For this static treatment to approximate a dynamical environment, the condensate must relax sufficiently rapidly toward its local minimum. The relevant relaxation scale is set by the radial curvature of $V_{\rm eff}$,
\begin{equation}
m_h^2(\mathcal{E},T)
=
2\left[
\mu_\phi^2
+\frac{\Xi_B(\mathcal{E})B_{\rm EM}^2}{2}
-c_TT^2
\right]
\label{eq:radial-mode-mass}
\end{equation}
in the broken phase, rather than by the vector mass $m_v$. In the vacuum reference limit,
$m_{h,0}=\sqrt{2}\mu_\phi\simeq1.4\times10^{-20}$~eV for the illustrative value used here, so instantaneous adiabatic adaptation cannot be inferred from
$m_v\simeq10^{-2}$~eV in the Fermilab field. We therefore treat
$V_{\rm eff}$ as a quasistatic phenomenological response and do not claim that the adiabatic condition has been established in every stellar or compact-binary transition region.
}

\subsection{Degrees of Freedom and Dynamic Mass Generation}

Upon dimensional reduction to four dimensions, the pure gravitational theory contains three zero-mode sectors: a massless spin-2 graviton, a scalar radion, and a spin-1 KK vector. We restrict the KK expansion of the metric to $n=0$ \cite{Salam:1981xd}; the additional charged field $\tilde\phi$ belongs to the appended four-dimensional EFT sector described above.

To clarify the structural consistency, we count the degrees of freedom (DoF). A massless graviton in 5D possesses 5 DoF, which decompose into 2 tensor, 2 vector, and 1 radion DoF in the four-dimensional gravitational zero-mode sector. The independently appended complex scalar contributes 2 further DoF, so the complete four-dimensional EFT contains 7 before symmetry breaking. This total should not be interpreted as the DoF count of a five-dimensional graviton plus a five-dimensional scalar zero mode.

It is important to note that following spontaneous symmetry breaking 
in the unitary gauge, the Goldstone phase $\theta$ is entirely absorbed 
by the vector field, thereby providing its longitudinal polarization. This promotes the 
spin-1 vector from two to three propagating degrees of freedom, while 
the complex scalar field $\tilde{\phi}$ leaves behind only one physical 
degree of freedom: the radial fluctuation $h$. 

{\color{blue}
The radial fluctuation cannot be discarded as a heavy field. As shown in
Eq.~\eqref{eq:radial-mode-mass}, its vacuum mass is
\begin{equation}
m_{h,0}
=
\sqrt{2}\mu_\phi
\simeq
1.4\times10^{-20}\,\mathrm{eV}
\label{eq:radial-vacuum-mass}
\end{equation}
for the illustrative value $\mu_\phi=10^{-20}\,\mathrm{eV}$. The complete broken-phase spectrum consequently contains seven propagating DoF: 2 tensor, 3 vector, 1 radion, and 1 radial mode. In the radiation analysis below we impose $\delta h=0$ as an explicit restricted-sector assumption, rather than integrating $h$ out. A calculation of its cosmological and stellar role is outside the scope of the present work, and no dark-matter interpretation of $h$ is assumed here.
}

Based on the physical-background potential in Eq.~\eqref{eq:veff}, the complex scalar develops an environment-dependent vacuum expectation value:
{\color{blue}
\begin{equation}
\begin{aligned}
\left\langle\tilde{\phi}\right\rangle
&=
\frac{v(B_{\rm EM},T;\mathcal E)}{\sqrt{2}},
\\
v^2(B_{\rm EM},T;\mathcal E)
&=
\frac{1}{\lambda_\phi}
\max\!\left\{
0,\,
\mu_\phi^2
+\frac{\Xi_B(\mathcal E)}{2}B_{\rm EM}^2
-c_TT^2
\right\}.
\end{aligned}
\label{eq:environmental-vev}
\end{equation}
}
Using the polar decomposition
$\tilde{\phi}=\frac{1}{\sqrt{2}}(v+h)e^{i\theta/v}$ in the broken phase, one degree of freedom---the Goldstone mode $\theta$---is ``eaten'' by the gauge boson. Adopting the unitary gauge
$\bar{A}_\mu\equiv A_\mu-\frac{1}{gv}\partial_\mu\theta$, the spin-1 graviton becomes massive and acquires a longitudinal mode, thereby possessing three physical DoF.

The generated mass of the physical vector field $\bar{A}_\mu$ is governed by the local environment:
{\color{blue}
\begin{equation}
\begin{aligned}
m_v^2(B_{\rm EM},T;\mathcal E)
&=
\frac{g^2}{\lambda_\phi}
\max\!\left\{
0,\,
\mu_\phi^2
+\frac{\Xi_B(\mathcal E)}{2}B_{\rm EM}^2
-c_TT^2
\right\}
\\
&=
r_g^2
\max\!\left\{
0,\,
\mu_\phi^2
+\frac{\Xi_B(\mathcal E)}{2}B_{\rm EM}^2
-c_TT^2
\right\},
\end{aligned}
\label{eq:dynamic_mass}
\end{equation}
where $r_g=g/\sqrt{\lambda_\phi}$ was defined in
Eq.~\eqref{eq:rg-definition}. For compactness, when the local environment is understood, we continue to denote this physical mass by $m_v(B,T)$.
}

Equation~\eqref{eq:dynamic_mass} defines three distinct phenomenological limits:
\begin{enumerate}
    \item \textbf{Vacuum Limit ($T\approx0$, $B_{\rm EM}\approx0$):}
    The effective mass relies solely on the bare symmetry-breaking parameter
    \textcolor{blue}{$\mu_\phi$}. The vector acquires the ultralight baseline mass
    \begin{equation}
    \textcolor{blue}{
    m_{v,0}
    =
    \frac{g\mu_\phi}{\sqrt{\lambda_\phi}}
    =
    r_g\mu_\phi
    }.
    \end{equation}
    This allows a sufficiently light environmental branch to mediate long-range modifications to gravitational dynamics. We emphasize that this vector mode does \textit{not} act as a traditional particulate dark-matter candidate. Rather, it can phenomenologically mimic some dark-matter-like effects through the Yukawa modification of the gravitational potential derived below [see Eq.~\eqref{eq:total_potential}], providing a modified-gravity interpretation without identifying the vector itself as a cosmological dark-matter component.

    \item {\color{blue}
    \textbf{Magnetic Amplification (Large $B_{\rm EM}$, $T\approx0$):}
    In a magnetized environment such as the Fermilab storage ring, the magnetic response deepens the effective potential and increases the VEV. The Fermilab configuration calibrates the reference response
    $\Xi_{B,F}$ through $m_{v,F}=10^{-2}\,\mathrm{eV}$. This amplified mass defines a localized phenomenological branch, but the muon $(g-2)$ measurement constrains the direct effective muon coupling rather than the magnetic-response coefficient itself. In the regime $m_v\ll m_\mu$, the loop bound is insensitive to the precise value of the amplified vector mass.
    }

    \item \textcolor{blue}{
    \textbf{Conditional Thermal Restoration (Large $T$):}
    Thermal restoration occurs only if the full inequality in
    Eq.~\eqref{eq:thermal-restoration-condition} is satisfied. In a magnetized stellar core, the term
    $\Xi_B(\mathcal E)B_{\rm EM}^2/2$ can compete with or dominate the thermal contribution, so the vector cannot be assigned zero mass from temperature alone. If restoration occurs, the open production phase space must still be combined with the relevant interaction strengths, plasma effects, and transport or trapping processes.
    }
\end{enumerate}

{\color{blue}
The magnetic calibration also prevents identifying the zero-field vacuum mass with the physical Double-Pulsar mass. In the magnetically dominated limit, Eq.~\eqref{eq:dynamic_mass} gives
\begin{equation}
\begin{aligned}
m_v(B_{\rm EM};\mathcal E)
&\simeq
m_{v,F}
\sqrt{\mathcal R_B(\mathcal E)}
\frac{B_{\rm EM}}{B_{\rm EM,F}}
\\
&\simeq
6.9\times10^{-13}\,\mathrm{eV}\,
\sqrt{\mathcal R_B(\mathcal E)}
\left(
\frac{B_{\rm EM}}{1\,\mu\mathrm{G}}
\right),
\end{aligned}
\label{eq:microgauss-mass-scaling}
\end{equation}
where
$m_{v,F}=10^{-2}\,\mathrm{eV}$,
$B_{\rm EM,F}=1.45\,\mathrm{T}$, and
$\mathcal R_B(\mathcal E_F)=1$. The numerical value
$6.9\times10^{-13}\,\mathrm{eV}$ therefore corresponds specifically to an unsuppressed continuation of the Fermilab response,
$\mathcal R_B(\mathcal E)=1$. It is far above the characteristic Double-Pulsar harmonic energy, of order $10^{-18}\,\mathrm{eV}$.

The actual magnetic and thermal profiles around the pulsars, together with the local response ratio $\mathcal R_B(\mathcal E)$, must therefore be inserted into Eq.~\eqref{eq:dynamic_mass}. Setting $B_{\rm EM}=0$ is not a physical pulsar calculation. The pulsar-radiation result derived later is retained only as a conditional light-branch sensitivity, applicable when
\begin{equation}
n\hbar\Omega>m_v(B_{\rm EM},T;\mathcal E)c^2
\end{equation}
for the harmonics that contribute, when the local-WKB condition is satisfied, and when the interaction range is long compared with the orbit.
}

Guided by these distinct regimes, we will structure our investigation by systematically isolating these environmental effects. First, we will address the vacuum scenario where the influences of ambient magnetic fields and temperature are absent. In this limit, we complete the dimensional reduction to derive the reference effective field equations and the modified gravitational potential. This establishes the theoretical foundation for analyzing modified gravitational radiation and binary dynamics in the conditional environmental light branch.

After detailing the gravitational-wave phenomenology, we turn to environments in which the magnetic field plays a dominant role. Specifically, we use the Fermilab magnetic configuration as a quasistatic response calibration while applying the muon anomalous-magnetic-moment measurement independently to the direct effective muon coupling. Finally, we address the conditional thermal-restoration regime and quantify the coupling and mean-free-path inputs relevant to stellar environments.

{\color{blue}
The $B_{\rm EM}=T=0$ construction in the following subsections is therefore a reference theory. Its compact-binary application is conditional and is not obtained by assuming that the physical pulsar environment is unmagnetized.
}

\subsection{Four-Dimensional Effective Field Equations}

After dimensional reduction and the spontaneous symmetry breaking discussed above, the four-dimensional effective Lagrangian consists of the Einstein--Hilbert term non-minimally coupled to the radion field, a Maxwell-like kinetic term for the massive KK vector field, the complex symmetry-breaking sector, and a radion-stabilization potential. Although the vector sector exhibits a Maxwell-like structure with a $U(1)$ gauge symmetry, we explicitly interpret this field as a massive vector graviton. Consequently, it represents a gravitational degree of freedom arising from the geometry of the compact extra dimension, remaining distinct from the physical electromagnetic field of the Standard Model.

Adopting the unitary gauge in a locally homogeneous broken-phase patch, the effective four-dimensional Lagrangian takes the form
{\color{blue}
\begin{equation}
\begin{aligned}
\mathcal{L}_{\mathrm{4D}}^{\mathrm{full}}
={}&
\frac{c^4}{16\pi G}R\phi
+\mathcal{L}_{\mathrm{vector}}
\\
&-
V_{\mathrm{eff}}
(\tilde{\phi},B_{\rm EM},T;\mathcal E)
+\Delta\mathcal{L}_{\mathrm{scalar}} \,.
\end{aligned}
\label{eq:full_4d_lagrangian}
\end{equation}
}
The massive-vector sector is
\begin{equation}
\mathcal{L}_{\mathrm{vector}}
=
-\frac{1}{4}\phi^3F_{\mu\nu}F^{\mu\nu}
-\frac{1}{2}m_v^2(B,T)\bar{A}_\mu\bar{A}^\mu \,,
\end{equation}
where $m_v(B,T)$ denotes the shorthand for the physical local mass defined in Eq.~\eqref{eq:dynamic_mass}.

The mass-term structure follows the standard Proca formalism \cite{proca1936theorie,proca1937particules}, ensuring the propagation of three physical vector degrees of freedom within a locally homogeneous broken phase. While the $\phi^3$ factor in the kinetic term renders it non-canonical, its ghost-free nature is inherited from the parent higher-dimensional metric and remains consistent with the generalized Proca framework \cite{Heisenberg_2014} in the canonical limit $\phi\to1$. We retain this non-canonical form to preserve the field's geometric origin as an off-diagonal component of the 5D Kaluza--Klein metric.

There is no separate Jordan-frame radion kinetic term in
Eq.~\eqref{eq:full_4d_lagrangian}: for the metric parametrization of
Eq.~(2), the pure KK reduction corresponds to $\omega_{\rm BD}=0$. The
radion becomes explicitly dynamical after the Einstein-frame conformal
transformation through the kinetic term generated from $\phi R$.

{\color{blue}
Because the chameleon stabilization and the physical radial mode are invoked below, the scalar supplement must display both contributions explicitly. Care is required to avoid counting the background Proca mass twice: the covariant kinetic term
$-(D_\mu\tilde{\phi})^\dagger(D^\mu\tilde{\phi})$ already contains
$-\frac{1}{2}g^2v^2\bar A_\mu\bar A^\mu$. Since this background term has been extracted explicitly into $\mathcal L_{\rm vector}$, the residual scalar supplement is
\begin{equation}
\begin{aligned}
\Delta\mathcal{L}_{\rm scalar}
={}&
-(D_\mu\tilde{\phi})^\dagger
(D^\mu\tilde{\phi})
+\frac{1}{2}m_v^2(B,T)
\bar A_\mu\bar A^\mu
\\
&-
U_{\rm ch}(\phi).
\end{aligned}
\label{eq:scalar-action-supplement}
\end{equation}
In a locally homogeneous broken-phase patch, where
$m_v^2=g^2v^2$ and
$\tilde{\phi}=(v+h)e^{i\theta/v}/\sqrt{2}$, the unitary-gauge form is
\begin{equation}
\begin{aligned}
\Delta\mathcal{L}_{\rm scalar}
={}&
-\frac{1}{2}\partial_\mu h\,\partial^\mu h
-g^2vh\,\bar A_\mu\bar A^\mu
\\
&-
\frac{1}{2}g^2h^2\bar A_\mu\bar A^\mu
-U_{\rm ch}(\phi).
\end{aligned}
\label{eq:radial-residual-lagrangian}
\end{equation}
Thus the background Proca term appears exactly once, while the kinetic term and interactions of $h$ remain explicit. Setting $\delta h=0$ later is a restricted radiation-sector assumption, not the integration of a heavy field. In the restored phase, where $v=0$ and unitary gauge is unavailable, the original covariant complex-scalar expression in Eq.~\eqref{eq:scalar-action-supplement} must be used.
}

The non-minimal coupling structure in the Jordan frame is a standard result of the Kaluza--Klein geometric reduction; the physical degrees of freedom and their stability are made manifest upon transforming to the Einstein frame. The dynamically generated $m_v(B,T)$ acts as the effective Proca mass, while the distinct parameter \textcolor{blue}{$\mu_\phi$} remains the bare symmetry-breaking parameter in $V_{\rm eff}$. One can further define the bare scalar-dependent gravitational parameter
$G_*=G/\phi$, where $G$ is the standard four-dimensional Newton constant. This fundamental parameter must be distinguished from the effective orbital couplings introduced later.

By varying the effective action with respect to $g^{\mu\nu}$, we obtain
\begin{equation}
\label{eq:full_einstein}
\phi\left(
R_{\mu\nu}-\frac{1}{2}Rg_{\mu\nu}
\right)
+g_{\mu\nu}\Box\phi
-\nabla_\mu\nabla_\nu\phi
=
\frac{8\pi G}{c^4}T_{\mu\nu} \,,
\end{equation}
where the complete stress tensor relevant to the full local theory is
{\color{blue}
\begin{equation}
\begin{aligned}
T_{\mu\nu}
={}&
T_{\mu\nu}^{\mathrm{matter}}
+T_{\mu\nu}^{\mathrm{vector}}
+T_{\mu\nu}^{V}
\\
&+
T_{\mu\nu}^{U}
+T_{\mu\nu}^{h,\mathrm{res}},
\\[1mm]
T_{\mu\nu}^{U}
={}&
-g_{\mu\nu}U_{\rm ch}(\phi).
\end{aligned}
\label{eq:total_em_tensor}
\end{equation}
}
Here $T_{\mu\nu}^{\mathrm{matter}}$ denotes the ordinary matter source used in the later binary calculation. The explicit radion and vector components are
\begin{align}
T_{\mu\nu}^{\mathrm{vector}}
&=
\phi^3\left(
F_{\mu\alpha}F_\nu{}^\alpha
-\frac{1}{4}g_{\mu\nu}F_{\alpha\beta}F^{\alpha\beta}
\right)
\nonumber\\
&\quad
+m_v^2(B,T)
\left(
\bar A_\mu\bar A_\nu
-\frac{1}{2}g_{\mu\nu}\bar A_\sigma\bar A^\sigma
\right),
\label{eq:T_vector}
\end{align}
The effective mass term in $T_{\mu\nu}^{\mathrm{vector}}$ does not carry the geometric $\phi^3$ factor present in the Maxwell-like term. This reflects its phenomenological origin in the external symmetry-breaking sector rather than in the bare higher-dimensional geometry.

{\color{blue}
Within the locally homogeneous broken-phase expansion of
Eq.~\eqref{eq:radial-residual-lagrangian}, the residual radial contribution is
\begin{equation}
\begin{aligned}
T_{\mu\nu}^{h,\mathrm{res}}
={}&
\partial_\mu h\,\partial_\nu h
-\frac{1}{2}g_{\mu\nu}
\partial_\alpha h\,\partial^\alpha h
\\
&+
\left(2g^2vh+g^2h^2\right)
\left(
\bar A_\mu\bar A_\nu
-\frac{1}{2}g_{\mu\nu}
\bar A_\sigma\bar A^\sigma
\right).
\end{aligned}
\label{eq:T_h_residual}
\end{equation}
It vanishes in the restricted background/radiation sector
$\delta h=0$. In the restored phase, the stress tensor of the full covariant complex field must instead be retained.
}

The effective symmetry-breaking potential contributes
\begin{equation}
T_{\mu\nu}^{V}
=
-g_{\mu\nu}
V_{\mathrm{eff}}
(\tilde{\phi},B_{\rm EM},T;\mathcal E).
\label{eq:potential_term}
\end{equation}

{\color{blue}
For a field frozen at a local minimum, this contribution has a vacuum-energy-like isotropic form. Because its value depends on the prescribed local electromagnetic and thermal environment, it is an environment-dependent vacuum contribution rather than a rigid cosmological constant. We do not identify this local term by itself with the observed dark-energy density or claim that it produces locally modulated cosmic acceleration. Its gravitational backreaction must instead satisfy the fixed-background consistency condition quantified below.
}

{\color{blue}
In the local equilibrium backgrounds used below, the complex field is set to its environmental minimum and the reference radiation calculation imposes $\delta h=0$. This removes $T_{\mu\nu}^{h,\mathrm{res}}$ from that restricted calculation, but it is an assumption about the excited source sector and does not establish that the ultralight radial mode is dynamically negligible in cosmology or stellar interiors.
}

{\color{red}
Because the effective potential takes a negative value at its broken-phase minimum, it formally contributes to the vacuum-energy density. The total vacuum energy is, however, renormalized by a bare field-independent contribution $\Lambda_{\rm bare}$, so that the observed dark-energy density can be matched independently of the parameters determining
\begin{equation}
m_{v,0}
=
\frac{g\mu_\phi}{\sqrt{\lambda_\phi}}
=
r_g\mu_\phi.
\end{equation}
}

{\color{blue}
The background value of the radion-stabilization potential
$U_{\mathrm{ch}}(\phi)$ is included in the same renormalized vacuum contribution.
}

{\color{blue}
At a broken-phase minimum, the local value is
\begin{equation}
\begin{aligned}
V_{\rm eff,min}
(B_{\rm EM},T;\mathcal E)
={}&
-\frac{1}{4\lambda_\phi}
\\
&\times
\left[
\mu_\phi^2
+\frac{\Xi_B(\mathcal E)}{2}B_{\rm EM}^2
-c_TT^2
\right]^2,
\end{aligned}
\label{eq:Veff-minimum}
\end{equation}
where the expression in square brackets is positive. In the restored phase the environment-dependent part has its minimum at $\tilde{\phi}=0$ and is zero, up to the field-independent renormalized vacuum term.

The quantities $\mu_\phi$ and $m_{v,0}$ alone constrain only
$r_g=g/\sqrt{\lambda_\phi}$ and do not determine $v$, $g$, or $\lambda_\phi$ separately. Accordingly, no numerical backreaction estimate is inferred from an otherwise unspecified choice of $v$. Before choosing a complete local parameter point, the fixed-background requirement is
\begin{equation}
\left|
\Delta V_{\mathrm{eff,min}}
\right|
+
\left|
\Delta U_{\mathrm{ch}}
\right|
\ll
\rho_{\mathrm{ambient}}.
\label{eq:backreaction_condition}
\end{equation}
A microscopic kinetic-mixing completion would additionally require the separate specification and joint constraint analysis of $\xi$ and $\epsilon$.
}

{\color{red}
Nevertheless, Eq.~\eqref{eq:backreaction_condition} can be checked for a fully specified local configuration without introducing an arbitrary VEV. Using $r_g$ from Eq.~\eqref{eq:rg-definition}, the broken-phase contribution can be written directly in terms of the local vector mass:
\begin{equation}
\left|
V_{\rm eff,min}
\right|
=
\frac{m_v^4}
{4r_g^4\lambda_\phi}.
\label{eq:Veff-mv-relation}
\end{equation}
As an illustrative local check, consider
\begin{equation}
\mu_\phi
=
10^{-20}\,\mathrm{eV},
\qquad
\lambda_\phi
=
10^{-2},
\qquad
g
=
10^{-3}.
\label{eq:backreaction-parameter-point}
\end{equation}
This gives
$r_g=10^{-2}$ and
$m_{v,0}=10^{-22}\,\mathrm{eV}$. Together with the calibrated Fermilab response
\begin{equation}
\Xi_{B,F}
=
2.5\times10^{-5}\,\mathrm{eV}^{-2},
\qquad
B_{\rm EM,F}
=
1.45\,\mathrm{T},
\end{equation}
the $T\simeq0$ Fermilab patch gives
\begin{equation}
\begin{aligned}
m_{v,F}
=10^{-2}\,\mathrm{eV},&
\qquad
v_F=\frac{m_{v,F}}{g}=10\,\mathrm{eV},\\
\left|V_{\rm eff,min}^{F}\right|
&\simeq25\,\mathrm{eV}^4.
\end{aligned}
\end{equation}
Here $c_T$ does not enter because this is a $T\simeq0$ local configuration. The magnetic-field energy density is
\begin{equation}
\rho_{B,F}
=
\frac{B_{\rm EM,F}^2}{2}
\simeq
4.0\times10^4\,\mathrm{eV}^4,
\end{equation}
and therefore
\begin{equation}
\frac{
\left|V_{\rm eff,min}^{F}\right|
}{
\rho_{B,F}
}
\simeq
6\times10^{-4}.
\end{equation}
The corresponding vacuum value is
\begin{equation}
\left|
V_{\rm eff,min}^{\rm vac}
\right|
=
\frac{\mu_\phi^4}{4\lambda_\phi}
\simeq
2.5\times10^{-79}\,\mathrm{eV}^4.
\end{equation}
In a stellar region satisfying
Eq.~\eqref{eq:thermal-restoration-condition}, the minimum occurs at
$v=0$, and the environment-dependent broken-phase contribution vanishes,
$V_{\rm eff,min}=0$, up to the field-independent renormalized vacuum term.

For completeness, the chameleon values introduced in
Sec.~\ref{sec:effective_potential} give
$V_0(\varphi_{\rm sun})\simeq8.5\times10^{-12}\,\mathrm{eV}^4$ and
$V_0(\varphi_{\rm ISM})\simeq2.7\times10^{-25}\,\mathrm{eV}^4$.
These are negligible compared with the corresponding ambient densities
$\rho_{\rm sun}\simeq4.3\times10^{20}\,\mathrm{eV}^4$ and
$\rho_{\rm ISM}\simeq4.3\times10^{-7}\,\mathrm{eV}^4$.
Thus the local potential contributions satisfy
Eq.~\eqref{eq:backreaction_condition} in the configurations used here.
}

{\color{blue}
This local backreaction check does not make the illustrative microscopic decomposition globally allowed. For example,
$\Xi_{B,F}=\xi\epsilon^2$ may be represented by
$\xi=2.5\times10^7\,\mathrm{eV}^{-2}$ and
$\epsilon=10^{-6}$, but the latter is not claimed to satisfy the independent kinetic-mixing limits. Stellar, laboratory, fifth-force, and electromagnetic-current constraints must still be imposed jointly.
}

If the stabilization potential is temporarily omitted, variation with respect to the scalar radion gives the unscreened reference equation
\begin{equation}
\frac{c^4}{16\pi G}R
-\frac{3}{4}\phi^2F_{\mu\nu}F^{\mu\nu}
=
0.
\label{eq:4d_scalar_eq}
\end{equation}
The derivative
$\partial V_{\mathrm{eff}}/\partial\phi$ vanishes identically because the symmetry-breaking field $\tilde{\phi}$ and the geometric radion $\phi$ are distinct fields. The environmental variables and $\Xi_B(\mathcal E)$ are treated as prescribed local backgrounds in this variation.

{\color{blue}
Once the chameleon potential is included through
Eq.~\eqref{eq:scalar-action-supplement}, the radion equation becomes
\begin{equation}
\begin{aligned}
\frac{c^4}{16\pi G}R
&-
\frac{3}{4}\phi^2F_{\mu\nu}F^{\mu\nu}
-
\frac{dU_{\rm ch}}{d\phi}
=
0.
\end{aligned}
\label{eq:4d_scalar_eq_chameleon}
\end{equation}
Thus $\partial V_{\mathrm{eff}}/\partial\phi=0$ remains true, whereas
$dU_{\rm ch}/d\phi$ must not be omitted.
}

Finally, in the restricted sector with $\delta h=0$, variation with respect to the massive vector potential gives
\begin{equation}
\partial_\nu\left(\phi^3F^{\mu\nu}\right)
-
m_v^2(B,T)\bar A^\mu
=
0.
\label{eq:exact_vector}
\end{equation}

{\color{blue}
Equation~\eqref{eq:exact_vector} is the local propagation equation obtained when the environmental profiles
$B_{\rm EM}$, $T$, and $\Xi_B(\mathcal E)$ are treated as prescribed quasistatic backgrounds. It does not constitute a variation of a microscopic dynamical constitutive law. Across a region where the calibrated response itself changes, the corresponding spatially varying mass and the exact variable-mass constraint derived below must be retained.
}

\subsection{Linearized Field Equations}

We now derive the linearized equations of motion for the tensor, vector, and scalar perturbations around a flat background. We consider
\begin{align}
\phi
&=
\phi_0+\delta\phi,
\\
\tilde g_{\mu\nu}
&=
\eta_{\mu\nu}+\tilde h_{\mu\nu},
\\
\bar A_\mu
&=
\bar A_\mu^{(0)}+a_\mu,
\end{align}
where $\phi_0$ is a constant background radion,
$\bar A_\mu^{(0)}\simeq0$ in the vacuum reference limit, and we work to first order in perturbations.

\subsubsection{Tensor Sector}

It is important to emphasize that the following tensor derivation is performed in the Einstein frame. In the original Jordan frame, Eq.~\eqref{eq:action}, the scalar field couples non-minimally to the curvature through $\phi R$, which introduces additional second-derivative terms involving $\phi$. After conformally transforming to the Einstein frame, the gravitational action becomes canonical, and the scalar dependence is transferred to the effective source sector.

Following the standard weak-field approximation \cite{Maggiore2008}, the linearized Einstein tensor is
\begin{equation}
\begin{aligned}
G_{\mu\nu}^{(1)}
={}&
-\frac{1}{2}
\big(
\Box h_{\mu\nu}
-\partial_\mu\partial_\alpha h^\alpha{}_\nu
-\partial_\nu\partial_\alpha h^\alpha{}_\mu
+\partial_\mu\partial_\nu h
\big)
\\
&+
\frac{1}{2}\eta_{\mu\nu}
\big(
\Box h
-\partial_\alpha\partial_\beta h^{\alpha\beta}
\big).
\end{aligned}
\end{equation}
Imposing the Lorenz gauge condition
\begin{equation}
\partial_\mu\bar h^{\mu\nu}=0,
\qquad
\bar h_{\mu\nu}
=
h_{\mu\nu}
-\frac{1}{2}\eta_{\mu\nu}h,
\end{equation}
reduces the sourced tensor equation to
\begin{equation}
\Box\bar h_{\mu\nu}
=
-\frac{16\pi G}{c^4}T_{\mu\nu}.
\label{tensor}
\end{equation}
For radiation in a vacuum region, where the relevant source vanishes, the transverse-traceless gauge may be imposed:
\begin{equation}
G_{\mu\nu}^{(1)}
=
-\frac{1}{2}\Box h_{\mu\nu}^{TT}
=
0.
\label{TT}
\end{equation}
The tensor sector therefore retains the two massless spin-2 polarizations of GR.

\subsubsection{Vector Sector}

The metric perturbation $h_{\mu\nu}$ contains vector components in its scalar--vector--tensor decomposition. In the linearized Einstein-frame theory on a flat background, these metric-vector components are non-propagating constraint variables \cite{Maggiore2008}. We therefore focus on the independent dynamical KK vector field $\bar A_\mu$.

Under the constant-background-radion approximation
$\partial_\mu\phi_0\simeq0$, Eq.~\eqref{eq:exact_vector} reduces locally to
\begin{equation}
\phi_0^3\partial_\nu F^{\mu\nu}
-
m_v^2(B,T)\bar A^\mu
=
0.
\label{eq:linear_vector_pre}
\end{equation}
Dividing by $\phi_0^3$ and defining
\begin{equation}
\bar m_v^2(B,T)
\equiv
\frac{m_v^2(B,T)}{\phi_0^3},
\end{equation}
we obtain
\begin{equation}
\partial_\nu F^{\mu\nu}
-
\bar m_v^2(B,T)\bar A^\mu
=
0.
\label{eq:Proca}
\end{equation}

For a constant nonzero mass, taking the divergence gives
\begin{equation}
\begin{aligned}
\partial_\mu\partial_\nu F^{\mu\nu}
-
\bar m_v^2\partial_\mu\bar A^\mu
&=
-\bar m_v^2\partial_\mu\bar A^\mu
=
0,
\\
\partial_\mu\bar A^\mu
&=
0.
\end{aligned}
\label{eq:Lorenz_constraint}
\end{equation}
Thus the usual Lorenz condition follows dynamically in a homogeneous massive phase.

{\color{red}
Equation~\eqref{eq:Lorenz_constraint} assumes that the vector mass is constant within the region under consideration. When the environmental mass varies and $m_v^2\neq0$, taking the divergence of the Proca equation instead gives
\begin{equation}
\nabla_\mu\left(m_v^2\bar A^\mu\right)=0,
\label{eq:exact-variable-mass-constraint}
\end{equation}
and hence
\begin{equation}
\nabla_\mu\bar A^\mu
=
-2\bar A^\mu\nabla_\mu\ln m_v.
\label{eq:variable-mass-Lorenz}
\end{equation}
Because $\phi_0$ is constant, the same relations follow using
$\bar m_v=m_v/\phi_0^{3/2}$.

Define the mass-gradient length scale by
\begin{equation}
L_m
\equiv
\frac{m_v}{|\nabla m_v|}
=
\frac{\bar m_v}{|\nabla\bar m_v|}.
\label{eq:mass-gradient-scale}
\end{equation}
For a locally propagating mode with wavenumber $k$, the gradient correction in
Eq.~\eqref{eq:variable-mass-Lorenz} is suppressed relative to the leading wave derivative by $(kL_m)^{-1}$. The appropriate local-WKB condition is therefore
\begin{equation}
kL_m\gg1.
\label{eq:proca-local-wkb}
\end{equation}

For the $n$th orbital harmonic, the local wavenumber is
\begin{equation}
\begin{aligned}
k_n^2
&=
\frac{n^2\Omega^2}{c^2}
-\mu^2(B,T),
\\
\mu(B,T)
&\equiv
\frac{m_v(B,T)c}{\hbar}.
\end{aligned}
\label{eq:harmonic-local-wavenumber}
\end{equation}
Here $\mu(B,T)$ is the local inverse-Compton-length parameter of the vector field and is distinct from the bare symmetry-breaking parameter $\mu_\phi$. The radiation calculation requires
$k_nL_m\gg1$ for every retained harmonic. This criterion is stronger and more precise than comparing $L_m$ only with the reduced Compton wavelength. In particular, the local-WKB expansion necessarily fails sufficiently close to an emission threshold, where $k_n\rightarrow0$.

For the Fermilab loop calculation, the relevant locality comparison is between the meter-scale variation of the magnetic background and the muon length scale
\begin{equation}
\ell_\mu
=
\frac{\hbar}{m_\mu c}
\simeq
1.9\times10^{-15}\,\mathrm{m}.
\end{equation}
The background is therefore effectively constant over the loop region. Likewise, for thermal modes in a supernova core with
$T\sim30\,\mathrm{MeV}$, the characteristic wavelength is
\begin{equation}
\ell_T
\sim
\frac{\hbar c}{T}
\simeq
7\times10^{-15}\,\mathrm{m},
\end{equation}
far below the kilometer-scale variation of the bulk thermodynamic profile. This justifies a locally homogeneous treatment for the bulk-core mean-free-path estimate. It does not justify propagation through a stellar surface, magnetic boundary, or photospheric transition layer, for which the full environmental profile is required.

In an exactly restored region where $m_v=0$,
Eq.~\eqref{eq:exact-variable-mass-constraint} does not impose a Proca constraint. The theory locally reduces to its restored massless $U(1)$ phase, in which the Lorenz condition may instead be chosen as a gauge condition. The interpolation between the massive and restored phases requires the full spatially varying solution.
}

{\color{blue}
For a binary pulsar, $m_v$ must be evaluated using the actual local magnetic and thermal profiles and the response ratio $\mathcal R_B(\mathcal E)$. Equation~\eqref{eq:microgauss-mass-scaling} shows that an unsuppressed continuation of the Fermilab response already produces a vector mass above the relevant Double-Pulsar harmonic energies at a microgauss field. A cosmological vacuum mass and range therefore cannot be inserted as though the pulsar environment had $B_{\rm EM}=0$. The pulsar calculation is retained only for a response-suppressed or thermally restored environmental light branch.
}

{\color{red}
Within that conditional light branch, the homogeneous-mass pulsar-radiation formula additionally requires $k_nL_m\gg1$ for every contributing harmonic. Across environmental gradients, the exact constraint
\eqref{eq:exact-variable-mass-constraint} must be retained. If the WKB condition fails, the constant-mass Proca luminosity formula cannot be applied.
}

{\color{red}
Within an approximately homogeneous broken-phase patch satisfying
Eq.~\eqref{eq:proca-local-wkb}, the modified constraint reduces at leading WKB order to the standard Lorenz condition. In the exactly restored phase, the same condition may be imposed as a gauge choice. In either local regime, the leading local wave equation is
}
\begin{equation}
\left(
\Box-\bar m_v^2(B,T)
\right)\bar A^\mu
=
0.
\label{eq:vector_wave}
\end{equation}
Within a locally homogeneous broken phase, the physical massive vector field possesses three independent polarizations: two transverse modes and one longitudinal mode.

{\color{blue}
This polarization count is a statement about the local Proca field content. It is not, by itself, a derivation of the interferometric response to a direct vector force.
}

\subsubsection{Scalar Sector}

Mathematically, the scalar sector contains the metric trace, the longitudinal polarization associated with the massive vector, the geometric radion perturbation $\delta\phi$, and the physical radial fluctuation $\delta h$. In the Einstein frame, the scalar component of the metric perturbation is a non-propagating constraint. The Goldstone phase of $\tilde\phi$ supplies the longitudinal vector polarization in the broken phase.

{\color{blue}
The physical radial fluctuation $\delta h$ remains in the spectrum. The present radiation calculation imposes $\delta h=0$ as a restricted-source assumption; within that restricted sector, $\delta\phi$ is the scalar perturbation retained explicitly.
}

To derive the unscreened reference equation for $\delta\phi$, we expand
Eq.~\eqref{eq:4d_scalar_eq} around $\phi_0$ and $\eta_{\mu\nu}$. The term
$\phi^2F^2$ is of higher perturbative order.

{\color{blue}
No weak-coupling assumption between $\phi$ and
$V_{\rm eff}(\tilde\phi,B_{\rm EM},T;\mathcal E)$ is required:
$\partial V_{\rm eff}/\partial\phi=0$ identically because $\phi$ and
$\tilde\phi$ are distinct fields. The unscreened reference equation follows instead by temporarily setting $U_{\rm ch}=0$.
}

The resulting linearized constraint is simply
\begin{equation}
R\simeq0.
\label{eq:linear_constraint}
\end{equation}
Taking the trace of Eq.~\eqref{eq:full_einstein} gives
\begin{equation}
-\phi_0R
+
3\Box\delta\phi
=
\frac{8\pi G}{c^4}T,
\label{eq:trace_einstein}
\end{equation}
where $T\equiv T^\mu{}_\mu$. Eliminating $R$ yields
\begin{equation}
\Box\delta\phi
=
\frac{8\pi G}{c^4\mathcal A}T,
\label{eq:scalar_sourced}
\end{equation}
with
\begin{equation}
\mathcal A
=
3.
\end{equation}
This is the standard Brans--Dicke source coefficient
$\mathcal A=2\omega_{\rm BD}+3$ for $\omega_{\rm BD}=0$, and it is
independent of the constant background value $\phi_0$.

{\color{blue}
Equations~\eqref{eq:linear_constraint}--\eqref{eq:scalar_sourced}
therefore describe the massless, unscreened reference theory obtained by setting
$U_{\rm ch}=0$. For the stabilized theory, we introduce the canonically normalized Einstein-frame radion $\varphi$.

The label $E$ denotes quantities constructed from the Einstein-frame metric
$g_{\mu\nu}^{E}$, whose determinant and inverse are denoted by $g_E$ and
$g_E^{\mu\nu}$. We define
\begin{equation}
\begin{aligned}
(\nabla_E\varphi)^2
&\equiv
g_E^{\mu\nu}
\nabla_\mu^E\varphi
\nabla_\nu^E\varphi,
\\
\Box_E
&\equiv
g_E^{\mu\nu}
\nabla_\mu^E\nabla_\nu^E.
\end{aligned}
\end{equation}

The metric coupled to matter is the Jordan-frame metric
\begin{equation}
g_{\mu\nu}^{J}
=
A^2(\varphi)g_{\mu\nu}^{E},
\qquad
A^2(\varphi)
=
\phi^{-1}(\varphi).
\end{equation}
The Einstein-frame stabilization potential is
\begin{equation}
V_0(\varphi)
=
\phi^{-2}(\varphi)
U_{\rm ch}\!\left[\phi(\varphi)\right].
\end{equation}
With the canonical sign convention specified in
Eq.~\eqref{eq:canonical-radion-definition} below, the conformal coupling is positive:
\begin{equation}
\alpha_\varphi(\varphi)
\equiv
\frac{d\ln A}{d\varphi}
=
\frac{1}{\sqrt{6}M_{\rm Pl}}
=
\frac{\beta}{M_{\rm Pl}}.
\label{eq:conformal-coupling}
\end{equation}
The notation $\alpha_\varphi(\varphi)$ is used to distinguish this dimensionful conformal coupling from the static scalar-force strength
$\alpha=1/3$ introduced in Sec.~\ref{sec:effective_potential}.

The corresponding Einstein-frame scalar action is
\begin{equation}
\begin{aligned}
S_\varphi^{(E)}
={}&
\int d^4x\,\sqrt{-g_E}
\left[
-\frac{1}{2}(\nabla_E\varphi)^2
-V_0(\varphi)
\right]
\\
&+
S_m\!\left[
A^2(\varphi)g_{\mu\nu}^{E},
\Psi_m
\right].
\end{aligned}
\label{eq:chameleon-action}
\end{equation}
Its field equation is
\begin{equation}
\Box_E\varphi
=
V_{0,\varphi}
-\alpha_\varphi(\varphi)T_m,
\label{eq:chameleon-field-equation}
\end{equation}
where $T_m$ denotes the Einstein-frame trace of the matter energy--momentum tensor.

Linearizing about a density-dependent background
$(\varphi_0,T_{m0})$ satisfying
\begin{equation}
V_{0,\varphi}(\varphi_0)
-
\alpha_\varphi(\varphi_0)T_{m0}
=
0
\end{equation}
gives
\begin{equation}
\begin{aligned}
\left(
\Box_E-m_{\varphi,\mathrm{eff}}^2
\right)\delta\varphi
&=
-\alpha_\varphi(\varphi_0)\delta T_m,
\\
m_{\varphi,\mathrm{eff}}^2
&=
\left[
V_{0,\varphi\varphi}
-
\alpha_{\varphi,\varphi}T_{m0}
\right]_{\varphi=\varphi_0}.
\end{aligned}
\label{eq:linearized-chameleon-equation}
\end{equation}
For the exponential conformal factor implied by
Eq.~\eqref{eq:canonical-radion-definition},
$\alpha_{\varphi,\varphi}=0$, so the local effective mass reduces to
$V_{0,\varphi\varphi}(\varphi_0)$ in this specific realization.

The exterior amplitude of a neutron star depends on the nonlinear stellar solution and its effective scalar charge. It cannot be obtained from
Eq.~\eqref{eq:scalar_sourced} alone.
}

\subsection{Effective Gravitational Potential}
\label{sec:effective_potential}

In this section we derive the total gravitational potential in the physical Jordan frame, combining the standard tensor contribution, the scalar-radion contribution, and the massive-vector contribution. We first consider the massless, unscreened reference equations and subsequently explain how radion stabilization changes their physical interpretation.

We consider a static point source of mass $M$ located at the origin. The energy--momentum tensor for non-relativistic matter is dominated by
$T_{00}=\rho c^2$, while $T_{ij}\simeq0$. Starting from the Einstein-frame equation
\begin{equation}
\Box\bar h_{\mu\nu}
=
-\frac{16\pi G}{c^4}T_{\mu\nu},
\end{equation}
the static $00$ component gives
\begin{equation}
\nabla^2\bar h_{00}
=
-\frac{16\pi G}{c^2}\rho.
\label{eq:h_bar_poisson}
\end{equation}
Using
$\bar h_{00}=-4\Phi_N/c^2$, one recovers
\begin{equation}
\nabla^2\Phi_N
=
4\pi G\rho.
\end{equation}
For a point mass,
\begin{equation}
\Phi_N(r)
=
-\frac{GM}{r}.
\label{eq:tensor_pot}
\end{equation}

The radion perturbation $\delta\phi$ is generated by the same source. From the unscreened reference equation
\eqref{eq:scalar_sourced}, with
$\mathcal A=3$ and
$T\simeq-\rho c^2$, we obtain
\begin{equation}
\nabla^2\delta\phi
=
-\frac{8\pi G}{c^2\mathcal A}\rho.
\end{equation}
For a point source, this gives
\begin{equation}
\delta\phi(r)
=
\frac{2GM}{c^2\mathcal A r}
=
\frac{2}{3}\frac{GM}{c^2r}.
\label{eq:delta_phi_static}
\end{equation}

To obtain the potential experienced by matter, we transform back to the Jordan frame:
\begin{equation}
g_{\mu\nu}^{J}
=
\phi^{-1}g_{\mu\nu}^{E}.
\end{equation}
With
$\phi=1+\delta\phi$ and
$g_{00}^{E}=-1-2\Phi_N/c^2$, the physical metric is
\begin{equation}
g_{00}^{J}
\simeq
-1-\frac{2\Phi_N}{c^2}+\delta\phi.
\end{equation}
Writing
$g_{00}^{J}=-1-2\Phi_{\rm total}/c^2$, the unscreened tensor--scalar reference potential is
\begin{equation}
\begin{aligned}
\Phi_{\rm total}(r)
&=
\Phi_N(r)
-\frac{1}{2}c^2\delta\phi(r)
\\
&=
-\frac{GM}{r}
\left(
1+\frac{1}{3}
\right).
\end{aligned}
\label{eq:total_potential_TS}
\end{equation}
The corresponding unscreened scalar-force strength is
\begin{equation}
\alpha
=
\frac{1}{3}.
\end{equation}
A Cavendish-type measurement in this unscreened reference limit would therefore determine
\begin{equation}
G_{\rm obs}
\equiv
G(1+\alpha)
=
\frac{4}{3}G.
\end{equation}

{\color{red}
It is important to note that the treatment above implicitly assumes a stabilization mechanism for the radion field $\phi$. A strictly massless radion with coupling
$\alpha=1/3$ would be ruled out by light-bending measurements: the Cassini bound
$|\gamma-1|<2.3\times10^{-5}$ constrains scalar contributions to the PPN parameter $\gamma$. We therefore assume a chameleon-type stabilization mechanism for the radion
\cite{Khoury:2003rn,Khoury:2003aq}.

Laboratory determinations of $G$ are not automatically in tension with this screening mechanism. For a typical test mass of size
$\sim1$--$10\,\mathrm{cm}$, the Newtonian surface potential is approximately twenty orders of magnitude smaller than the solar value, so such test bodies may remain in the thick-shell regime and source the unscreened reference enhancement entering $G_{\rm obs}$ above.

To make the stabilized theory dimensionally and sign consistent, we define the canonically normalized Einstein-frame radion by
\begin{equation}
\varphi
\equiv
-
M_{\rm Pl}
\sqrt{\frac{3}{2}}
\ln\phi,
\qquad
[\varphi]=E.
\label{eq:canonical-radion-definition}
\end{equation}
Consequently,
\begin{equation}
\begin{aligned}
\phi(\varphi)
&=
\exp\left[
-\sqrt{\frac{2}{3}}
\frac{\varphi}{M_{\rm Pl}}
\right],
\\
A(\varphi)
&=
\phi^{-1/2}(\varphi)
=
\exp\left[
\frac{1}{\sqrt{6}}
\frac{\varphi}{M_{\rm Pl}}
\right].
\end{aligned}
\label{eq:radion-conformal-relations}
\end{equation}
The conformal coupling is therefore
\begin{equation}
\alpha_\varphi(\varphi)
\equiv
\frac{d\ln A}{d\varphi}
=
\frac{\beta}{M_{\rm Pl}},
\end{equation}
where
\begin{equation}
\beta
=
\frac{1}{\sqrt{4\omega+6}}.
\end{equation}
For the KK radion,
$\omega=0$, giving
\begin{equation}
\beta
=
\frac{1}{\sqrt{6}}
\simeq
0.408.
\end{equation}
The unscreened static-force strength obtained above satisfies
\begin{equation}
\alpha
=
2\beta^2
=
\frac{1}{3},
\end{equation}
confirming the consistency of the two normalizations.

For non-relativistic matter, the density-dependent chameleon potential is
\begin{equation}
V_{\rm ch}(\varphi;\rho)
=
V_0(\varphi)
+
\beta\frac{\rho}{M_{\rm Pl}}\varphi,
\label{eq:chameleon-effective-potential}
\end{equation}
where $V_0(\varphi)$ is the Einstein-frame stabilization potential. Following the simplest inverse-power-law chameleon construction, we adopt
\begin{equation}
V_0(\varphi)
=
\frac{\Lambda^5}{\varphi},
\end{equation}
with
$\Lambda=10^{-3}\,\mathrm{eV}$.

Minimization gives
\begin{equation}
\varphi_{\rm min}
=
\sqrt{
\frac{\Lambda^5M_{\rm Pl}}
{\beta\rho}
},
\label{eq:chameleon-minimum}
\end{equation}
and
\begin{equation}
m_{\varphi,\rm eff}^2
=
\left.
\frac{\partial^2V_{\rm ch}}
{\partial\varphi^2}
\right|_{\varphi_{\rm min}}
=
\frac{2\Lambda^5}
{\varphi_{\rm min}^3}.
\label{eq:chameleon-effective-mass}
\end{equation}

In the dense solar interior,
\begin{equation}
\rho_{\rm sun}
\sim
10^2\,\mathrm{g\,cm^{-3}}
\simeq
4.3\times10^{20}\,\mathrm{eV}^4,
\end{equation}
which gives
\begin{equation}
\varphi_{\rm sun}
\simeq
1.2\times10^{-4}\,\mathrm{eV},
\qquad
m_{\varphi,\rm eff}^{\rm sun}
\simeq
0.035\,\mathrm{eV}.
\end{equation}
The corresponding reduced Compton wavelength is
\begin{equation}
\lambda_\varphi^{\rm sun}
\simeq
5.6\times10^{-6}\,\mathrm{m}.
\end{equation}

In the low-density interstellar medium surrounding a binary pulsar,
\begin{equation}
\rho_{\rm ISM}
\sim
10^{-25}\,\mathrm{g\,cm^{-3}}
\simeq
4.3\times10^{-7}\,\mathrm{eV}^4,
\end{equation}
which gives
\begin{equation}
\varphi_{\rm ISM}
\simeq
3.7\times10^9\,\mathrm{eV},
\qquad
m_{\varphi,\rm eff}^{\rm ISM}
\simeq
2.0\times10^{-22}\,\mathrm{eV}.
\end{equation}

These minima do not appreciably displace the Jordan-frame radion from unity. From
Eq.~\eqref{eq:canonical-radion-definition},
\begin{equation}
\left|\phi-1\right|
\simeq
\sqrt{\frac{2}{3}}
\frac{|\varphi|}{M_{\rm Pl}}.
\end{equation}
Using the values above gives
\begin{equation}
\left|\delta\phi_{\rm ISM}\right|
=
\mathcal O(10^{-18}),
\qquad
\left|\delta\phi_{\rm sun}\right|
=
\mathcal O(10^{-32}).
\end{equation}
Thus the frozen background
$\phi_0=1$ used in deriving
$\mathcal A=3$ remains an excellent approximation in the environments considered.

The same stabilization mechanism suppresses local time variation of the gravitational coupling. Since
$G_*=G/\phi$, Eq.~\eqref{eq:canonical-radion-definition} gives
\begin{equation}
\frac{\dot G_*}{G_*}
=
-\frac{\dot\phi}{\phi}
=
+\sqrt{\frac{2}{3}}
\frac{\dot\varphi}{M_{\rm Pl}}.
\label{eq:Gdot-radion}
\end{equation}
For the stationary local density profiles used in the Solar-System, laboratory, and binary calculations, the radion is evaluated at a static density-dependent minimum, and hence
$\dot G_*/G_*=0$ at the order retained here.

For an order-of-magnitude cosmological check, suppose that the radion adiabatically follows the minimum of the inverse-power-law potential. Since
$\varphi_{\rm min}\propto\rho_m^{-1/2}$ and non-relativistic matter satisfies
$\rho_m\propto a^{-3}$,
\begin{equation}
\frac{\dot\varphi_{\rm min}}
{\varphi_{\rm min}}
=
\frac{3}{2}H.
\end{equation}
Therefore,
\begin{equation}
\left|
\frac{\dot G_*}{G_*}
\right|
=
\sqrt{\frac{2}{3}}
\frac{3H}{2}
\frac{\varphi_{\rm min}}{M_{\rm Pl}}.
\label{eq:Gdot-adiabatic}
\end{equation}
Using
$\rho_{m0}\sim10^{-11}\,\mathrm{eV}^4$ gives
$\varphi_{\rm min}/M_{\rm Pl}\sim\mathrm{few}\times10^{-16}$ at the present cosmological matter density. With
$H_0\simeq7\times10^{-11}\,\mathrm{yr}^{-1}$,
\begin{equation}
\left|
\frac{\dot G_*}{G_*}
\right|_0
\sim
\mathrm{few}\times10^{-26}\,\mathrm{yr}^{-1},
\end{equation}
well below the representative Solar-System sensitivity of order
$10^{-13}\,\mathrm{yr}^{-1}$ \cite{Will2014}. This estimate assumes adiabatic tracking; a complete cosmological solution and its dependence on initial conditions are left for future work.

The chameleon thin-shell condition for the Sun is also satisfied. Using
\begin{equation}
\Phi_N^\odot
=
\frac{GM_\odot}{R_\odot c^2}
\simeq
2.1\times10^{-6},
\end{equation}
we find
\begin{equation}
\frac{\Delta R}{R}
\simeq
\frac{
\varphi_{\rm ISM}-\varphi_{\rm sun}
}{
6\beta M_{\rm Pl}\Phi_N^\odot
}
\simeq
3\times10^{-13}
\ll1.
\label{eq:thin_shell}
\end{equation}
This indicates efficient suppression of the exterior scalar fifth force and compatibility with the Cassini light-bending constraint in the adopted solar chameleon configuration.

For neutron stars, the screening response is relativistic and equation-of-state dependent. It is controlled by the compactness, the stellar equation of state, and the trace
\begin{equation}
T
=
-\rho c^2+3p.
\end{equation}
Although the non-relativistic thin-shell scaling would suggest stronger screening for a canonical neutron star with
$\Phi_N\sim0.19$, this inference is not reliable because
$\Phi_N=\mathcal O(0.1)$ lies outside the weak-field regime. In addition, the pressure can become comparable with $\rho c^2$, reducing $|T|$ or allowing it to change sign. This can weaken the restoring force responsible for thin-shell formation and permit a partially or fully unscreened stellar region
\cite{DeAguiarMendes:2020}. Relativistic modified-TOV solutions show that the effective charge depends on compactness, equation of state, and the model parameters
$(\beta,\Lambda)$ and cannot be inferred from a Newtonian estimate
\cite{BraxDaviJha:2017}.

The binary-pulsar analysis therefore adopts a vector-dominated reference limit in which the effective neutron-star scalar charge and scalar radiation are assumed to be negligible. This is a conditional restricted-sector assumption, not a calculated property of PSR J0737--3039. A dedicated relativistic chameleon calculation using the adopted
$(\beta,\Lambda)$ and a realistic neutron-star equation of state is required to determine the physical scalar charge.

The radion remains part of the underlying field spectrum. Its self-interaction potential may arise from quantum effects in the compactified five-dimensional spacetime, including the Casimir energy of bulk fields or non-perturbative effects
\cite{Candelas:1984zz}.
}

{\color{blue}
Equations~\eqref{eq:chameleon-action} and
\eqref{eq:chameleon-field-equation} provide the action and field equation
corresponding to the stabilization potential used in the preceding discussion. The massless equation
\eqref{eq:scalar_sourced}, the solution
\eqref{eq:delta_phi_static}, and the $1/r$ scalar potential
\eqref{eq:total_potential_TS} are therefore retained only as unscreened reference expressions. They do not determine the exterior scalar charge or physical scalar flux of a neutron star.
}

Finally, we include the massive KK-vector contribution. Its temporal component gives a repulsive Yukawa potential with strength
$\alpha_B>0$ and local range
{\color{blue}
\begin{equation}
\lambda(B,T)
=
\frac{1}{\bar\mu(B,T)},
\qquad
\bar\mu(B,T)
\equiv
\frac{\bar m_v(B,T)c}{\hbar}.
\label{eq:local-vector-range}
\end{equation}
}
The vector potential is
\begin{equation}
\Phi_V(r)
=
+\alpha_BGM
\frac{e^{-r/\lambda}}{r}.
\end{equation}
Combining the tensor, unscreened scalar reference contribution, and vector potential gives
\begin{equation}
\Phi_{\rm total}(r)
=
-\frac{G_{\rm obs}M}{r}
\left[
1-
\frac{\alpha_B}{1+\alpha}
e^{-r/\lambda}
\right].
\label{eq:total_potential}
\end{equation}
The scalar reference contribution has been absorbed into
$G_{\rm obs}$. In the compact-binary analysis, this unscreened normalization is replaced by the independently timing-calibrated baseline
$G_{\rm bin}$.

Differentiating the Yukawa potential gives the radial acceleration:
{\color{blue}
\begin{equation}
a_r(r)
=
-\frac{G_{\rm obs}M}{r^2}
\left[
1-
\frac{\alpha_B}{1+\alpha}
\left(
1+\frac{r}{\lambda}
\right)e^{-r/\lambda}
\right].
\label{eq:Yukawa-force}
\end{equation}
Consequently, the force correction is not proportional to
$e^{-r/\lambda}$ alone. Short-range interactions are not automatically excluded: a bound at arbitrary $\lambda$ requires the actual range-dependent Solar-System, laboratory, or binary likelihood. Any long-range approximation used later is explicitly conditional on
$\lambda$ being large compared with the relevant orbit.
}

The negative sign of the vector correction in
Eq.~\eqref{eq:total_potential} reflects a repulsive interaction between bodies carrying the same effective macroscopic vector charge. In the idealized universal macroscopic sector, a constant charge-to-mass ratio prevents composition-dependent acceleration.

{\color{blue}
This equivalence-principle statement applies only to the idealized universal
$\alpha_B$ sector. Kinetic mixing also induces a coupling to the electromagnetic current, which is not proportional to total rest mass in a composition-independent way. Electron, nucleon, E\"otv\"os, stellar, laboratory, and fifth-force constraints on that contribution must therefore be checked separately and are not automatically evaded.
}

Having established the local propagation equations and the effective potential, we now relate these fields to the slow motion of a compact binary. The following radiation calculation treats the binary as a localized source and applies only within the environmental and strong-field assumptions stated above.

\subsection{Slow-Motion Approximation}

These results are derived under the slow-motion and weak-field approximations, which ensure the validity of the linearized treatment of the metric perturbations. Physically, the slow-motion approximation corresponds to the regime relevant for astrophysical binaries, where orbital velocities are much smaller than the speed of light ($v \ll c$). In this regime, although the scalar and vector sectors contribute to the total stress-energy tensor, the lower-order radiative modes are suppressed. As we explicitly demonstrate in the next subsection (Sec.~\ref{subsec:vanishing_multipoles}), the conservation of energy and linear momentum forbids monopole ($l=0$) and dipole ($l=1$) radiation for isolated systems. Consequently, the dominant contribution to the gravitational radiation comes from the quadrupole moment ($l=2$). The general framework for the study of gravitational waves, both inside and outside the source, follows the standard formulation given in \cite{Maggiore2008}. We shall solve the wave equations in the frequency domain:

\begin{equation}
\left[\nabla^2+\frac{\omega^2}{c^2}\right] \bar{h}_{\mu \nu}\left(\omega, \mathbf{x}\right)=- \frac{16\pi G}{c^4} T_{\mu \nu}\left(\omega, \mathbf{x}\right) \, ,
\end{equation}

{\color{blue}
\begin{equation}
\left[\nabla^2+\frac{\omega^2}{c^2}-\mu^2\right]
A_\mu(\omega,\mathbf{x})
=
-\sqrt{4\pi\alpha_B G}\,
J_\mu(\omega,\mathbf{x}) .
\end{equation}
}

The pure-gravity reduction fixes the existence and kinetic structure of $A_\mu$, but it does
not by itself assign a nonzero KK charge to ordinary zero-mode matter. In standard KK
theory, charge is proportional to compact momentum, so a $y$-independent zero mode is
neutral. For the macroscopic reference calculation we therefore introduce, as a separate
phenomenological assumption, a coupling to a conserved baryonic current:
\begin{equation}
\mathcal{L}_I = \sqrt{4\pi \alpha_B G} \, A_\mu J^\mu_{\text{baryon}} \, ,
\end{equation}
where $\alpha_B$ parameterizes the conservative macroscopic coupling strength. This
interaction is part of the four-dimensional effective model and is not claimed to follow
automatically from $g_{\mu5}$ for matter with vanishing compact momentum. The later
universal charge-to-mass relation is an additional working assumption for unpolarized bulk
matter.

\begin{equation}
\left[\nabla^2 + \frac{\omega^2}{c^2}\right] \delta \phi\left(\omega, \mathbf{x}\right) =\frac{8\pi G}{c^4 \mathcal{A}} T\left(\omega, \mathbf{x}\right) \, ,
\label{eq:scalar_wave_eq_final}
\end{equation}

{\color{blue}
Equation~\eqref{eq:scalar_wave_eq_final} is the same unscreened reference equation identified in Eq.~\eqref{eq:scalar_sourced}; the chameleon theory is governed instead by Eq.~\eqref{eq:linearized-chameleon-equation}, together with the effective scalar charge of the source.}

Assume that the source is confined to a region of characteristic size $\epsilon$,

\begin{equation}
\left|x^i\right| \leq \epsilon, \quad T_{\mu \nu} \neq 0,
\end{equation}
and that $\epsilon$ is much smaller than the emitted-radiation wavelength $\lambda_{G W}=\frac{2 \pi c}{\omega}$.

\begin{equation}
\frac{2 \pi c}{\omega} \gg \epsilon \quad \rightarrow \quad \epsilon \omega \ll c \quad \rightarrow \quad v \ll c \, ,
\end{equation}

The wave equation will be solved inside and outside the source, and the two solutions will be matched on the source boundary.

In the far zone (radiation zone), where the matter stress-energy tensor vanishes 
($T_{\mu\nu}^{\text{matter}} = 0$), the wave equations for the metric, vector, and scalar perturbations become homogeneous:

\begin{equation}
\left[\nabla^2 + \frac{\omega^2}{c^2}\right] \bar{h}_{\mu \nu}\left(\omega, \mathbf{x}
\right) = 0 \, ,
\end{equation}

\begin{equation}
[\nabla^2 + \frac{\omega^2}{c^2} - \mu^2] A_\mu = 0 \, ,
\end{equation}

\begin{equation}
    [\nabla^2 + \frac{\omega^2}{c^2}] \delta \phi = 0 \, ,
\end{equation}

Selecting the retarded (outgoing) wave solution relevant for radiation, we obtain:

\begin{equation}
\bar{h}_{\mu \nu}(\omega, r) = \frac{A_{\mu \nu}(\omega)}{r} e^{i \frac{\omega}{c} r} \, ,
\end{equation}
The massive spin-1 field \( A_\mu \) has a Yukawa-modified outgoing wave solution:
\begin{equation}
A_\mu(\omega, r) = \frac{B_\mu(\omega)}{r} e^{i k r}, \quad \text{where} \quad k = \sqrt{\frac{\omega^2}{c^2} - \mu^2},
\end{equation}
where \( B_\mu(\omega) \) is the amplitude determined by the source,
The wavenumber \( k \) becomes imaginary for \( \omega < \mu c \), leading to exponential decay \( e^{-\sqrt{\mu^2 - \omega^2/c^2} \, r} \).

The massless scalar field \( \phi \) has a standard wave solution:
\begin{equation}
\delta \phi(\omega, r) = \frac{C(\omega)}{r} e^{i \frac{\omega}{c} r},
\end{equation}
where \( C(\omega) \) is the amplitude tied to the scalar source \( T \).  

{\color{blue}
Here and below, the massless scalar solution denotes only the unscreened reference branch; it is not the general solution of the chameleon equation.}

In the frequency domain, the linearized field equations inside the source take the form of a Helmholtz equation \cite{Maggiore2008}:
\begin{equation}
\left[\nabla^2 + \frac{\omega^2}{c^2}\right] \bar{h}_{\mu \nu}(\omega, \mathbf{x}
) = -\frac{16 \pi G}{c^4} T_{\mu \nu}(\omega, \mathbf{x}
) \, .
\end{equation}
Using the retarded Green's function in the far-field approximation ($|\mathbf{x} - \mathbf{x}'| \approx r$), the solution for the spatial perturbation is given by \cite{Maggiore2008}:
\begin{equation}
\bar{h}_{\mu \nu}(\omega, r) = \frac{4 G}{c^4} \frac{e^{i \omega r/c}}{r} \int_V T_{\mu \nu}(\omega, \mathbf{x'}) d^3 x' \, .
\end{equation}
Transforming back to the time domain, we obtain the standard radiative field in terms of the retarded time $t_{ret} = t - r/c$:
\begin{equation}
\bar{h}_{\mu \nu}(t, r) = \frac{4 G}{c^4 r} \int_V T_{\mu \nu}\left(t - \frac{r}{c}, \mathbf{x'}
\right) d^3 x' \, .
\end{equation}
This integral represents the multipole moments of the source, which we now evaluate for the tensor, vector, and scalar sectors.

We start from the conservation of the total stress-energy tensor, which includes contributions from both matter and the radiation fields. The Bianchi identities imply fundamental conservation laws \cite{landau1975classical}:
\begin{equation}
\nabla_\nu T^{\mu \nu}_{\text{total}} = 0 \, ,
\end{equation}
where $T^{\mu \nu}_{\text{total}} = T^{\mu \nu}_{\text{matter}} + T^{\mu \nu}_{\phi} + T^{\mu \nu}_{A}$. In flat spacetime coordinates, integrating over a volume $V$ that encloses the source and applying Gauss's theorem, we obtain the energy-momentum balance equation:
\begin{equation}
\frac{1}{c} \frac{d}{dt} \int_V T^{\mu 0}_{\text{total}} \, d^3 x = - \oint_S (T^{\mu k}_{\text{matter}} + T^{\mu k}_{\text{fields}}) \, dS_k \, .
\end{equation}
Here, the surface integral on the right-hand side represents the net flux of energy and momentum carried away by the radiation fields through the boundary $S$ at infinity. Crucially, for radiative fields which decay as $1/r$, this flux scales as $1/r^2$ and yields a finite, non-zero result when integrated over the sphere, corresponding precisely to the gravitational wave luminosity. However, for the lowest-order multipoles, this emission is forbidden by the fundamental conservation laws of the isolated source:

\begin{itemize}
    \item \textbf{Monopole ($l=0$):} The source is proportional to the total mass-energy $M$. Conservation of energy ($\dot{M}=0$) implies that the monopole moment is static, and thus no monopole radiation can be generated ($dE/dt|_{l=0} = 0$).
    
    \item \textbf{Dipole ($l=1$):} The source is related to the time derivative of the mass dipole moment, which corresponds to the total linear momentum $\mathbf{P}$. Conservation of linear momentum ($\dot{\mathbf{P}}=0$) forbids dipole radiation in the tensor sector. Similarly, in the vector sector, due to the universal coupling $\alpha_B$, the effective center-of-charge coincides with the center-of-mass, ensuring that vector dipole radiation is also suppressed.
\end{itemize}

Consequently, while the surface integral is non-zero in general (representing energy loss), the lowest order radiative mode contributing to this flux is the quadrupole ($l=2$).

This allows us to focus on the spatial components of the perturbation. In the radiation gauge (transverse gauge), the non-dynamical degrees of freedom are removed, and the spatial perturbations are given by the retarded integral:
\begin{equation}
\bar{h}_{i k}(t, r) = \frac{4 G}{c^4 r} \int_V T_{i k}\left(t-\frac{r}{c}, \mathbf{x}
\right) d^3 x, \quad i, k=1,2,3
\end{equation}
Note that for the scalar mode analysis, we retain the trace of $\bar{h}_{ik}$, whereas for the tensor mode, we extract the traceless part.

\subsection{Vanishing of Lower-Order Multipoles}
\label{subsec:vanishing_multipoles}

In general modified gravity theories that include additional vector or scalar degrees of
freedom, lower-order radiative modes---monopole ($l=0$) and dipole ($l=1$)---are in
principle allowed when the source has a time-varying moment of the corresponding order.
In the present reference calculation, their suppression follows from conservation laws
together with explicit assumptions about the effective source charges. The geometric KK
origin of $A_\mu$ does not automatically give ordinary $y$-independent matter a nonzero
charge: standard KK charge is tied to compact momentum. We instead assume
phenomenologically that macroscopic bodies carry a universal effective vector
charge-to-mass ratio. Under this assumption, conservation of total energy and linear
momentum suppresses monopole and dipole radiation as described below
\cite{Maggiore2008}. \\

\textbf{Scalar Monopole Mode:} The scalar field couples to the trace of the energy--momentum tensor $T$. In the non-relativistic limit, this is dominated by the mass density ($T \approx -\rho c^2$). The scalar monopole moment $\mathcal{M}^{(0)}$ is therefore proportional to the total mass-energy of the system:
\begin{equation}
    \mathcal{M}^{(0)} \propto \int d^3x \, T^{00}(\mathbf{x}, t) = M_{\text{total}} c^2.
    \end{equation}
    Since the binary system is isolated, the total energy (and mass) is conserved ($\dot{M}_{\text{total}} = 0$). Consequently, the monopole radiation amplitude vanishes identically:
    \begin{equation}
    \frac{d^2 \mathcal{M}^{(0)}}{dt^2} = 0.
    \end{equation}
    Thus, despite the active scalar coupling $\alpha$, the breathing mode does not contribute to the energy loss rate in this regime.
{\color{blue}
This conclusion belongs to the unscreened reference theory with a time-independent universal scalar charge. In the full chameleon model, the neutron-star scalar charge must be calculated from the nonlinear stellar solution; no residual scalar-monopole estimate is asserted in the present work.} \\

\textbf{Dipole Modes:} Similarly, gravitational and scalar dipole radiation are governed by the time variation of the dipole moment vector. Using the conservation of momentum $\partial_\mu T^{\mu\nu}=0$, the first time derivative of the mass dipole moment corresponds to the total linear momentum of the system, which is conserved for an isolated binary ($\ddot{\mathcal{D}}^i \propto \dot{P}^i_{\text{total}} = 0$). Crucially, this cancellation extends to the vector sector in our effective model. For macroscopic, unpolarized bulk matter confined to the 4D brane, we operate within a universal weak-field limit by adopting the working assumption that the effective macroscopic charge-to-mass ratio is strictly constant ($q_{v}/m = \sqrt{\alpha_B} = \text{const}$). 

Under this macroscopic assumption, the vector dipole moment $\mathcal{D}^i_{(v)}$ is perfectly aligned with the center of mass:
\begin{equation}
\mathcal{D}^i_{(v)} = \sum_n q_{v,n} x^i_n = \sqrt{\alpha_B} \sum_n m_n x^i_n = \sqrt{\alpha_B} R^i_{\text{CM}} M_{\text{total}}.
\end{equation}
Since the center of mass $R_{\text{CM}}$ moves inertially (no acceleration), the second derivative vanishes:
\begin{equation}
\ddot{\mathcal{D}}^i_{(v)} \propto \sqrt{\alpha_B} \dot{P}^i_{\text{total}} = 0.
\end{equation}
Therefore, vector dipole radiation is kinematically suppressed by the conservation of linear momentum. We emphasize, however, that this universality is an effective property of the macroscopic weak-field sector. For highly compact astrophysical bodies such as neutron stars, non-perturbative strong-field gravity effects within the star's interior could potentially generate body-dependent effective charges---akin to the phenomena of spontaneous scalarization \cite{Damour:1993hw} or vectorization \cite{Ramazanoglu:2017xbl, Annulli:2019fzq} observed in other modified gravity frameworks \cite{Barausse:2012da}.
{\color{red}
The scalar and vector charges of the neutron stars in PSR J0737--3039 have not been calculated in this chameleon model. We therefore make no claim that the system lies below scalarization or vectorization thresholds. The absence of dipole radiation is retained only as the explicit universal-charge assumption of the vector-dominated reference limit.}
Such strong-field effects would break the exact universality of the effective charge and inevitably reintroduce dipole radiation, which is stringently constrained by binary pulsar observations. For the scope of the present work, we restrict our analysis to this universal weak-field coupling to cleanly isolate the macroscopic kinematic effects (such as the mass threshold and dispersion) of the massive vector graviton, leaving the detailed exploration of strong-field effective charges for future investigations. Under this approximation, we conclude that monopole and dipole radiation are effectively absent. The first non-vanishing contribution to gravitational radiation in our framework comes from the quadrupole moment ($l=2$) for both the tensor and vector sectors, and from the scalar quadrupole correction for the scalar sector.

\subsection{Tensor-Virial Theorem}

In Kaluza-Klein theory, the interactions between ordinary matter and the extra-dimensional fields (scalar $\phi$ and vector $A_\mu$) imply that energy and momentum are exchanged between these sectors. Therefore, the strict conservation law applies to the total stress-energy tensor, not the matter part alone. The total tensor is given by:

\begin{equation}
T^{\mu\nu}_{\text{total}} = T^{\mu\nu}_{\text{matter}} + T^{\mu\nu}_{\phi} + T^{\mu\nu}_{A} \, ,
\end{equation}
The conservation law is:
\begin{equation}
\partial_\nu T^{\mu\nu}_{\text{total}} = 0 \quad \Rightarrow \quad \frac{1}{c} \frac{\partial T^{0\mu}_{\text{total}}}{\partial t} + \frac{\partial T^{k\mu}_{\text{total}}}{\partial x^k} = 0 \, ,
\end{equation}

We now derive the virial relation for the entire system. Multiplying the spatial component of the conservation law ($\nu=i$) by $x^j$ and integrating over a volume $V$:
\begin{equation}
\int_V x^j \frac{\partial T^{ki}_{\text{total}}}{\partial x^k} d^3x = - \frac{1}{c} \frac{\partial}{\partial t} \int_V x^j T^{0i}_{\text{total}} d^3x \, ,
\end{equation}
Integrating the left-hand side by parts:
\begin{equation}
\int_V x^j \frac{\partial T^{ki}_{\text{total}}}{\partial x^k} d^3x 
= \oint_S x^j T^{ki}_{\text{total}} dS_k - \int_V T^{ji}_{\text{total}} d^3x \, ,
\end{equation}

To evaluate the surface integral, we must carefully define the integration volume $V$. We choose $V$ to be the near zone of the source, defined by a radius $R$ such that the characteristic size of the source satisfies
$d\ll R\ll\lambda_{\rm GW}$, where $\lambda_{\rm GW}$ is the gravitational wavelength.
In this near zone, the field contributions are dominated by the quasi-static parts (Coulomb-like potentials), where $\phi, A_\mu \sim 1/r$. Consequently, the field stress-energy tensor scales as $T^{ki}_{\rm fields} \sim (\partial \phi)^2 \sim 1/r^4$. The surface integral then scales as:
\begin{equation}
    \oint_{S} x^j T^{ki} dS_k \sim R \cdot \frac{1}{R^4} \cdot R^2 \sim \frac{1}{R},
\end{equation}
which vanishes as we extend the boundary $S$ toward the outer edge of the near zone. Note
that if we were to extend $S$ into the radiation zone, the radiative $1/r$ fields would
invalidate this quasi-static estimate; thus, the near-zone hierarchy
$d\ll R\ll\lambda_{\rm GW}$ is essential for the virial argument
\cite{Maggiore2008}. No additional condition comparing $R$ with the vector range is
required here. Discarding the surface term and using the conservation law
$\partial_k T^{ki}=-c^{-1}\partial_tT^{0i}$, we obtain:
\begin{equation}
\int_V T^{ji}_{\text{total}} d^3x = \frac{1}{c} \frac{\partial}{\partial t} \int_V x^j T^{0i}_{\text{total}} d^3x \, ,
\end{equation}
Symmetrizing indices $i$ and $j$:
\begin{equation}
\int_V T^{ij}_{\text{total}} d^3x = \frac{1}{2c} \frac{\partial}{\partial t} \int_V (x^j T^{0i}_{\text{total}} + x^i T^{0j}_{\text{total}}) d^3x \, ,
\end{equation}

Next, we consider the time component of the conservation law ($\nu=0$):
\begin{equation}
\frac{1}{c} \frac{\partial T^{00}_{\text{total}}}{\partial t} + \frac{\partial T^{k0}_{\text{total}}}{\partial x^k} = 0 \, ,
\end{equation}
Multiplying by $x^i x^j$ and integrating over $V$ (applying the same near-zone boundary conditions to drop surface terms \cite{Maggiore2008}):
\begin{equation}
\begin{split}
\frac{1}{c} \frac{\partial}{\partial t} \int_V T^{00}_{\text{total}} x^i x^j d^3x &= - \int_V \frac{\partial T^{k0}_{\text{total}}}{\partial x^k} x^i x^j d^3x \\
&= \int_V (T^{i0}_{\text{total}} x^j + T^{j0}_{\text{total}} x^i) d^3x \\
&= \frac{1}{c} \frac{\partial}{\partial t} I^{ij}_{\text{total}} \, ,
\end{split}
\end{equation}

where  $I^{ij} = \int T^{00} x^i x^j$. The derived Tensor Virial Theorem relates the volume integral of the total stress (including field pressures) to the second derivative of the total moment of inertia \cite{landau1975classical}.
\begin{equation}
I^{ij}(t) = \frac{1}{c^2} \int_V (T^{00}_{\text{matter}} + T^{00}_{\phi} + T^{00}_{A}) x^i x^j d^3x \, .
\end{equation}
Here, $T^{00}_{\text{matter}} = \rho c^2$ represents the rest mass density. The terms $T^{00}_{\phi}$ and $T^{00}_{A}$ represent the energy density of the scalar and vector fields, respectively.
In the context of the binary system:
\begin{enumerate}
    \item \textbf{Matter Contribution:} This is the dominant term, representing the orbiting masses.
    \item \textbf{Field Contribution:} The volume integral of the field energy densities acts as the binding energy of the system.
\end{enumerate}
Thus, the exact derivation of the orbital dynamics includes contributions from all three sectors. The observable signal is dominated by the tensor mass quadrupole and scalar breathing modes, while the vector sector—driven by the current quadrupole—contributes to the non-linear binding energy and participates in the total energy loss budget ($P_{\text{total}}$), theoretically affecting the orbital decay rate despite the short range of the vector bosons. The quantity $I^{ij}_{\text{total}}$ derived above represents the second moment of the total energy density. However, within the weak-field approximation used to derive the leading-order radiation formula, we must distinguish between the orders of magnitude of the sources. Let the perturbations be of order $\epsilon$. The matter density is of zeroth order ($T^{00}_{\text{matter}} \sim \rho c^2 \sim \epsilon^0$), whereas the energy densities of the perturbative fields are quadratic in the field amplitudes ($T^{00}_{\phi}, T^{00}_{A} \sim (\partial \phi)^2 \sim \epsilon^2$). Consequently, the total moment of inertia can be decomposed as:
\begin{equation}
    I^{ij}_{\text{total}}(t) = I^{ij}_{\text{matter}}(t) + \mathcal{O}(\epsilon^2) \, ,
\end{equation}
where $I^{ij}_{\text{matter}} = \int \rho x^i x^j d^3x$.
For the calculation of the leading-order gravitational wave amplitude, the non-linear field energy contributions (which act as higher-order back-reaction corrections) are negligible compared to the bulk motion of the matter \cite{will2018theory}. Therefore, the dominant source of radiation is the matter quadrupole moment defined by:

\begin{equation}
Q_{ij}(t) = \int_V \rho(t, \mathbf{x}) \left( x_i x_j - \frac{1}{3} r^2 \delta_{ij} \right) d^3x \, .
\label{eq:quadrupole_def}
\end{equation}

\subsection{Multipole Decomposition: The Quadrupole Dominance}
\label{subsec:multipoles}

Since the binary system is assumed to be isolated, conservation laws play a critical role in determining the active radiation channels. Specifically, conservation of total mass-energy forbids monopole emission ($\dot{E}=0$), while conservation of linear momentum forbids dipole emission ($\dot{P}=0$) for the gravitational field. Consequently, the lowest-order contribution to radiation comes from the quadrupole moments. 

Because all radiative sectors in our effective Kaluza-Klein framework are ultimately sourced by the matter distribution of the binary, it is highly convenient to define the standard traceless mass quadrupole moment universally as:
\begin{equation}
    I_{ij}(t) = \int d^3x\, \rho(t,\mathbf{x})\left(x_i x_j - \frac{1}{3}r^2\delta_{ij}\right) \, .
\end{equation}
We then define the relevant active source moments for each specific sector in terms of $I_{ij}$ as follows:\\

\textbf{Tensor Quadrupole (Spin-2):} The standard massless tensor field (governing GR-like gravitational waves) is sourced directly by the mass quadrupole moment. It represents the shear of the mass distribution:
\begin{equation}
    Q^{(T)}_{ij} = I_{ij} \, .
    \label{eq:Qtensor}
\end{equation}

\textbf{Scalar Quadrupole (Spin-0):} In the Kaluza-Klein framework, the scalar field couples to the trace of the energy-momentum tensor ($T$). The multipole expansion of the scalar source reveals that the lower-order modes vanish due to fundamental conservation laws: the monopole moment is tied to total mass conservation, while the dipole moment is forbidden by the conservation of linear momentum. Consequently, the leading-order contribution arises from the traceless scalar quadrupole moment, which is geometrically identical to the mass quadrupole:
\begin{equation}
    Q^{(S)}_{ij} = I_{ij} \, .
    \label{eq:Qscalar}
\end{equation}
Physically, variations in this effective moment ($\dddot{Q}^{(S)}_{ij}$) correspond to the quadrupolar deformation of the system (shape distortion), rather than a simple breathing mode. \\

{\color{blue}
This scalar multipole statement is again restricted to the unscreened reference equation and does not replace a calculation of the chameleon charge of either neutron star.}

 \textbf{Vector Quadrupole (Massive Spin-1):} The dynamics of the massive vector sector are governed by the Proca equation. Unlike the massless tensor case, the non-zero mass $\mu \equiv m_V c / \hbar$ introduces a specific propagation threshold and modifies the polarization content. In the linearized approximation around a flat background and with $\phi_0 = 1$, the field equation reduces to the standard Proca form \cite{proca1936theorie, proca1937particules}:

\begin{equation}
    \partial_\nu F^{\mu\nu} - \mu^2 A^\mu = -\sqrt{4\pi \alpha_B G} \, J^\mu_m
\end{equation}

where $J^\mu_m = \rho v^\mu$ is the standard baryonic mass current. Taking the divergence of this equation implies that current conservation ($\partial_\mu J^\mu_m = 0$) dynamically enforces the Lorenz condition $\partial_\mu A^\mu = 0$. To relate the radiative moments to the source geometry, we strictly employ the mass continuity equation $\dot{\rho} + \nabla \cdot \mathbf{J}_m = 0$. The time derivative of the vector source quadrupole moment is:
\begin{equation}
\begin{split}
\dot{Q}_{ij}^{(v)} &= \frac{d}{dt} \int_V \rho(\mathbf{x}) \left( x_i x_j - \frac{1}{3}r^2\delta_{ij} \right) d^3x \\
&= -\int_V (\nabla \cdot \mathbf{J}_m) \left( x_i x_j - \frac{1}{3}r^2\delta_{ij} \right) d^3x \, .
\end{split}
\end{equation}

Integration by parts (assuming $\mathbf{J}_m$ vanishes at infinity) yields the key identity linking current to moments:
\begin{equation}
    \dot{Q}_{ij}^{(v)} = \int_V \left( J_{m,i} x_j + J_{m,j} x_i - \frac{2}{3} (\mathbf{x} \cdot \mathbf{J}_m) \delta_{ij} \right) d^3x \, .
\end{equation}
This confirms that the vector radiation is driven directly by the matter distribution
within the adopted universal-charge ansatz. Under that assumption, the source geometry
is identical to the mass quadrupole, $Q_{ij}^{(v)}=I_{ij}$, and the effective
charge-to-mass ratio is carried by the overall factor $\sqrt{\alpha_B}$ in the field
equation. This equality is not a consequence of the pure KK zero-mode reduction alone.

In Fourier space, the wave equation leads to the massive dispersion relation:
\begin{equation}
k^2 = \frac{\omega^2}{c^2} - \mu^2 \, ,
\end{equation}
which enforces a strict propagation threshold $\omega > \mu c$. Below this threshold, no propagating modes exist. For a massive radiative field, the suppression of multipole radiation relative to the massless case arises from the momentum dependence of the radiative amplitudes combined with the massive dispersion relation. In general, the power emitted in a multipole of order $\ell$ scales as
\begin{equation}
P_\ell \propto k^{2\ell+1} \, ,
\end{equation}
a result that follows from the structure of the radial wave equation and the asymptotic behavior of outgoing spherical waves. Using the dispersion relation, the ratio of the massive to massless scaling $\omega^{2\ell+1}$ is therefore
\begin{equation}
\mathcal{F}(\mu,\omega)
=
\left(\frac{k c}{\omega}\right)^{2\ell+1}
=
\left(1 - \frac{\mu^2 c^2}{\omega^2}\right)^{\ell+\frac12} \, .
\end{equation}

For quadrupole radiation ($\ell = 2$), the massive dispersion relation and the momentum
scaling of radiative multipoles suggest a characteristic phase-space suppression factor
of the form
\begin{equation}
    \mathcal{F}(\mu,\omega) = \left(1 - \frac{\mu^2 c^2}{\omega^2}\right)^{5/2}.
\end{equation}
This factor captures the correct kinematic behaviour: it vanishes at the emission
threshold $\omega = \mu c$ and approaches unity in the high-frequency limit
$\omega \gg \mu c$, where the vector mode becomes effectively massless.  

A full derivation from the retarded Proca solution, including the separate transverse
and longitudinal polarization contributions and their angular distributions, would
fix the overall coefficient and confirm the threshold exponent.  In the present
phenomenological analysis we employ the ansatz
\begin{equation}
    P_{\rm vector} = C_V\alpha_B P_{\rm tensor} \,
    \Theta(\omega - \mu c) \,
    \left( 1 - \frac{\mu^2 c^2}{\omega^2} \right)^{5/2},
    \label{eq:Proca-luminosity-normalization}
\end{equation}
where $C_V$ is an independent dimensionless normalization. The conservative Yukawa
force already defines $\alpha_B$, so the unknown order-unity Proca-radiation coefficient
cannot be absorbed into the same parameter. A dedicated computation of the transverse
and longitudinal contributions would determine $C_V$ and test the threshold exponent.
All timing results below therefore retain $C_V$ explicitly; the quoted numerical
sensitivity uses the reference normalization $C_V=1$ and is neither a general nor an
automatically conservative bound.

{\color{blue}
For an eccentric binary, the source is not monochromatic: a massive vector can be emitted at every harmonic $\omega_n=n\Omega$. Accordingly, the threshold factor must be applied harmonic by harmonic. At the level of the same phenomenological ansatz, the eccentric luminosity has the schematic form
\begin{equation}
\begin{aligned}
P_{\rm vector}(e)
={}&C_V\alpha_B\sum_{n=1}^{\infty}P_n^{(0)}(e)\,
\Theta(n\Omega-\mu c)
\\
&\times
\left(1-\frac{\mu^2c^2}{n^2\Omega^2}\right)^{5/2},
\end{aligned}
\label{eq:eccentric-vector-harmonic-sum}
\end{equation}
where $P_n^{(0)}(e)$ denotes the corresponding massless-reference harmonic weight. Because the transverse and longitudinal Proca weights have not been derived here, Eq.~\eqref{eq:eccentric-vector-harmonic-sum} is a harmonic-by-harmonic phenomenological prescription, not an exact eccentric Proca result.}

\subsection{Reduced Quadrupole Moment for a Binary System}
\label{subsec:binary_quadrupole}

The reduced mass quadrupole moment \(Q_{kl}\) for a binary system with masses
\(m_1\) and \(m_2\) is derived from the energy-density distribution
\(T^{00}=\rho c^2\) \cite{Maggiore2008}:
\begin{equation}
\begin{split}
Q_{kl}(t)
&=
\int d^3x\,\rho(t,\mathbf{x})
\left(
x_kx_l-\frac{1}{3}|\mathbf{x}|^2\delta_{kl}
\right)
\\
&=
\sum_{n=1}^{2}m_n
\left(
x_n^k(t)x_n^l(t)
-\frac{1}{3}|\mathbf{x}_n(t)|^2\delta_{kl}
\right).
\end{split}
\end{equation}

Here, \(\mathbf{x}_1(t)\) and \(\mathbf{x}_2(t)\) are the time-dependent
positions of the masses. We consider a binary system consisting of two
point masses \(m_1\) and \(m_2\) moving in a Keplerian elliptical orbit
\cite{PhysRev.131.435}. In the center-of-mass frame, the coordinates of
the two bodies in the orbital plane are parameterized by the true anomaly
\(\psi\):
\begin{equation}
\begin{aligned}
\mathbf{x}_1
&=
(d_1\cos\psi,\,d_1\sin\psi,\,0),
\\
\mathbf{x}_2
&=
(-d_2\cos\psi,\,-d_2\sin\psi,\,0).
\end{aligned}
\end{equation}

The distances from the center of mass are
\(d_1=\frac{m_2}{M}r\) and \(d_2=\frac{m_1}{M}r\), with total mass
\(M=m_1+m_2\). Using the relative separation \(r\), the non-vanishing
components of the explicitly traceless quadrupole tensor \(Q_{ij}\) are
\begin{align}
Q_{xx}
&=
\mu_r r^2
\left(
\cos^2\psi-\frac{1}{3}
\right),
\\
Q_{yy}
&=
\mu_r r^2
\left(
\sin^2\psi-\frac{1}{3}
\right),
\\
Q_{zz}
&=
-\frac{1}{3}\mu_r r^2,
\\
Q_{xy}
&=
Q_{yx}
=
\mu_r r^2\sin\psi\cos\psi,
\end{align}
where \(\mu_r=\frac{m_1m_2}{M}\) is the reduced mass. The relative
separation \(r(\psi)\) describes an ellipse with semi-major axis \(a\)
and eccentricity \(e\):
\begin{equation}
r(\psi)
=
\frac{a(1-e^2)}{1+e\cos\psi}.
\end{equation}

{\color{blue}
In the following Keplerian expressions, $G_{\rm orb}$ denotes the
constant conservative coupling governing the reference orbit. In the
conditional long-range branch used in the compact-binary analysis,
$G_{\rm orb}=G_{\rm LR}=G_{\rm bin}(1-\alpha_B)$ to the retained order.
It must be distinguished from the tensor-radiation coupling $G_T$.
}

From conservation of angular momentum, the orbital angular velocity
\(\dot\psi\) is time dependent:
\begin{equation}
\dot{\psi}
=
\left[
\frac{\textcolor{blue}{G_{\rm orb}}M}
{a^3(1-e^2)^3}
\right]^{1/2}
(1+e\cos\psi)^2.
\end{equation}

In General Relativity, the lowest-order contribution to gravitational
radiation comes from the third time derivative of the traceless
quadrupole-moment tensor. By differentiating the explicitly traceless
quadrupole moments with respect to time, the standard non-vanishing
components \(\dddot Q_{ij}\) are given by
\cite{Maggiore2008,PhysRev.131.435}:
\begin{align}
\dddot{Q}_{xx}
&=
\frac{
2\mu_r
\bigl(\textcolor{blue}{G_{\rm orb}}M\bigr)^{3/2}
}
{a^{5/2}(1-e^2)^{5/2}}
(1+e\cos\psi)^2
\nonumber
\\
&\quad\times
\left[
2\sin2\psi
+
e\sin\psi
\left(
3\cos^2\psi+\frac{1}{3}
\right)
\right],
\\
\dddot{Q}_{yy}
&=
\frac{
2\mu_r
\bigl(\textcolor{blue}{G_{\rm orb}}M\bigr)^{3/2}
}
{a^{5/2}(1-e^2)^{5/2}}
(1+e\cos\psi)^2
\nonumber
\\
&\quad\times
\left[
-2\sin2\psi
-
e\sin\psi
\left(
3\cos^2\psi+\frac{2}{3}
\right)
\right],
\\
\dddot{Q}_{zz}
&=
\frac{
2\mu_r
\bigl(\textcolor{blue}{G_{\rm orb}}M\bigr)^{3/2}
}
{a^{5/2}(1-e^2)^{5/2}}
(1+e\cos\psi)^2
\left[
\frac{1}{3}e\sin\psi
\right],
\\
\dddot{Q}_{xy}
&=
\dddot{Q}_{yx}
\nonumber
\\
&=
\frac{
2\mu_r
\bigl(\textcolor{blue}{G_{\rm orb}}M\bigr)^{3/2}
}
{a^{5/2}(1-e^2)^{5/2}}
(1+e\cos\psi)^2
\nonumber
\\
&\quad\times
\left[
-2\cos2\psi
-
e\cos\psi
\left(
3\cos^2\psi-1
\right)
\right].
\end{align}

{\color{blue}
These time-domain quadrupole expressions retain the full Keplerian
eccentric dependence of the source kinematics. They do not, however,
constitute an exact massive-vector eccentric luminosity: the radiative
field must first be Fourier decomposed and the propagation threshold
applied separately to each $n\Omega$ harmonic, as in
Eq.~\eqref{eq:eccentric-vector-harmonic-sum}.
}
\section{Radiated Power and Polarization}
\subsection{The Scalar Mode Radiated Power}

We start from the massless, unscreened scalar reference equation obtained in Sec.~II D:

\begin{equation}
    \Box \delta\phi = \frac{8\pi G}{c^4 \mathcal{A}} T \, ,
    \label{eq:scalar_wave_corrected}
\end{equation}

{\color{blue}
As clarified in Sec.~\ref{sec:effective_potential}, Eq.~\eqref{eq:scalar_wave_corrected} is the massless, unscreened reference equation obtained after omitting the chameleon potential. The full radion equation contains the density-dependent chameleon mass and an effective compact-object scalar charge. The calculation in this subsection therefore gives only the unscreened reference flux; it does not determine the scalar luminosity of a neutron-star binary in the chameleon model. The additional radial field $h$ is also absent because the restricted radiation sector imposes $\delta h=0$.}

To solve Eq.~(\ref{eq:scalar_wave_corrected}) in the wave zone ($r \rightarrow \infty$), we employ the retarded Green's function method. Since the lower-order monopole and dipole contributions are suppressed (as demonstrated in Sec.~\ref{subsec:multipoles}), we expand the source term to quadrupole order. The scalar field perturbation in the far field is directly sourced by the scalar quadrupole moment $Q^{(S)}_{ij}$:
\begin{equation}
    \delta\phi(t, \mathbf{x}) = \frac{G}{c^4 \mathcal{A} r} \, n^i n^j \, \ddot{Q}^{(S)}_{ij}(t_{\mathrm{ret}}) \, ,
\end{equation}
where $n^i = x^i/r$ is the unit vector pointing toward the observer. The time derivative of the field is
\begin{equation}
    \dot{\delta\phi} = \frac{G}{c^4 \mathcal{A} r} \, n^i n^j \, \dddot{Q}^{(S)}_{ij}(t_{\mathrm{ret}}) \, .
    \label{eq:field_dot}
\end{equation}

The energy flux carried by the scalar wave follows directly from the effective Lagrangian. Specifically, the normalization factor $\frac{c^3}{16\pi G} \frac{\mathcal{A}}{\phi_0^2}$ is derived explicitly from the effective kinetic term of the scalar field in the modified action, taking into account the diagonalization coefficient $\mathcal{A}$ obtained in Eq.~\eqref{eq:scalar_sourced}:
\begin{equation}
    \frac{dP}{dA} = \frac{c^3}{16\pi G} \frac{\mathcal{A}}{\phi_0^2} \langle \dot{\delta\phi}^2 \rangle \, .
\end{equation}

Substituting Eq.~(\ref{eq:field_dot}) yields the angular distribution:
\begin{equation}
    \frac{dP}{dA} = \frac{G}{16\pi c^5 \phi_0^2 \mathcal{A} r^2} 
    \bigl\langle \bigl( \dddot{Q}^{(S)}_{ij} \, n^i n^j \bigr)^2 \bigr\rangle \, .
\end{equation}
The total luminosity $P_{\mathrm{scalar}}$ is obtained by integrating over the solid angle. Using the identity \cite{Maggiore2008} $\int n^i n^j n^k n^l \, d\Omega = \frac{4\pi}{15} \bigl( \delta^{ij}\delta^{kl} + \delta^{ik}\delta^{jl} + \delta^{il}\delta^{jk} \bigr)$ together with the traceless condition $Q^{(S)}_{ii}=0$, we find:
\begin{equation}
    P_{\mathrm{scalar}} = \oint \frac{dP}{dA} \, r^2 d\Omega
    = \frac{G}{30 c^5 \phi_0^2 \mathcal{A}} 
    \bigl\langle \dddot{Q}^{(S)}_{ij} \dddot{Q}^{(S)ij} \bigr\rangle \, .
    \label{eq:scalar_final_power}
\end{equation}

For comparison with the standard tensor gravitational-wave luminosity 
$P_{\mathrm{tensor}} = \frac{G}{5c^5} \langle \dddot{Q}^{(T)}_{ij} \dddot{Q}^{(T)ij} \rangle$ \cite{Maggiore2008}, 
Eq.~(\ref{eq:scalar_final_power}) can be elegantly written as:
\begin{equation}
    P_{\mathrm{scalar}} = \frac{G}{5c^5} 
    \left[ \frac{1}{6 \phi_0^2 \mathcal{A}} 
    \bigl\langle \dddot{Q}^{(S)}_{ij} \dddot{Q}^{(S)ij} \bigr\rangle \right] \, .
\end{equation}

With $\phi_0=1$ and $\mathcal{A}=3$, the scalar radiation power is suppressed relative to the tensor radiation by a factor $1/18\approx 0.0556$.

{\color{blue}
The factor $1/18$ is therefore a normalization ratio within the unscreened reference theory and for unit reference scalar charge. It must not be applied to the Double Pulsar until the neutron-star scalar charges have been obtained from a relativistic chameleon calculation.}

\subsection{Total Radiated Power}

The instantaneous power radiated by the system is given by the combined
contributions of the active sectors. For the vector-dominated
compact-binary limit used in Secs.~\ref{sec:BinaryEvolution}
and~\ref{sec:constraints}, the effective scalar charge of each compact
object is taken to be negligible. The scalar flux is therefore omitted
from the orbital-evolution equations, while
Eq.~\eqref{eq:scalar_final_power} remains the unscreened scalar result.

{\color{blue}
The radial mode $h$ is likewise omitted only through the explicit
restricted-sector assumption $\delta h=0$; it is not removed as a heavy
degree of freedom.
}

{\color{blue}
It is necessary to distinguish the tensor-radiation coupling from the
conservative orbital coupling. We denote by $G_T$ the coupling multiplying
the tensor source in Eq.~\eqref{tensor}, while $G_{\rm orb}$ governs the
Keplerian motion entering the time derivatives of the quadrupole moment.
In the vector-dominated reference branch, $G_T=G_{\rm bin}$, whereas in
the conditional long-range limit
$G_{\rm orb}=G_{\rm LR}=G_{\rm bin}(1-\alpha_B)$.
}

Utilizing the unified notation for the multipole moments, the effective
Kaluza--Klein luminosity is therefore governed by the tensor and massive
vector modes:
{\color{blue}
\begin{equation}
\label{eq:TotalPowerGeneral}
\begin{split}
P_{\text{total}}
=
\frac{dE_{GW}}{dt}
={}&
\frac{G_T}{5c^5}
\Bigg\langle
\underbrace{
\dddot{Q}^{(T)}_{ij}
\dddot{Q}^{(T)ij}
}_{\text{Tensor (GR)}}
\\
&+
\underbrace{
C_V\alpha_B\mathcal{F}(\mu,\omega)
\dddot{Q}^{(v)}_{ij}
\dddot{Q}^{(v)ij}
}_{\text{Vector}}
\Bigg\rangle .
\end{split}
\end{equation}
}

{\color{blue}
Equation~\eqref{eq:TotalPowerGeneral} is a single-Fourier-component
form of the phenomenological Proca-luminosity ansatz. It is not an
orbit-averaged eccentric result.
}

Under the phenomenological conserved-current and universal-charge assumptions, both
radiative modes are sourced by the same underlying matter distribution, so we have
$Q^{(T)}_{ij}=Q^{(v)}_{ij}=I_{ij}$, where $I_{ij}$ is the standard
mass quadrupole moment. Therefore, the total radiated power factors into
the standard tensor prediction and the phenomenological massive-vector
correction:
{\color{blue}
\begin{equation}
P_{\text{total}}
=
\frac{G_T}{5c^5}
\left\langle
\dddot{I}_{ij}\dddot{I}^{ij}
\right\rangle
\left[
1+C_V\alpha_B\mathcal{F}(\mu,\omega)
\right].
\label{eq:3.11}
\end{equation}
}

{\color{blue}
The factorized expression~\eqref{eq:3.11} applies to a monochromatic
reference component. For an eccentric orbit, the vector threshold must
instead be evaluated at every emitted frequency $\omega_n=n\Omega$,
where $\Omega=2\pi/P_b$ is the mean orbital angular frequency. Let
$P_n^{(0)}(e)$ denote the massless-reference quadrupole power in the
$n$th harmonic and define
\begin{equation}
\mathcal{R}_V(e,\mu c/\Omega)
\equiv
\frac{
\displaystyle
\sum_{n=1}^{\infty}
P_n^{(0)}(e)\,
\Theta(n\Omega-\mu c)
\left(
1-\frac{\mu^2c^2}{n^2\Omega^2}
\right)^{5/2}
}{
\displaystyle
\sum_{n=1}^{\infty}P_n^{(0)}(e)
}.
\label{eq:vector-harmonic-ratio}
\end{equation}
This quantity approaches unity in the massless limit. For a circular
quadrupole source, only the $n=2$ harmonic contributes at leading order,
and Eq.~\eqref{eq:vector-harmonic-ratio} reduces to the corresponding
$2\Omega$ threshold factor. Because the transverse and longitudinal
Proca harmonic weights have not been derived separately,
$\mathcal{R}_V$ remains a phenomenological harmonic-by-harmonic
prescription rather than an exact eccentric Proca luminosity.
$C_V$ is kept outside $\mathcal R_V$: the former is the unknown overall
normalization, whereas the latter describes the harmonic threshold and phase-space
activation relative to the massless reference spectrum.
}

{\color{blue}
Substituting the time derivatives of the standard Keplerian motion gives
the instantaneous massless-reference tensor power as a function of the
true anomaly $\psi$:
\begin{equation}
\begin{split}
P_T^{(0)}(\psi)
={}&
\frac{
8G_TG_{\rm orb}^{3}\mu_r^2M^3
}{
15c^5a^5(1-e^2)^5
}
(1+e\cos\psi)^4
\\
&\times
\left[
12(1+e\cos\psi)^2
+e^2\sin^2\psi
\right].
\end{split}
\label{eq:instantaneous-reference-power}
\end{equation}
}

{\color{blue}
This time-domain expression supplies the Keplerian reference quadrupole
power. It does not permit a single massive-vector threshold factor to be
pulled outside the eccentric-orbit average.
}

To obtain the secular decay rate, this expression is averaged over one
orbital period \(T\). In transitioning to the orbit-averaged power, we
invoke the adiabatic approximation \(a\ll\lambda\).

{\color{blue}
If the local $B$ and $T$ backgrounds vary negligibly during one orbit,
$m_v(B,T)$ may be treated as constant over that orbit. This does not
allow the massive-vector factor to be pulled outside the eccentric
spectrum, because the source still radiates at distinct $n\Omega$
harmonics. The Peters--Mathews result~\cite{PhysRev.131.435} determines
the summed massless-reference weights, whereas the massive-vector
threshold is retained through
Eq.~\eqref{eq:vector-harmonic-ratio}. Within the conditional long-range,
weak-coupling branch in which the orbit remains Keplerian to the retained
order, the secular luminosity is therefore
\begin{equation}
\begin{split}
\left\langle P_{\text{total}}\right\rangle
={}&
\frac{32}{5}
\frac{
G_TG_{\rm LR}^{3}\mu_r^2M^3
}{
c^5a^5(1-e^2)^{7/2}
}
\left(
1+\frac{73}{24}e^2+\frac{37}{96}e^4
\right)
\\
&\times
\left[
1+C_V\alpha_B
\mathcal{R}_V(e,\mu c/\Omega)
\right].
\end{split}
\label{eq:total-power-harmonic}
\end{equation}
The coupling structure is $G_TG_{\rm LR}^{3}$, rather than
$G_{\rm LR}^{4}$. The usual fourth power is recovered only in the GR
limit, where $G_T=G_{\rm LR}=G_{\rm bin}$.
}

\subsection{Polarization Signatures in Kaluza--Klein Gravity}
\label{sec:polarizations}

A key phenomenological prediction of Kaluza--Klein (KK) gravity is the presence of 
additional gravitational-wave (GW) polarizations beyond the two transverse tensor modes of 
General Relativity (GR). Metric theories of gravity in four dimensions can generically contain up to 
six independent GW polarizations, classified according to the $E(2)$ symmetry group of plane 
waves~\cite{Will2014, Nishizawa2009, Eardley:1973zz}.  
In KK gravity, this extended polarization content arises geometrically from the 
compactified fifth dimension, which produces a massive spin--1 vector field and a massless scalar field 
in addition to the usual spin--2 graviton~\cite{Jusufi2025KK, Liu2022_HigherDimGW}.  
In this subsection we summarize the tensor, vector, and scalar channels that propagate in 
four-dimensional spacetime and describe their observational signatures.\\

{\color{blue}
The $E(2)$ classification cited above applies directly to polarizations of the four-dimensional metric perturbation. The independent KK field $A_\mu$ has three local Proca polarizations, but these cannot be identified automatically with the standard metric-vector antenna patterns without deriving how $A_\mu$ enters the physical detector metric or exerts a direct force on detector matter. Likewise, the radion is massless only in the unscreened reference branch; the full chameleon equation is environment dependent. The radial field $h$ remains in the spectrum but is omitted here through the restricted assumption $\delta h=0$.}

\textbf{Tensor modes:}
    The massless spin--2 sector retains the two familiar transverse--traceless (TT) polarizations 
    $(+,\times)$ of GR. These modes propagate at the speed of light, satisfy $k^\mu h_{\mu\nu} = 0$, and
    exhibit the characteristic quadrupolar radiation pattern.\\

{\color{blue}
\textbf{Vector (spin--1) modes:}
    In a locally homogeneous broken phase, the KK vector field $A_\mu$ is a Proca field with three physical polarizations: two transverse and one longitudinal. Its local dispersion relation is
    \begin{equation}
    k^2 = \omega^2/c^2 - \mu^2,
    \end{equation}
    so a propagating mode requires $\omega>\mu c$. This establishes the kinematic mass threshold and subluminal group velocity above threshold. It does not, without a source calculation, establish a line-of-sight enhancement, a sharply peaked angular pattern, or the relative amplitudes of the longitudinal and transverse waves. Those quantities follow from the conserved source current and the complete Proca radiation solution and are left for future work.} \\

\textbf{Scalar Polarization (Spin-0):}
It is crucial to emphasize that while the scalar field does not manifest as an independent radiating metric degree of freedom in the pure Einstein frame, the physical breathing mode emerges naturally when transforming to the macroscopic Jordan frame. In this physical frame, the conformal coupling to matter is properly realized, allowing the massless scalar field $\delta\phi$ to excite the transverse breathing polarization, characterized by the metric perturbation:
\begin{equation}
h^{(b)}_{ij} \propto \delta\phi\,\delta_{ij}. \label{eq:breathing_mode}
\end{equation}
Physically, this produces an isotropic expansion and contraction of a ring of test masses in the plane orthogonal to the propagation direction. Note that while the radiative source is quadrupolar, the resulting wave acts as a breathing mode on the detector geometry due to the spin-0 nature of the field~\cite{Will2014, Liu2022_HigherDimGW}.
{\color{blue}
This breathing-mode statement describes the unscreened reference solution. In the chameleon theory, its amplitude and propagation are controlled by the environmental mass and by the source's effective scalar charge, neither of which has been calculated here for a neutron star.}
While this scalar breathing mode is a physically propagating degree of freedom, as shown in Appendix~\ref{app:scalar_degeneracy}, at leading order its
quadrupole contribution is degenerate with a constant rescaling in orbital-decay data considered alone. Independent polarization
measurements or conservative-sector observations can break this degeneracy. The explicit
scalar term is omitted from the binary-pulsar equations here because the adopted
vector-dominated limit takes the effective compact-object scalar charge to be negligible,
not because the breathing polarization is universally unobservable.
{\color{blue}
Any proposed breaking of this degeneracy through polarization data is conditional on first deriving the detector response for the relevant scalar coupling and environmental profile.}

\subsection{Detector Response and Observability}

{\color{blue}
The response of an interferometer depends on how each propagating field couples to the mirrors, beam splitter, laser frequency, and physical metric. Standard tensor and scalar-metric antenna patterns are well defined once the corresponding metric perturbations are specified~\cite{Nishizawa2009}. By contrast, the independent KK vector considered here acts through its effective matter current. Its measured signal would therefore require a separate derivation of the coupling-dependent test-mass acceleration, the differential arm response, and the finite-arm transfer function.

Dedicated spin--1 searches with gravitational-wave
interferometers explicitly construct such a
differential-force response for a specified baryonic
coupling~\cite{LIGOdarkphotonO3}. A complementary
approach was employed in the KAGRA O3GK search for
ultralight vector dark matter coupled to baryon minus
lepton number ($B-L$)~\cite{Abac:2024KAGRA}. The different
charge-to-mass ratios of the sapphire test masses and
fused-silica auxiliary mirrors enhance the expected
differential response in the auxiliary length channels,
highlighting the role of detector composition in searches
for spin--1 interactions. These response functions cannot
be imported unchanged into the present environment-dependent
KK model. The local Proca dispersion relation predicts a
propagation threshold and frequency-dependent phase velocity,
but it does not alone determine an interferometric strain
or a vector antenna pattern.

Accordingly, we do not claim that current LIGO--Virgo--KAGRA or future LISA polarization pipelines directly constrain the KK vector mode defined here, nor that a longitudinal signal must be line-of-sight enhanced. The observational statements in this work are limited to the field's local polarization count and dispersion. A detector-level prediction requires a dedicated response calculation and a consistent mapping between the macroscopic coupling $\alpha_B$, any kinetic-mixing-induced coupling, and the detector materials.}

\section{Binary System Evolution} 
\label{sec:BinaryEvolution}

Before proceeding with the orbital dynamics, it is helpful to clarify the notation used for the 
physical parameters. Throughout this work, we denote the reduced mass of the binary system as 
$\mu_r = m_1 m_2 / (m_1 + m_2)$, distinguishing it from the mass parameter of the massive KK 
vector mode, denoted by $\mu$. We also retain the speed of light $c$ in our kinematic 
expressions for clarity. The vector mass parameter $\mu$ is defined macroscopically as an inverse
length scale (physically corresponding to $m_v c/\hbar$), with reduced Compton wavelength
$\lambda=1/\mu$. The symbol $\lambda$ determines both the threshold
$\omega>\mu c=c/\lambda$ and the Yukawa interaction range, while
$\lambda_{\rm GW}$ is reserved for the gravitational-radiation wavelength.

{\color{blue}
For the Double Pulsar, $m_v$ and hence $\lambda$ must be evaluated from the actual local $B$ and $T$ profiles. The vacuum value cannot be inserted by setting $B=0$. All compact-binary formulas below are therefore conditional on a light environmental branch for which the relevant harmonics satisfy $n\Omega>\mu c$ and on the explicitly stated long-range approximation.}

The scalar radion contributes to the gravitational interaction through the coupling 
$\alpha = 1/3$, as derived in Sec.~\ref{sec:effective_potential}.  The compact-binary calculation is formulated in a vector-dominated limit with negligible effective neutron-star scalar charge and scalar radiation. The baseline gravitational coupling used in pulsar timing is calibrated by the binary timing observables, independently of the unscreened laboratory relation $G_{\rm obs}=G(1+\alpha)$; we denote it by $G_{\rm bin}\equiv G_{\rm timing}$.
Appendix~\ref{app:scalar_degeneracy} records the unscreened scalar result, whereas the orbital equations below describe the vector-dominated compact-binary limit.

Having established the modified radiation power, we now turn to the astrophysical consequences. 
The energy carried away by the gravitational waves comes at the expense of the binary's binding 
energy, leading to a secular evolution of the orbit. The two most direct observational probes 
of this back-reaction are (i) the rate of orbital period decay ($\dot{P}_b$) and (ii) the 
chirping of the gravitational-wave frequency ($\dot{f}_{\text{GW}}$). Both provide valuable 
channels to test KK modifications against binary pulsar data.

\subsection{Orbital Decay Rate}
\label{sec:OrbitalDecay}

As the binary system emits gravitational waves, it loses energy and the
orbit shrinks. The total orbital energy of the binary in the conditional
long-range Keplerian limit is
{\color{blue}
\begin{equation}
E_{\text{orb}}
=
-\frac{G_{\rm LR}\mu_rM}{2a}
\left[
1+\mathcal{O}\!\left(
\alpha_B\frac{a^2}{\lambda^2}
\right)
\right]
+E_0,
\label{eq:orbital-energy-long-range}
\end{equation}
}
where
\(\mu_r=m_1m_2/(m_1+m_2)\) is the reduced mass,
\(M=m_1+m_2\) is the total mass, and \(a\) is the orbital semi-major axis.

{\color{blue}
It is important to distinguish the two gravitational couplings entering
the binary calculation. The conservative motion is governed by
$G_{\rm orb}(a)$, whose long-range limit is $G_{\rm LR}$, whereas the
tensor luminosity is normalized by $G_T$. In the vector-dominated
reference branch adopted here, $G_T=G_{\rm bin}$; the repulsive vector
exchange modifies $G_{\rm orb}$ but does not renormalize the tensor source
coupling appearing in Eq.~\eqref{tensor}.
}

{\color{blue}
The conservative potential and its radial acceleration are
\begin{align}
\Phi(r)
&=
-\frac{G_{\rm bin}M}{r}
\left[
1-\alpha_Be^{-r/\lambda}
\right],
\label{eq:binary-yukawa-potential}
\\
a_r(r)
&=
-\frac{G_{\rm bin}M}{r^2}
\left[
1-\alpha_B
\left(
1+\frac{r}{\lambda}
\right)
e^{-r/\lambda}
\right].
\label{eq:binary-yukawa-force}
\end{align}
Thus, the coupling entering the circular-orbit force law is
\begin{equation}
G_{\rm orb}(a)
=
G_{\rm bin}
\left[
1-\alpha_B
\left(
1+\frac{a}{\lambda}
\right)
e^{-a/\lambda}
\right],
\label{eq:Gorb-yukawa}
\end{equation}
rather than
$G_{\rm bin}[1-\alpha_Be^{-a/\lambda}]$.
Short interaction ranges are not automatically excluded; they simply
require the appropriate range-dependent likelihood. The pulsar
calculation in this work is restricted to the conditional long-range
branch $a/\lambda\ll1$, for which
\begin{equation}
G_{\rm orb}(a)
=
G_{\rm LR}
+
\mathcal{O}\!\left(
\alpha_B\frac{a^2}{\lambda^2}
\right),
\qquad
G_{\rm LR}
\equiv
G_{\rm bin}(1-\alpha_B).
\label{eq:GLR-definition}
\end{equation}
In the same expansion, $E_0$ is an $a$-independent term of order
$G_{\rm bin}\alpha_B\mu_rM/\lambda$ and therefore does not affect the
force or energy balance, yielding
Eq.~\eqref{eq:orbital-energy-long-range}.
}

We briefly address the dynamical stability of the binary system. As
established in Eq.~\eqref{eq:total_potential}, the exchange of a massive
vector graviton between identical macroscopic bodies induces a repulsive
Yukawa potential. However, the system remains bound because the
attractive spin-2 tensor interaction dominates for \(\alpha_B\ll1\).
The repulsive vector component produces a small reduction of the
effective gravitational binding. During the dynamical inspiral, the
vector mode also supplies an additional positive-energy radiative
channel. Thus, the static vector force weakens the orbital binding,
whereas vector emission increases the total positive radiative flux.

{\color{blue}
The relative transverse and longitudinal contributions have not been
derived separately here; the final statement is understood only within
the positive-flux phenomenological luminosity ansatz of
Eq.~\eqref{eq:vector-harmonic-ratio}.
}

To derive the decay rate, we differentiate the orbital energy with
respect to time.

{\color{blue}
In general, a position-dependent conservative coupling
$G_{\rm orb}(a)$ produces terms proportional to
$\dot G_{\rm orb}$~\cite{DamourTaylor1991}. There is no universal
Solar-System requirement $\lambda\gtrsim10^{15}$~m: the allowed strength
depends on the interaction range and on the actual exclusion curve.
Here, $a/\lambda\ll1$ is imposed as a condition defining the long-range
pulsar branch, not inferred as a general fifth-force exclusion. Under
this assumption, Eq.~\eqref{eq:Gorb-yukawa} varies only at order
$\alpha_B(a/\lambda)^2$, and the leading timing calculation may use the
constant $G_{\rm LR}$.
}

{\color{blue}
This scale separation gives
\begin{equation}
\frac{dE_{\text{orb}}}{dt}
=
\frac{G_{\rm LR}\mu_rM}{2a^2}
\frac{da}{dt}
\left[
1+\mathcal{O}\!\left(
\alpha_B\frac{a^2}{\lambda^2}
\right)
\right].
\label{eq:dEda-long-range}
\end{equation}
}

{\color{blue}
The expression
$E_{\rm orb}=-G_{\rm orb}\mu_rM/(2a)$ is exact only for an
inverse-square interaction. Because the Yukawa correction introduces a
non-power-law potential, the standard virial theorem does not apply
exactly. Nevertheless, in the long-range regime $a\ll\lambda$, the
first force correction beyond $G_{\rm LR}$ is of order
$\alpha_B(a/\lambda)^2$, while the term linear in $a/\lambda$ in the
potential contributes only to the $a$-independent constant $E_0$.
Consequently, the non-Keplerian correction can be neglected at the order
retained here. This approximation agrees with the long-range limit of
the analytical treatment in Ref.~\cite{Alexander2018}.
}

The energy-balance condition requires the loss of orbital energy to equal
the total radiated power,
\(dE_{\rm orb}/dt=-P_{\rm total}\). In the vector-dominated
compact-binary limit, the effective compact-object scalar charge is
assumed to be negligible, so the scalar flux is omitted. Using
Eq.~\eqref{eq:total-power-harmonic} gives
{\color{blue}
\begin{equation}
\begin{aligned}
\frac{da}{dt}
={}&
-\frac{
64G_TG_{\rm LR}^{2}\mu_rM^2
}{
5c^5a^3(1-e^2)^{7/2}
}
\left(
1+\frac{73}{24}e^2+\frac{37}{96}e^4
\right)
\\
&\times
\left[
1+C_V\alpha_B\mathcal{R}_V(e,\mu c/\Omega)
+\mathcal{O}\!\left(
\alpha_B\frac{a^2}{\lambda^2}
\right)
\right].
\end{aligned}
\label{eq:adot-harmonic-long-range}
\end{equation}
}

\subsection{Gravitational-Wave Frequency Evolution}

The time evolution of the orbital angular frequency \(\omega_K\) is
governed by the conditional long-range form of Kepler's third law:
{\color{blue}
\begin{equation}
\omega_K^2
=
\frac{G_{\rm LR}M}{a^3}
\left[
1+\mathcal{O}\!\left(
\alpha_B\frac{a^2}{\lambda^2}
\right)
\right].
\label{eq:Kepler-long-range}
\end{equation}
}

{\color{blue}
Consistently with the approximation used above, contributions from
$\dot G_{\rm orb}$ enter only beyond the retained long-range order.
Differentiating Eq.~\eqref{eq:Kepler-long-range} therefore gives
\begin{equation}
\frac{d\omega_K}{dt}
=
-\frac{3}{2}
\sqrt{\frac{G_{\rm LR}M}{a^5}}\,
\frac{da}{dt}
\left[
1+\mathcal{O}\!\left(
\alpha_B\frac{a^2}{\lambda^2}
\right)
\right].
\label{eq:omegadot-from-adot}
\end{equation}
}

Substituting Eq.~\eqref{eq:adot-harmonic-long-range}, we obtain
{\color{blue}
\begin{equation}
\begin{split}
\frac{d\omega_K}{dt}
={}&
\frac{96}{5}
\frac{
G_TG_{\rm LR}^{5/2}\mu_rM^{5/2}
}{
c^5a^{11/2}(1-e^2)^{7/2}
}
\left(
1+\frac{73}{24}e^2+\frac{37}{96}e^4
\right)
\\
&\times
\left[
1+C_V\alpha_B\mathcal{R}_V(e,\mu c/\Omega)
+\mathcal{O}\!\left(
\alpha_B\frac{a^2}{\lambda^2}
\right)
\right].
\end{split}
\label{eq:omegadot-harmonic-long-range}
\end{equation}
}

To relate this result to the observable gravitational-wave signal, we
use the dominant-harmonic relation
\(f_{\rm GW}=2f=\omega_K/\pi\). Eliminating the semi-major axis in favor
of \(f_{\rm GW}\) gives
{\color{blue}
\begin{equation}
a(f_{\rm GW})
=
\left(
\frac{G_{\rm LR}M}
{\pi^2f_{\rm GW}^2}
\right)^{1/3}
\left[
1+\mathcal{O}\!\left(
\alpha_B\frac{a^2}{\lambda^2}
\right)
\right].
\label{eq:a-of-f-long-range}
\end{equation}
}

The frequency-evolution equation is consequently
{\color{blue}
\begin{equation}
\begin{aligned}
\frac{df_{\rm GW}}{dt}
={}&
\frac{
96\pi^{8/3}G_TG_{\rm LR}^{2/3}
\mu_rM^{2/3}
}{
5c^5(1-e^2)^{7/2}
}
f_{\rm GW}^{11/3}
\left(
1+\frac{73}{24}e^2+\frac{37}{96}e^4
\right)
\\
&\times
\left[
1+C_V\alpha_B\mathcal{R}_V
\!\left(
e,\frac{\mu c}{\pi f_{\rm GW}}
\right)
+\mathcal{O}\!\left(
\alpha_B\frac{a^2}{\lambda^2}
\right)
\right].
\end{aligned}
\label{eq:fdot-harmonic-long-range}
\end{equation}
}

{\color{blue}
In Eq.~\eqref{eq:fdot-harmonic-long-range},
$\Omega=\omega_K=\pi f_{\rm GW}$ inside the harmonic ratio. The
individual propagation thresholds are therefore
$n\pi f_{\rm GW}>c/\lambda$, rather than one universal step function
evaluated at a single eccentric-orbit frequency.
}

{\color{blue}
The coupling combination entering the frequency evolution is
$G_TG_{\rm LR}^{2/3}$. In the GR limit,
$G_T=G_{\rm LR}=G_{\rm bin}$, so the usual coefficient
$G_{\rm bin}^{5/3}$ and the standard scaling
$\dot f_{\rm GW}\propto f_{\rm GW}^{11/3}$ are recovered. In the
conditional long-range branch, the conservative modification is the
constant rescaling
$G_{\rm LR}=G_{\rm bin}(1-\alpha_B)$, while the radiative correction is
encoded in the harmonic sum $\mathcal R_V$. We do not infer a generic
negative-PN modulation by retaining an arbitrary exponential factor
inside otherwise Keplerian equations. A finite-range treatment would
instead require the full Yukawa orbital dynamics and the corresponding
range-dependent likelihood.
}

{\color{blue}
The Double Pulsar~\cite{Kramer_2021} is used below only to quote a
conditional sensitivity to $\alpha_B$ in this light, long-range,
universal-charge branch. This is not a general bound on the
Fermilab-calibrated magnetic scenario: the actual pulsar magnetic field
must first yield a sufficiently light local vector for at least the
contributing $n\Omega$ harmonics to propagate.
}

While the Hulse--Taylor pulsar (PSR B1913+16)
\cite{Weisberg_2016} is included for historical comparison, its intrinsic
orbital decay remains limited by residual systematic uncertainties after
Galactic kinematic corrections, making the Double Pulsar the cleaner
laboratory for probing these deviations.

{\color{blue}
Neither system, however, supplies an arbitrary-range fifth-force
exclusion curve.
}

Finally, instead of deriving the absence of vector dipole radiation
directly from a complete five-dimensional compact-object action, we
adopt a phenomenological universal-charge limit. For macroscopic,
unpolarized bulk matter confined to the four-dimensional brane, the
effective macroscopic charge-to-mass ratio is assumed to be constant,
\(q/m\simeq\mathrm{const}\). Under this assumption, the vector center of
charge coincides with the center of mass, and conservation of linear
momentum suppresses the acceleration of the vector dipole moment.
Consequently, only quadrupole and higher-order vector emissions are
retained in the orbital dynamics considered here.

{\color{blue}
No neutron-star scalar or vector charge calculation has been performed,
so this final statement remains an explicit assumption of the reference
model rather than an established strong-field result for
PSR J0737--3039.
}

\section{Observational Constraints}
\label{sec:constraints}

The modified gravitational-radiation formalism derived in the preceding
sections leads to direct observational consequences. In compact binary
systems, the loss of orbital energy through radiation produces a gradual
decay of the orbital period. Since the orbital-period derivative
$\dot P_b$ can be measured precisely in binary pulsars, it provides a
sensitive test of the conditional Kaluza--Klein compact-binary branch
considered here.

{\color{blue}
The tensor-radiation coupling and the conservative orbital coupling must
remain distinct in this comparison. From
Eq.~\eqref{eq:adot-harmonic-long-range},
\begin{equation}
\frac{da}{dt}
\propto
G_TG_{\rm LR}^{2}a^{-3}.
\end{equation}
Meanwhile, the conditional long-range form of Kepler's law gives
\begin{equation}
P_b
=
2\pi
\left(
\frac{a^3}{G_{\rm LR}M}
\right)^{1/2},
\qquad
\frac{\dot P_b}{P_b}
=
\frac{3}{2}\frac{\dot a}{a},
\end{equation}
where $G_{\rm LR}$ is constant at the retained order. Eliminating the
semi-major axis at a fixed observed orbital period therefore gives
\begin{equation}
\left|\dot P_b\right|
\propto
G_TG_{\rm LR}^{2/3}.
\label{eq:Pbdot-coupling-scaling}
\end{equation}
In the vector-dominated reference branch,
\begin{equation}
G_T=G_{\rm bin},
\qquad
G_{\rm LR}=G_{\rm bin}(1-\alpha_B).
\label{eq:timing-coupling-identifications}
\end{equation}
}

{\color{blue}
For an eccentric source, the vector luminosity is not evaluated at one
frequency. It is represented by the harmonic luminosity ratio
$\mathcal R_V(e,\mu c/\Omega)$ defined in
Eq.~\eqref{eq:vector-harmonic-ratio}. Here
$\mu=m_vc/\hbar$ is the local vector inverse-Compton-length parameter
introduced in Eq.~\eqref{eq:harmonic-local-wavenumber}, and is distinct
from the bare symmetry-breaking parameter $\mu_\phi$. The harmonic ratio
$\mathcal R_V$ must also be distinguished from the magnetic-response
ratio $\mathcal R_B(\mathcal E)$.
}

Evaluated at the same observed orbital period \(P_b\), the ratio between
the KK prediction and the GR prediction is therefore
{\color{blue}
\begin{equation}
\begin{aligned}
\frac{(\dot P_b)_{\rm KK}}
     {(\dot P_b)_{\rm GR}}
={}&
\frac{G_T}{G_{\rm bin}}
\left(
\frac{G_{\rm LR}}{G_{\rm bin}}
\right)^{2/3}
\left[
1+C_V\alpha_B
\mathcal R_V(e,\mu c/\Omega)
\right]
\\
&+
\mathcal O\!\left(
\alpha_B\frac{a^2}{\lambda^2}
\right)
\\
={}&
(1-\alpha_B)^{2/3}
\\
&\times
\left[
1+C_V\alpha_B
\mathcal R_V(e,\mu c/\Omega)
\right]
+
\mathcal O\!\left(
\alpha_B\frac{a^2}{\lambda^2}
\right).
\end{aligned}
\label{eq:ratio_final}
\end{equation}
}

The observational analysis uses the vector-dominated compact-binary
limit of Sec.~\ref{sec:BinaryEvolution}, with the timing-calibrated
baseline \(G_{\rm bin}\) and an assumed negligible effective
compact-object scalar charge.

{\color{blue}
The conservative Yukawa force contains the factor
$(1+a/\lambda)e^{-a/\lambda}$, as shown in
Eq.~\eqref{eq:binary-yukawa-force}. Consequently,
\begin{equation}
G_{\rm orb}(a)
=
G_{\rm bin}
\left[
1-\alpha_B
\left(
1+\frac{a}{\lambda}
\right)
e^{-a/\lambda}
\right].
\label{eq:orbital-effective-coupling}
\end{equation}
Only in the explicitly assumed long-range limit does this reduce to
\begin{equation}
G_{\rm orb}(a)
=
G_{\rm LR}
+
\mathcal O\!\left(
\alpha_B\frac{a^2}{\lambda^2}
\right),
\qquad
G_{\rm LR}
=
G_{\rm bin}(1-\alpha_B).
\label{eq:long-range-coupling}
\end{equation}
Within this limit, the departure from the GR timing baseline is
controlled by the macroscopic vector coupling $\alpha_B$.
}

For binary pulsars such as the Hulse--Taylor system
(PSR B1913+16) and the Double Pulsar
(PSR J0737--3039), the characteristic orbital separation is
\(a\sim10^9\,\mathrm{m}\).

There is no universal Solar-System condition requiring
$\lambda\gg a$ or $\lambda\gtrsim10^{15}\,\mathrm{m}$ independently of
$\alpha_B$; the relevant exclusions form range-dependent curves. The
analysis below therefore imposes $a/\lambda\ll1$ only as the definition
of the conditional long-range branch. Short-range interactions are not
automatically excluded, but they are not constrained by the approximation
used here and require a separate finite-range orbital likelihood.

The environmental mass supplies an additional and decisive condition. In
the magnetically dominated approximation,
Eq.~\eqref{eq:microgauss-mass-scaling} gives
\begin{equation}
m_v(B_{\rm EM};\mathcal E_{\rm DP})
\simeq
6.9\times10^{-13}\,\mathrm{eV}\,
\sqrt{\mathcal R_B(\mathcal E_{\rm DP})}
\left(
\frac{B_{\rm EM}}{1\,\mu\mathrm{G}}
\right),
\label{eq:double-pulsar-magnetic-scaling}
\end{equation}
where $\mathcal E_{\rm DP}$ denotes the local Double-Pulsar environment.
For an unsuppressed continuation of the Fermilab response,
$\mathcal R_B(\mathcal E_{\rm DP})=1$, a microgauss field gives
$m_v\simeq6.9\times10^{-13}\,\mathrm{eV}$. This corresponds to a reduced
Compton wavelength of order $3\times10^5\,\mathrm{m}$ and lies far above
the characteristic Double-Pulsar harmonic energy,
$\mathcal O(10^{-18})\,\mathrm{eV}$. That branch is therefore both
short ranged relative to the orbit and kinematically unable to radiate
at the relevant harmonics.

The actual profiles $B_{\rm EM}(x)$, $T(x)$, and
$\mathcal R_B[\mathcal E(x)]$ around the pulsars must therefore be used.
For the Double-Pulsar period, $\hbar\Omega\simeq4.7\times10^{-19}$~eV.
In the magnetically dominated approximation, the propagation condition at the $n$th
harmonic therefore requires
\begin{equation}
\mathcal R_B(\mathcal E_{\rm DP})
\lesssim
1.9\times10^{-12}
\left(\frac{n}{2}\right)^2
\left(\frac{1\,\mu\mathrm{G}}{B_{\rm EM}}\right)^2.
\label{eq:DP-response-suppression}
\end{equation}
Thus a characteristic $1\,\mu\mathrm{G}$ field requires approximately
$\mathcal R_B(\mathcal E_{\rm DP})\lesssim2\times10^{-12}$ for the dominant
quadrupole harmonics. This estimate quantifies how strongly the quasistatic response must
differ from its Fermilab calibration unless thermal restoration supplies the light branch. No microscopic calculation is provided in the present work
that establishes the evolution from the Fermilab calibration
$R_B(E_F)=1$ to the response-suppressed Double-Pulsar branch,
which requires approximately
$R_B(E_{\rm DP})\lesssim2\times10^{-12}$ for
$B_{\rm EM}\simeq1\,\mu{\rm G}$ at the dominant harmonics.
The timing result derived below applies only to a separate environmental
light branch satisfying
\begin{equation}
\frac{a}{\lambda}\ll1,
\qquad
n\Omega>\mu c
\end{equation}
for the harmonics that contribute. It is not a constraint on the
unsuppressed Fermilab-calibrated magnetic branch.

\subsection{Binary Pulsar Analysis and Conditional
Long-Range Sensitivity}

To place a conditional sensitivity on the macroscopic coupling parameter
$\alpha_B$, we use timing data from the Hulse--Taylor pulsar
(PSR B1913+16) and the Double Pulsar (PSR J0737--3039). The ratios
\begin{equation}
R_{\rm obs}
=
\frac{\dot P_{\rm obs}}{\dot P_{\rm GR}}
\end{equation}
used below are intrinsic timing ratios after applying the relevant
external astrophysical corrections.

\paragraph{Hulse--Taylor Pulsar (PSR B1913+16):}
We adopt the timing analysis of Weisberg and Huang
\cite{Hulse1975,Weisberg_2016}, for which
\begin{equation}
\left[
\frac{(\dot P_b)_{\rm obs}}
     {(\dot P_b)_{\rm GR}}
\right]_{\rm HT}
=
0.9983\pm0.0016.
\end{equation}
The intrinsic orbital decay of B1913+16 remains limited by residual
systematic uncertainty in the Galactic kinematic corrections, including
the Shklovskii effect~\cite{Shklovskii1970} and the Galactic acceleration
model. We therefore retain this system for comparison but do not use it
for the primary numerical sensitivity.

\paragraph{Double Pulsar (PSR J0737--3039A/B):}
Following the 16-year timing analysis by Kramer et al.
\cite{Kramer_2021}, the intrinsic ratio is
\begin{equation}
\left[
\frac{(\dot P_b)_{\rm obs}}
     {(\dot P_b)_{\rm GR}}
\right]_{\rm DP}
=
0.999963\pm0.000063.
\end{equation}
With eccentricity \(e\simeq0.088\), this system provides the more precise
timing benchmark.

In the conditional long-range regime \(a\ll\lambda\), the
timing-calibrated coupling ratio is
{\color{blue}
\begin{equation}
\frac{G_{\rm LR}}{G_{\rm bin}}
=
1-\alpha_B.
\end{equation}
}
The corresponding Keplerian prefactor expands as
{\color{blue}
\begin{equation}
\left(
\frac{G_{\rm LR}}{G_{\rm bin}}
\right)^{2/3}
=
(1-\alpha_B)^{2/3}
\simeq
1-\frac{2}{3}\alpha_B.
\label{eq:revised-Keplerian-prefactor}
\end{equation}
}

For the numerical reference benchmark, we choose the Proca normalization
$C_V=1$ and assume that the vector-radiation channel is fully active at every
relevant eccentric harmonic, so that
{\color{blue}
\begin{equation}
\mathcal R_V(e,\mu c/\Omega)
\longrightarrow
1.
\end{equation}
}

{\color{blue}
The corresponding vector-dominated timing ratio and its leading
expansion are
\begin{equation}
\begin{aligned}
R_{\rm KK}
&=
(1-\alpha_B)^{2/3}(1+C_V\alpha_B)
\\
&\simeq
1+\frac{1}{3}\alpha_B
+\mathcal O(\alpha_B^2).
\end{aligned}
\label{eq:fully-active-timing-ratio}
\end{equation}
where the second line uses $C_V=1$. In this fully active normalization,
the additional positive vector luminosity
slightly dominates over the conservative reduction of the orbital
coupling, giving $R_{\rm KK}>1$.
}

{\color{blue}
More generally, expansion of Eq.~\eqref{eq:ratio_final} gives
\begin{equation}
R_{\rm KK}
=
1+
\alpha_B
\left[
C_V\mathcal R_V(e,\mu c/\Omega)-\frac{2}{3}
\right]
+
\mathcal O\!\left(
\alpha_B^2,
\alpha_B\frac{a^2}{\lambda^2}
\right).
\label{eq:RKK-general-linear}
\end{equation}
Thus, the sign and strength of the timing correction depend on both the
independent Proca normalization and the harmonic activation factor. In
particular, $C_V\mathcal R_V\simeq2/3$ produces a leading-order
cancellation, so the value inferred below is not a general or necessarily
conservative bound.
}

{\color{blue}
The fully active $C_V=1$ expression is only a conditional light-branch
normalization benchmark. If only some eccentric harmonics satisfy the threshold,
Eq.~\eqref{eq:ratio_final} must be evaluated using the full
$\mathcal R_V(e,\mu c/\Omega)$. If none propagate, the
vector-radiation factor is absent. Moreover, if the same environmental
mass gives $\lambda\lesssim a$, the long-range conservative expression
is inapplicable and no sensitivity can be inferred from
Eq.~\eqref{eq:fully-active-timing-ratio}.
}

To obtain a conditional sensitivity from the Double Pulsar, we compare
the $C_V=1$, fully active benchmark with
$R_{\rm obs}=0.999963\pm0.000063$. Because this benchmark predicts a
positive deviation, the appropriate one-sided $1\sigma$ condition is
\begin{equation}
R_{\rm KK}-1
\leq
(0.999963+0.000063)-1
=
2.6\times10^{-5}.
\label{eq:DP-positive-allowance}
\end{equation}
Solving Eq.~\eqref{eq:fully-active-timing-ratio} gives the conditional
one-sigma benchmark sensitivity:
\begin{equation}
\alpha_B
\lesssim
7.8\times10^{-5}.
\label{eq:conditional-alphaB-sensitivity}
\end{equation}

{\color{blue}
This is a $1\sigma$ conditional sensitivity for the normalization choice
$C_V=1$ in the fully active, long-range, universal-charge branch of the
phenomenological Proca-luminosity ansatz. It is not a general or necessarily
conservative exclusion of the environment-dependent theory and does not
apply to the unsuppressed Fermilab-calibrated magnetic branch.
}

{\color{red}
The quoted sensitivity additionally assumes that the environmental mass
profile varies slowly over the local wavelength of every contributing
harmonic:
\begin{equation}
k_nL_m\gg1.
\label{eq:pulsar-WKB-condition}
\end{equation}
Here $k_n$ and $L_m$ are defined in
Eqs.~\eqref{eq:harmonic-local-wavenumber} and
\eqref{eq:mass-gradient-scale}. If this condition fails, particularly
near an emission threshold or across a magnetic or thermal transition,
the homogeneous-mass Proca-luminosity ansatz is not applicable. The full
spatially varying Proca problem, together with the exact constraint
\eqref{eq:exact-variable-mass-constraint}, must then be solved, and the
quoted value of $\alpha_B$ cannot be inferred.
}

The standard Peters--Mathews eccentric enhancement is retained in the
reference tensor luminosity, while the massive-vector threshold is
applied harmonic by harmonic through $\mathcal R_V$. Because the
separate transverse and longitudinal Proca harmonic weights have not
been derived, we do not claim that an exact eccentric Proca result has
been included. In the normalization benchmark $C_V=1$ and
$\mathcal R_V\to1$, the
common massless-reference eccentric factor cancels in the timing ratio,
yielding Eq.~\eqref{eq:conditional-alphaB-sensitivity}.

The Double Pulsar therefore supplies the most precise timing input used
in this work.

{\color{blue}
Its result is quoted only as the conditional sensitivity
$\alpha_B\lesssim7.8\times10^{-5}$ under the $C_V=1$ light-branch,
long-range, fully active, universal-charge, negligible-scalar-charge, and local-WKB
assumptions specified above. The Hulse--Taylor system is retained for
historical comparison but does not determine the reported numerical
value.
}

{\color{blue}
We do not display a universal $(\alpha_B,\lambda)$ exclusion plot. The
condition
$\lambda\gtrsim10^{15}\,\mathrm{m}$ is not a model-independent
Solar-System limit, and short ranges are not automatically excluded. A
valid two-dimensional figure would require the actual range-dependent
Solar-System, laboratory, and pulsar likelihoods together with the
environmental mapping $m_v(B_{\rm EM},T;\mathcal E)$. In their absence,
only the conditional long-range one-parameter sensitivity is retained.
}
\subsection{Consistency of the Adiabatic Approximation}

{\color{blue}
The adiabatic approximation is a condition on the branch being analyzed, not a consequence of a universal Solar-System lower bound on $\lambda$. In the conditional regime $a/\lambda\ll1$, the Yukawa force factor obeys
\begin{equation}
\left(1+\frac{a}{\lambda}\right)e^{-a/\lambda}
=1-\frac{1}{2}\frac{a^2}{\lambda^2}
+\mathcal O\!\left(\frac{a^3}{\lambda^3}\right),
\end{equation}
so the first finite-range correction to the conservative force is quadratic in $a/\lambda$. If the local magnetic and thermal backgrounds are also approximately stationary over an orbital period, $m_v(B,T)$ and $G_{\rm LR}$ may be treated as constant at the retained order. This provides the internal justification for the long-range timing calculation. For a short-range branch or a rapidly varying environmental profile, the full Yukawa dynamics and the variable-mass Proca constraint must instead be solved; the present adiabatic equations do not apply.}

\section{Propagation Effects and Time Delay}
\label{sec:phase_modification}

\noindent
{\color{blue}
A locally massive KK vector has a frequency-dependent group velocity in a region where its mass can be treated as approximately constant. This supplies a possible propagation signature at the field level. However, an observable arrival-time or polarization signal additionally requires the vector to be produced, to remain above threshold along its path, and to have a derived detector response. We therefore present the following equations as reference Proca kinematics rather than as a distinctive detection claim or direct evidence for an extra dimension.}

\subsection{Dispersion Relation and Propagation Speed of the KK Vector Mode}

In the Kaluza--Klein framework, the massive vector graviton $\bar{A}_\mu$ obeys the Proca-type equation derived from the linearized field equations in the vacuum limit:
\begin{equation}
(\Box - \mu^2)\bar{A}_\mu = 0,
\label{eq:proca}
\end{equation}
For a monochromatic plane wave solution $\bar{A}_\mu \sim e^{i(kx - \omega t)}$, the dispersion relation follows immediately:
\begin{equation}
k^2 = \frac{\omega^2}{c^2} - \mu^2.
\label{eq:dispersion}
\end{equation}

{\color{blue}
Equations~\eqref{eq:proca} and \eqref{eq:dispersion} apply within a homogeneous patch with constant $\mu=m_vc/\hbar$. When $m_v(B,T)$ varies, they are only local WKB relations; the full equation and the constraint $\nabla_\mu(m_v^2\bar A^\mu)=0$ must be propagated through the environmental profile.}

The phase velocity $v_p$ and group velocity $v_g$ are then:
\begin{align}
v_p &= \frac{\omega}{k} = c \left[1 + \frac{\mu^2 c^2}{2\omega^2} + \mathcal{O}\!\left(\frac{\mu^4 c^4}{\omega^4}\right)\right], \label{eq:v_phase} \\
v_g &= \frac{d\omega}{dk} = c \left[1 - \frac{\mu^2 c^2}{2\omega^2} + \mathcal{O}\!\left(\frac{\mu^4 c^4}{\omega^4}\right)\right]. \label{eq:v_group}
\end{align}

Thus, the propagation speed of the massive vector graviton is frequency-dependent: waves with lower frequencies ($\omega \gtrsim \mu c$) travel slower than those with higher frequencies. In the limit $\omega < \mu c$, the wavenumber becomes imaginary, leading to exponential damping $\sim e^{-\sqrt{\mu^2 - \omega^2/c^2} \, r}$.

\subsection{Propagation of the Massive Vector Graviton in a Cosmological Background}
\label{subsec:cosmo_propagation}

In theories where gravitation is mediated by massive fields, the propagation speed becomes frequency-dependent, leading to potentially observable deviations from General Relativity (GR), as extensively analyzed in the literature \cite{Nishizawa2016}. Such effects are particularly relevant in the context of Kaluza-Klein (KK) gravity, where additional massive spin-1 and spin-0 modes emerge from compactified extra dimensions. Here we outline the theoretical framework for the propagation of the massive vector graviton in an expanding cosmological background, adapting the standard treatment of Will \cite{PhysRevD.57.2061} to our setting.

{\color{blue}
The adaptation below uses only the kinematics of a massive dispersion relation. Bounds obtained for a massive spin-2 metric graviton cannot be transferred directly to the independent spin-1 field considered here.}

We consider a homogeneous and isotropic Friedmann--Robertson--Walker (FRW) spacetime with line element \cite{Misner:1973Gravitation}
\begin{equation}
ds^{2} = -c^2 dt^{2} + a^{2}(t)\left[ d\chi^{2} + \Sigma^{2}(\chi)(d\theta^{2} + \sin^{2}\theta\,d\phi^{2}) \right] \, ,
\label{eq:FRW_metric}
\end{equation}
where \(a(t)\) is the cosmic scale factor and \(\Sigma(\chi) = \chi\) for a spatially flat universe. A massive vector graviton with an effective vacuum mass parameter \(\mu = 1/\lambda\) propagating radially from an emitter at comoving distance \(\chi_e\) to a detector at \(\chi = 0\) obeys the modified wave dispersion relation
\begin{equation}
\omega^{2} = k^{2}c^{2} + \mu^{2}c^{2} \, ,
\end{equation}
where \(\omega\) is the angular frequency and \(k\) is the wavenumber. In the local inertial frame, the group velocity \(v_g = d\omega/dk\) of the massive mode is given by the dimensionless ratio
\begin{equation}
\frac{v_g}{c} = \sqrt{1 - \frac{\mu^{2}c^{2}}{\omega^{2}}} = \sqrt{1 - \left(\frac{c}{2\pi \lambda f}\right)^{2}} \approx 1 - \frac{1}{2}\left(\frac{c}{2\pi \lambda f}\right)^{2} \, ,
\label{eq:group_velocity}
\end{equation}
where we have explicitly used the reduced Compton wavelength \(\lambda = 1/\mu\) and the ordinary frequency \(f = \omega/2\pi\). This ensures that \(v_g/c \to 1\) in the high-frequency limit, recovering the massless GR behavior. 

{\color{blue}
Here ``vacuum mass'' means a constant reference mass along the propagation path. It must not be identified automatically with either the Fermilab mass or the local mass near a pulsar.}

For cosmological sources, the time delay between two massive modes emitted at frequencies \(f_e\) and \(f_e'\) from the same source is modified by the mass. Working in the FRW background and assuming the high-frequency regime (\(2\pi f \gg \mu c\)), one integrates the propagation time to find the arrival-time relation
\begin{equation}
\Delta t_a = (1+Z)\left[ \Delta t_e + \frac{D c}{8\pi^2 \lambda^{2}} \left( \frac{1}{f_e^{2}} - \frac{1}{f_e^{\prime 2}} \right) \right] \, ,
\label{eq:arrival_delay}
\end{equation}
where \(Z = a_0/a(t_e) - 1\) is the cosmological redshift, \(\Delta t_e\) is the emission-time difference, and
\begin{equation}
D \equiv \frac{1+Z}{a_0} c \int_{t_e}^{t_a} a(t)\,dt
\end{equation}
is a cosmological distance measure (with units of length) that reduces to \(D \simeq c Z/H_0\) for small redshifts. 

{\color{blue}
Equation~\eqref{eq:arrival_delay} is the constant-mass reference result. For an environment-dependent inverse Compton length $\mu(z)=m_v[B(z),T(z)]c/\hbar$, the high-frequency propagation delay between two observed frequencies $f_1$ and $f_2$ is instead
\begin{equation}
\Delta t_{12}^{\rm prop}
\simeq
\frac{c^2}{8\pi^2}
\left(\frac{1}{f_1^2}-\frac{1}{f_2^2}\right)
\int_0^{Z}
\frac{\mu^2(z)}{(1+z)^2H(z)}\,dz,
\label{eq:environmental-delay}
\end{equation}
where $H(z)$ is the Hubble expansion rate. Equation~\eqref{eq:environmental-delay} assumes the local WKB and above-threshold conditions hold along the entire path. A quantitative prediction therefore requires the environmental mass profile, rather than one constant laboratory-calibrated value.}

Equation~\eqref{eq:arrival_delay} indicates that low-frequency modes travel slower than high-frequency ones, causing a cumulative phase shift in the observed gravitational waveform.
{\color{blue}
We do not apply the LIGO/Virgo bound on a massive spin-2 graviton, $m_g\lesssim1.2\times10^{-22}$~eV, to this spin-1 field. That bound is obtained from a tensor-metric waveform and does not constrain a directly coupled Proca mode without a separate generation, propagation, and detector-response model. Accordingly, it cannot be used to corroborate either the interaction range or the adiabatic approximation of the present framework.}

{\color{blue}
The propagation calculation is complementary to the conditional pulsar sensitivity only at a conceptual level. The near-zone analysis depends on the local mass and on $\alpha_B$, while a wave-zone delay depends on the full line-of-sight profile in Eq.~\eqref{eq:environmental-delay}. Neither observable yields a clean mass--coupling separation until the source charges, environmental branch, and vector detector response have been specified. Existing studies of massive vectors in other theories may motivate such a calculation, but their bounds or polarization responses cannot be imported directly. A dedicated analysis for the present KK-inspired model is left for future work.}

\section{Precision Particle Physics: The Muon $g-2$ in Magnetized Environments}

{\color{blue}
Having analyzed the conditional reference limit
$T\simeq0$ and $B_{\rm EM}\simeq0$, in which the vector can remain ultralight, we now turn to the localized precision physics of a magnetized laboratory environment. The zero-field construction is not assumed to describe every physical vacuum or compact-binary environment; it is the environmental light branch defined in the preceding sections.
}

From this point forward, we work within the microscopic Yukawa-aligned low-energy interaction limit, distinct from the macroscopic $\alpha_B$ sector used in the compact-binary analysis.

{\color{blue}
The EFT terminology in this section refers to the effective fermion--vector interaction vertices. It does not mean that the quasistatic magnetic-response coefficient is an ordinary Wilson coefficient that can be extrapolated to the muon energy scale.
}

{\color{blue}
As established in Sec.~II, the physical electromagnetic response is parameterized by
$\Xi_B(\mathcal E)$. In the Fermilab reference environment
$\mathcal E_F$, the magnetic contribution to the symmetry-breaking potential is
\begin{equation}
-\frac{\Xi_{B,F}}{2}
B_{\rm EM,F}^2
|\tilde\phi|^2,
\end{equation}
where
\begin{equation}
B_{\rm EM,F}
\simeq
1.45\,\mathrm{T},
\qquad
\Xi_{B,F}
\simeq
2.5\times10^{-5}\,\mathrm{eV}^{-2}.
\end{equation}
Together with the illustrative vacuum parameters specified in
Sec.~II, this calibrates
\begin{equation}
m_{v,F}
\equiv
m_v(B_{\rm EM,F},T\simeq0;\mathcal E_F)
\simeq
10^{-2}\,\mathrm{eV}.
\end{equation}
This is a quasistatic constitutive calibration of the local condensate response, rather than a prediction obtained by extrapolating a conventional local operator to the muon scale.
}

{\color{blue}
In a minimal illustrative kinetic-mixing decomposition one may write
\begin{equation}
\Xi_{B,F}
=
\xi\epsilon^2,
\end{equation}
with, for example,
$\xi=2.5\times10^7\,\mathrm{eV}^{-2}$ and
$\epsilon=10^{-6}$. This split is not required by the muon calculation and is not claimed to constitute an allowed microscopic benchmark. In particular, the loop result does not determine $\xi$, $\epsilon$, or
$\Xi_{B,F}$, and it does not validate an environment-independent continuation of the Fermilab response.
}

The muon anomalous-magnetic-moment calculation is performed in the kinematic regime
\begin{equation}
m_v
\ll
m_\mu.
\end{equation}
Since both the ultralight reference mass and the illustrative Fermilab mass satisfy this inequality by many orders of magnitude, the one-loop contribution is insensitive to the precise vector mass.

{\color{blue}
Consequently, the $(g-2)_\mu$ measurement constrains the net physical vector--muon coupling introduced below; it neither requires nor provides evidence for magnetic mass amplification. The magnetic configuration defines a distinct local reference environment, while the numerical coupling ceiling obtained from $(g-2)_\mu$ would be the same for any branch satisfying $m_v\ll m_\mu$.
}
\subsection{Yukawa-Aligned Geometric Coupling}

To compute the phenomenological footprint of this vector mode, we must define its interaction with Standard Model fermions $\psi_f$. Drawing inspiration from higher-dimensional geometric split-fermion models \cite{ArkaniHamed:1999dc}, the effective 4D gauge coupling is determined by the overlap integral of the zero-mode fermion wavefunction and the bulk gauge field profile along the extra dimension. 

If both the 4D Yukawa couplings (which generate fermion masses) and the effective 4D gauge couplings are governed by the same wavefunction overlap integral, the geometric vector coupling naturally aligns with the Electroweak Symmetry Breaking (EWSB) sector. Consequently, the effective geometric coupling to a fermion $f$ is proportional to its Standard Model bare mass $m_f$:
\begin{equation} 
    g_f = g_\mu \left( \frac{m_f}{m_\mu} \right) \, ,
    \label{eq:mass_dependent_coupling}
\end{equation}
where $g_\mu$ acts as the effective geometric coupling to the muon.

{\color{blue}
For clarity, Eq.~\eqref{eq:mass_dependent_coupling} defines the Yukawa-aligned component $g_f^{Y}$. If the kinetic mixing introduced in Sec.~II is retained as a propagating interaction, diagonalization also induces an electromagnetic-current contribution. The coupling entering a physical fermion vertex is then
\begin{equation}
g_f^{\rm phys}=g_f^{Y}+\epsilon e Q_f,
\qquad
g_f^{Y}=g_\mu^{Y}\frac{m_f}{m_\mu},
\label{eq:physical-fermion-coupling}
\end{equation}
where $Q_f$ is the electric charge in units of $e$. Accordingly, the interaction Lagrangian is
\begin{equation}
\mathcal{L}_{\rm int}
=-\sum_f g_f^{\rm phys}\,
\bar\psi_f\gamma^\mu\psi_f\,\bar A_\mu.
\label{eq:physical-interaction}
\end{equation}
The Yukawa alignment is a low-energy phenomenological ansatz. Conservation of each diagonal vector current in the QED limit is sufficient for the loop calculation below, but the ansatz alone does not constitute a UV derivation of the current or of the full gauge structure.}

\subsection{One-Loop Calculation and Precision Constraints}

The anomalous magnetic moment $a_\mu = (g-2)_\mu/2$ is extracted from the vertex function $\Gamma^\alpha(p', p)$. At one-loop order, the exchange of the dynamically massive vector graviton $\bar{A}_\mu$ yields a vertex correction. Using standard Feynman rules, the anomaly is the static limit of the Pauli form factor, $a_\mu \equiv F_2(0)$. By performing the Dirac algebra and symmetric integration over the loop momentum, the exact one-loop result is \cite{Leveille:1977rc}:
\begin{equation}
    a_\mu = \frac{g_\mu^2}{8\pi^2} \int_0^1 dz \frac{2z^2(1-z)}{z^2 + (1-z)(m_v(B)/m_\mu)^2} \, .
\end{equation}

{\color{blue}
In this subsection, $g_\mu$ denotes the net physical coupling
$g_\mu^{\rm phys}=g_\mu^{Y}-\epsilon e$ from Eq.~\eqref{eq:physical-fermion-coupling}. Thus, the magnetic-moment measurement constrains this combination rather than $g_\mu^{Y}$ and $\epsilon$ separately.}

Despite the magnetic amplification of the vector mass to $m_v(B) \sim \mathcal{O}(10^{-2})$ eV in the storage ring, it remains ultralight compared to the muon mass ($m_v \ll m_\mu$). Taking the kinematic limit $(m_v/m_\mu)^2 \to 0$, the loop integral simplifies, and the contribution to the muon anomalous magnetic moment converges to:
\begin{equation}
    \Delta a_\mu \approx \frac{g_\mu^2}{8\pi^2} \, .
    \label{one-loop}
\end{equation}

Historically, the $(g-2)_\mu$ measurement was treated as an anomaly. However, the theoretical and experimental landscape shifted significantly. With the convergence between updated Lattice QCD calculations (WP25) \cite{Aliberti:2025WP25} and the final Fermilab precision results \cite{Aguillard:2025FinalGm2}, the Standard Model predictions and experimental data are now consistent within the current theory and experimental uncertainties. As a result, $a_\mu$ acts as an exceptionally restrictive precision laboratory.

{\color{blue}
Numerically, the representative WP25 prediction and the final experimental world average give a difference of approximately
\begin{equation}
a_\mu^{\rm exp}-a_\mu^{\rm SM}
\simeq (3.9\pm6.4)\times10^{-10}.
\label{eq:current-g2-difference}
\end{equation}
The positive one-sigma headroom in Eq.~\eqref{eq:current-g2-difference} would give $g_\mu\lesssim2.9\times10^{-4}$, while using the combined uncertainty alone gives $g_\mu\lesssim2.2\times10^{-4}$. A recent determination of the leading-order hadronic vacuum polarization
combines lattice QCD with experimental input at long distances
\cite{Boccaletti:2026HVP}. Using the resulting Standard Model prediction
and the same experimental world average gives
$a_\mu^{\rm exp}-a_\mu^{\rm SM}\simeq (1.95\pm3.88)\times10^{-10}$.
Applying the same positive one-sigma criterion then yields
$|g_\mu|\lesssim 2.15\times10^{-4}$, compared with
$2.9\times10^{-4}$ for WP25. To retain direct continuity with the numerical scans in this work, we also quote the deliberately conservative legacy envelope $\Delta a_\mu<25\times10^{-10}$, corresponding to
\begin{equation}
g_\mu\lesssim4.4\times10^{-4}.
\label{eq:conservative-gmu-bound}
\end{equation}
The last number is therefore a conservative phenomenological ceiling, not the current one-sigma limit.}

Crucially, this theoretical constraint is kinematically locked. The environmental dependence of $m_v(B)$ introduces no instability into our $(g-2)$ observables. Whether the vector mass rests at its cosmological baseline or scales up in the Fermilab vacuum, the ratio $(m_v / m_\mu)^2 \lesssim 10^{-20}$ remains completely negligible. Hence, the kinematic limit leading to Eq.~\eqref{one-loop} is an excellent approximation across all environments probed by the $(g-2)$ measurement.

{\color{blue}
This mass insensitivity is also why the $(g-2)_\mu$ ceiling cannot be used as evidence for magnetic amplification: the same loop limit would be obtained for any $m_v\ll m_\mu$.}

\begin{figure}[h!]
\includegraphics[width=0.3 \textwidth]{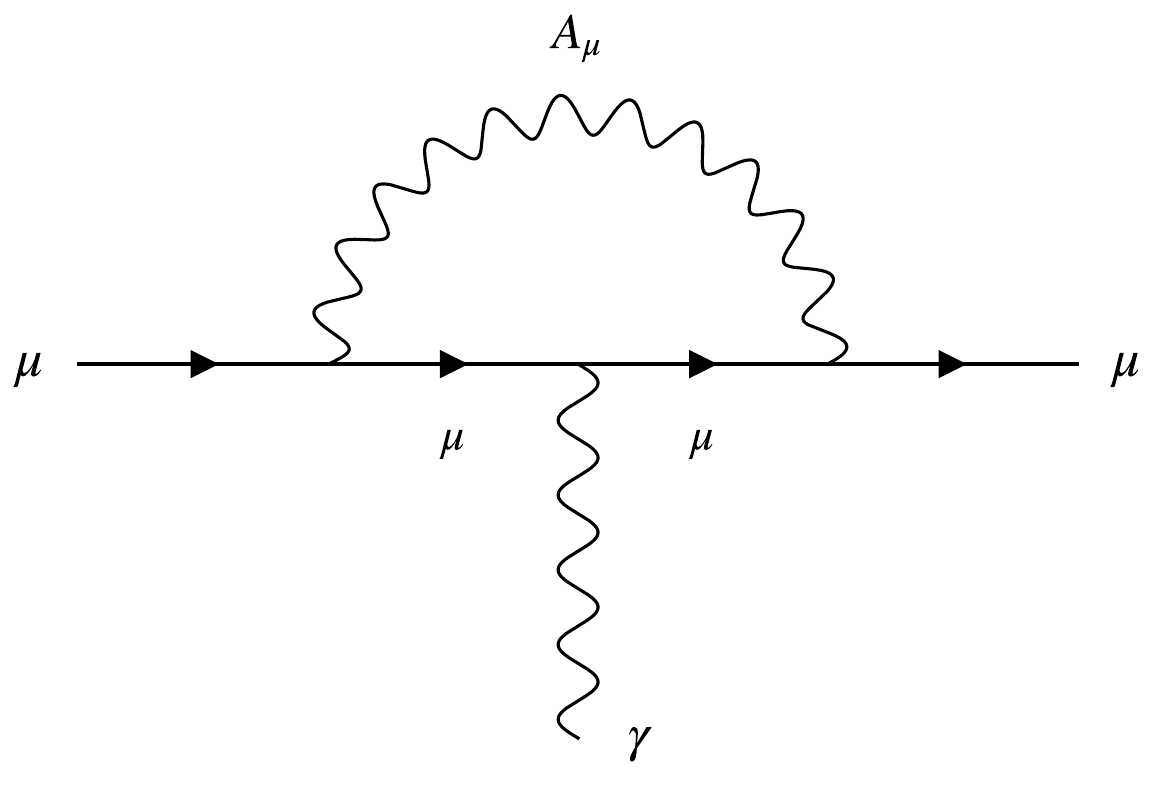}
    \caption{One-loop contribution to the muon anomalous magnetic moment $(g-2)_\mu$ mediated by the massive vector graviton $A_\mu$.}
    \label{fig:feynman_g2_updated}
\end{figure}

\subsection{Terrestrial Constraints: Electron Bounds and a Microscopic QCD-Blind Hadronic Estimate}

The mass-proportional coupling suppresses the Yukawa-aligned part of the electron magnetic moment. For that component alone, the ratio is
\begin{equation}
    \left.\frac{\Delta a_e}{\Delta a_\mu}\right|_{Y}
    = \left( \frac{m_e}{m_\mu} \right)^2
    \approx 2.34 \times 10^{-5} \, .
\end{equation}
By saturating the conservative muon envelope, the aligned contribution predicts
$\Delta a_e^{Y}\lesssim5.85\times10^{-14}$.

{\color{blue}
This ratio is not the complete electron constraint when kinetic mixing is present. The physical electron coupling and its light-vector contribution are
\begin{equation}
g_e^{\rm phys}
=g_\mu^{Y}\frac{m_e}{m_\mu}-\epsilon e,
\qquad
\Delta a_e\simeq\frac{(g_e^{\rm phys})^2}{8\pi^2}
\quad(m_v\ll m_e).
\label{eq:electron-total-coupling}
\end{equation}
Since $e\simeq0.303$, the illustrative value $\epsilon=10^{-6}$ gives
$|\epsilon e|\simeq3.0\times10^{-7}$, not a value below $10^{-7}$. Moreover, for a minimal constant-mass dark photon below the eV scale, solar production gives approximately
\begin{equation}
\epsilon\lesssim4\times10^{-12}\frac{\mathrm{eV}}{m_v},
\label{eq:solar-mixing-reference}
\end{equation}
which corresponds to $\epsilon\lesssim4\times10^{-10}$ at $m_v=10^{-2}$~eV~\cite{RedondoRaffelt2013,AnPospelovPradler2013}. The present environmental model is not identical to that constant-mass theory, so Eq.~\eqref{eq:solar-mixing-reference} must be recast using the local mass and in-medium mixing profiles. Until that calculation is performed, $\epsilon=10^{-6}$ is only an illustrative decomposition of the static response and is not claimed to be an allowed benchmark.}

Second, to estimate the microscopic hadronic component, we adopt the phenomenological ``QCD-blind'' ansatz. The vector is assumed not to couple directly to the gluonic binding contribution, while flavor-diagonal sea-quark pairs cancel in a conserved vector current. Within this ansatz, the Yukawa-aligned proton and neutron charges are controlled by the valence-quark masses:
\begin{equation}
g_p^{Y}=g_\mu^{Y}\frac{2m_u+m_d}{m_\mu},
\qquad
g_n^{Y}=g_\mu^{Y}\frac{m_u+2m_d}{m_\mu}.
\label{eq:aligned-nucleon-couplings}
\end{equation}
Representing both by $m_N^{\rm eff}\simeq10$~MeV gives the order-of-magnitude estimate
\begin{equation}
    g_N^{Y} = g_\mu^{Y} \left( \frac{m_N^{\text{eff}}}{m_\mu} \right)
    \lesssim 4.2 \times 10^{-5}.
    \label{eq:gN}
\end{equation}

{\color{blue}
Equation~\eqref{eq:gN} is an ansatz for the aligned component, not a complete nucleon bound. Kinetic mixing adds the electromagnetic-current contribution
\begin{equation}
g_p^{\rm phys}=g_p^{Y}+\epsilon e,
\qquad
g_n^{\rm phys}=g_n^{Y},
\label{eq:physical-nucleon-couplings}
\end{equation}
up to in-medium electromagnetic effects. For a neutral atom with charge $Z$ and mass number $A$, the leading static vector charge is
\begin{equation}
\begin{aligned}
q_A^{\rm phys}
&=Z\bigl(g_e^{\rm phys}+g_p^{\rm phys}\bigr)
+(A-Z)g_n^{\rm phys}\\
&=Z\bigl(g_e^{Y}+g_p^{Y}\bigr)
+(A-Z)g_n^{Y},
\end{aligned}
\label{eq:atomic-vector-charge}
\end{equation}
where the pure electromagnetic mixing contribution cancels between protons and electrons at monopole order, whereas the Yukawa-aligned charge does not. Exchange between two neutral bodies therefore produces
\begin{equation}
V_{AB}(r)=\frac{q_A^{\rm phys}q_B^{\rm phys}}{4\pi r}
e^{-m_vr}
\label{eq:microscopic-fifth-force}
\end{equation}
in natural units, in addition to any separately parameterized macroscopic $\alpha_B$ interaction. The same physical electron and nucleon couplings enter electron recoil, stellar production, laboratory force, and equivalence-principle analyses. They cannot be omitted by assigning all macroscopic tests to $\alpha_B$. Consequently, the present paper treats $g_f^{Y}$, $\epsilon$, and $\alpha_B$ as phenomenological coefficients of different restricted limits, but does not claim that the quoted benchmark values constitute one globally allowed parameter point. A consistent matching and a joint range-dependent constraint analysis are required.}

Building on environmental mass modulation, direct detection experiments such as XENON1T and XENONnT can search for anomalous electron-recoil events from solar weakly coupled particles~\cite{Vagnozzi_2021, yuan2025directdetectionsolarchameleons}. While our model shares the conceptual feature of an environment-dependent mass $m_v(B,T)$, its detection phenomenology differs.

{\color{blue}
In particular, neither the aligned hierarchy nor magnetic amplification alone establishes evasion of these searches: the rate must be calculated with $g_e^{\rm phys}$, the in-medium mixing, and the complete environmental mass profile. The same qualification applies to nucleon, stellar, and fifth-force limits.}

\subsection{Predictions for the Tau Lepton Anomaly}

A defining feature of the Kaluza-Klein framework is its predictive power for heavier fermion generations. Because the aligned coupling strength is mass-proportional ($g_f^{Y} \propto m_f$), our model anticipates a bounded, yet amplified, maximum permitted new physics contribution to the tau lepton anomalous magnetic moment, $\Delta a_\tau$. 

Saturating the conservative coupling ceiling from the muon sector yields an aligned tau coupling $g_\tau^{Y}=g_\mu^{Y}(m_\tau/m_\mu)\lesssim7.4\times10^{-3}$. In the ultralight mediator limit ($m_v \ll m_\mu \ll m_\tau$), the kinematic one-loop integral approaches a constant value, leading to a theoretical maximum shift that scales quadratically with the lepton mass:
\begin{equation}
    \Delta a_\tau^{Y} \lesssim \left(\frac{m_\tau}{m_\mu}\right)^2 \Delta a_\mu^{\text{max}} \sim \mathcal{O}(10^{-6}) \, .
\end{equation}

{\color{blue}
With kinetic mixing, the physical tau coupling is $g_\tau^{\rm phys}=g_\tau^{Y}-\epsilon e$. The quoted $\mathcal O(10^{-6})$ value is therefore the Yukawa-aligned prediction and is conditional on the mixing contribution satisfying the independent constraints above.}

This predicted maximum enhancement provides a distinct signature of the interaction. Currently, the experimental resolution for $a_\tau$ remains behind that of the electron and muon. The most established direct constraints were set by the DELPHI Collaboration \cite{Abdallah2004}, with more recent precision limits from the CMS \cite{Sirunyan2019} and ATLAS \cite{ATLAS2023} Collaborations approaching the $\mathcal{O}(10^{-3})$ sensitivity level.

{\color{blue}
The aligned prediction remains several orders of magnitude below present sensitivity. A direct test of the quoted ceiling would require sensitivity approaching $\mathcal O(10^{-6})$, rather than $\mathcal O(10^{-5})$.}

\section{Astrophysical Constraints and Stellar Cooling in the Thermal Regime}

Any theoretical framework introducing an ultralight or massless degree of freedom must
confront astrophysical bounds. The primary constraint typically arises from exotic stellar
cooling: if the new particle is copiously produced in stellar cores (e.g., via bremsstrahlung
or Compton-like scattering), it would free-stream out of the star, carrying away macroscopic
amounts of energy~\cite{Raffelt:1996wa}.

{\color{blue}
The discussion below is a conditional production-and-opacity estimate, not a complete stellar exclusion. It applies only where the local thermal-restoration condition is satisfied, and every production or absorption rate must use the physical couplings in Eqs.~\eqref{eq:electron-total-coupling} and \eqref{eq:physical-nucleon-couplings}.}

\subsection{Thermal Restoration in Stellar Environments}

As established in our environmental mass formulation, stellar interiors represent the third distinct physical regime: the high-temperature limit. In a stellar core, the thermal correction
$+c_TT^2|\tilde{\phi}|^2$ tends to drive the complex-scalar vacuum expectation value toward the origin.

{\color{blue}
The magnetic contribution cannot, however, be set to zero universally. In terms of the physical constitutive response introduced in
Eq.~\eqref{eq:magnetic-response-definition}, local thermal restoration requires
\begin{equation}
c_TT^2(r)
>
\mu_\phi^2
+
\frac{
\Xi_B[\mathcal E(r)]
B_{\rm EM}^2(r)
}{2}.
\label{eq:stellar-restoration-condition}
\end{equation}
Equivalently,
\begin{equation}
c_T
>
c_{T,\min}(r)
\equiv
\frac{
\mu_\phi^2
+
\Xi_{B,F}
\mathcal R_B[\mathcal E(r)]
B_{\rm EM}^2(r)/2
}{
T^2(r)
}.
\label{eq:stellar-cT-minimum}
\end{equation}
Only in regions satisfying
Eq.~\eqref{eq:stellar-restoration-condition} does the local minimum occur at
$v=0$ and the KK vector become massless.
}

{\color{blue}
For a magnetized neutron star or proto-neutron star, the actual profiles
$B_{\rm EM}(r)$, $T(r)$, and
$\mathcal R_B[\mathcal E(r)]$ must therefore be supplied. The illustrative Fermilab decomposition
$\Xi_{B,F}=\xi\epsilon^2$ cannot be inserted as a universal stellar response without specifying
$\mathcal R_B[\mathcal E(r)]$. Likewise, a universal criterion such as
$c_T\gtrsim10^{-8}$ is insufficient because it neglects the local magnetic term. All restored-phase statements below are conditional on
Eq.~\eqref{eq:stellar-restoration-condition}.
}

In a locally restored region, removal of the vector mass opens the production phase space rather than closing it. The cooling analysis must then quantify production, absorption, and transport using the physical effective couplings.

{\color{blue}
The transition between broken and restored regions is not described by a discontinuous assignment of $m_v$. Near a radius at which the two sides of
Eq.~\eqref{eq:stellar-restoration-condition} become comparable, the full spatially varying condensate and vector equations are required. Consequently, the local restored-phase production and mean-free-path estimates used below apply to approximately homogeneous bulk regions and do not by themselves describe propagation through the stellar surface or a photospheric transition layer.
}
\subsection{Electron-Sector Suppression and the Symmetric Scalar Components}

\subsubsection{Suppression of the Yukawa-aligned electron channel}

The muon magnetic-moment calculation constrains the net physical coupling
\begin{equation}
g_\mu^{\rm phys}
=
g_\mu^Y-\epsilon e
\end{equation}
through the conservative phenomenological ceiling
$|g_\mu^{\rm phys}|\lesssim4.4\times10^{-4}$. Standard stellar environments---such as the solar core
($T\sim1.3\,\mathrm{keV}$) and white dwarfs
($T\sim10\,\mathrm{keV}$)---have thermal energies far below the muon rest mass
$m_\mu\simeq105.6\,\mathrm{MeV}$. Their plasmas consequently contain a negligible thermal-muon population, and vector production proceeds primarily through electrons and, where relevant, ions or nucleons.

{\color{blue}
The magnetic-moment ceiling on $g_\mu^{\rm phys}$ does not separately bound
$g_\mu^Y$ and $\epsilon$ if a cancellation between them is permitted. To define the Yukawa-aligned benchmark used below, we therefore impose the additional no-tuned-cancellation assumption
\begin{equation}
|g_\mu^Y|
\lesssim
4.4\times10^{-4}.
\label{eq:aligned-muon-benchmark}
\end{equation}
This is a phenomenological aligned-sector input, rather than a consequence of the net-coupling constraint alone.
}

Under this aligned benchmark, the electron component is
\begin{equation}
\begin{aligned}
g_e^Y
&=
g_\mu^Y
\left(
\frac{m_e}{m_\mu}
\right),
\\
|g_e^Y|
&\lesssim
2.1\times10^{-6}.
\end{aligned}
\label{eq:electron_suppression}
\end{equation}
For the Yukawa-aligned component alone, the squared coupling is reduced by
\begin{equation}
\left(
\frac{m_e}{m_\mu}
\right)^2
\simeq
2.3\times10^{-5}
\end{equation}
relative to a flavor-universal coupling.

{\color{blue}
This hierarchy is not the complete stellar suppression factor. If the microscopic kinetic-mixing completion is retained, electron processes such as Compton-like production and bremsstrahlung depend on
\begin{equation}
g_e^{\rm phys}
=
g_e^Y-\epsilon e,
\end{equation}
together with the in-medium longitudinal and transverse mixing functions. Equation~\eqref{eq:electron_suppression} is therefore an aligned-sector input and does not demonstrate that solar or white-dwarf bounds are evaded. A cancellation in the muon vertex would not generically reproduce the same cancellation in the electron vertex because the aligned contribution scales with the fermion mass whereas the electromagnetic-current contribution does not.
}

\subsubsection{Scalar components in the restored phase}

When
\begin{equation}
v(B_{\rm EM},T;\mathcal E)
=
0,
\end{equation}
unitary gauge is no longer appropriate, and there is no broken phase in which a Goldstone mode is absorbed by the vector. The two real components of the complex field
$\tilde\phi$ are then physical symmetric-phase degrees of freedom.

{\color{blue}
Their common local curvature mass is
\begin{equation}
\begin{aligned}
m_{\tilde\phi,T}^2(r)
={}&
c_TT^2(r)
-\mu_\phi^2
\\
&-
\frac{
\Xi_B[\mathcal E(r)]
B_{\rm EM}^2(r)
}{2}
>
0.
\end{aligned}
\label{eq:symmetric-scalar-mass}
\end{equation}
Using
$\Xi_B(\mathcal E)=\Xi_{B,F}\mathcal R_B(\mathcal E)$, this may equivalently be written as
\begin{equation}
m_{\tilde\phi,T}^2(r)
=
c_TT^2(r)
-\mu_\phi^2
-\frac{
\Xi_{B,F}
\mathcal R_B[\mathcal E(r)]
B_{\rm EM}^2(r)
}{2}.
\end{equation}
The positivity condition is precisely the local restoration condition in
Eq.~\eqref{eq:stellar-restoration-condition}.
}

{\color{blue}
Only in the thermal-dominance limit,
\begin{equation}
c_TT^2
\gg
\mu_\phi^2
+
\frac{\Xi_B(\mathcal E)B_{\rm EM}^2}{2},
\end{equation}
does the symmetric-phase mass reduce to
\begin{equation}
m_{\tilde\phi,T}
\simeq
\sqrt{c_T}\,T.
\end{equation}
Whether these scalar modes are Boltzmann suppressed depends on the actual value of
$m_{\tilde\phi,T}/T$ and on their production, absorption, and transport rates. Thermal restoration alone does not establish their suppression. Their stellar and cosmological transport is not calculated in the present restricted vector analysis.
}

{\color{blue}
Near a transition surface where
$m_{\tilde\phi,T}^2\rightarrow0$, neither a homogeneous broken-phase expansion nor a homogeneous restored-phase expansion is sufficient. The full spatially varying complex-scalar configuration must then be solved together with the environmental vector equation.
}
\subsection{Effective QCD Blindness and Nucleon Bremsstrahlung}

Another dominant cooling channel in dense stars is nucleon-nucleon bremsstrahlung
($N + N \to N + N + \bar{A}$). As established in Section VII, we adopt a phenomenological
QCD-blind ansatz for the Yukawa-aligned microscopic hadronic component. Within that ansatz,
the vector does not couple directly to the gluonic binding contribution and the net sea-quark
vector charge cancels. The corresponding aligned nucleon estimate is
\begin{equation}
    g_N^{Y} = g_\mu^{Y} \left( \frac{m_N^{\text{eff}}}{m_\mu} \right)
    \lesssim 4.2 \times 10^{-5},
    \qquad m_N^{\rm eff}\simeq10~\mathrm{MeV}.
    \label{eq:gN_stellar}
\end{equation}

{\color{blue}
The bremsstrahlung rate is not determined by Eq.~\eqref{eq:gN_stellar} alone. In the presence of kinetic mixing it must use
$g_p^{\rm phys}=g_p^{Y}+\epsilon e$ and $g_n^{\rm phys}=g_n^{Y}$, together with in-medium polarization effects and a nuclear many-body calculation. The QCD-blind ansatz therefore supplies only the aligned input charge; it does not establish suppression of the complete nucleon channel or a stellar bound. Likewise, treating $g_N$ and $\alpha_B$ as independent restricted-sector coefficients does not remove the need for a common matching if both are attributed to the same propagating vector.}

\subsection{Supernova 1987A: Mean-Free-Path Estimate and the Transport Window}

The proto-neutron-star core in core-collapse supernovae such as SN1987A represents one of the
few astrophysical environments hot enough to contain a sizable muon population, with core
temperatures of order tens of MeV and representative muon densities
$n_\mu\sim10^{37}~\mathrm{cm}^{-3}$~\cite{Caputo:2021}.

{\color{blue}
The following estimate assumes that Eq.~\eqref{eq:stellar-restoration-condition} holds in the relevant region. If the magnetic term prevents restoration, the local vector mass and all thresholds must instead be retained.}

In a restored region, the vector can be produced through muonic reactions. For an order-of-magnitude
opacity estimate, vector--muon scattering gives
\begin{equation}
    \sigma_{\bar{A}\mu \to \bar{A}\mu} \sim \frac{g_\mu^4}{m_\mu^2},
\qquad
    \lambda_{\text{mfp}} \simeq \frac{1}{n_\mu \sigma}
    \propto g_\mu^{-4}.
\end{equation}
This scaling distinguishes optically thin and optically thick regions:
\begin{enumerate}
    \item \textbf{Optically thick core:} For sufficiently large $g_\mu$,
          $\lambda_{\text{mfp}} \ll R_{\rm core}$. The vectors thermalize and diffuse rather
          than free-stream directly from the production region.
    \item \textbf{Optically thin transport:} For smaller $g_\mu$,
          $\lambda_{\text{mfp}} \gtrsim R_{\rm core}$. Produced vectors can escape the core;
          they are excluded only if the calculated exotic luminosity exceeds the cooling criterion.
    \item \textbf{Weak production:} For very small $g_\mu$, production can become too weak
          to yield an appreciable luminosity even when the particles free-stream.
\end{enumerate}

At the conservative coupling ceiling $g_\mu = 4.4 \times 10^{-4}$, the dimensional estimate gives
\begin{equation}
    \sigma \sim 1.3 \times 10^{-39}~\text{cm}^2,
\qquad
    \lambda_{\text{mfp}} \sim 80~\text{cm} \ll R_{\rm core}.
\end{equation}
Setting $\lambda_{\text{mfp}} \sim R_{\rm core}\simeq10$~km gives the indicative opacity transition
\begin{equation}
    g_\mu^{\text{crit}} \sim \left( \frac{m_\mu^2}{n_\mu R_{\rm core}} \right)^{1/4}
    \approx 4.1 \times 10^{-5}.
\end{equation}

{\color{blue}
The condition $g_\mu\gtrsim g_\mu^{\rm crit}$ establishes only that the core is optically thick in this dimensional estimate. Trapping does not imply zero exotic luminosity: vectors can diffuse outward and decouple at an energy-dependent photosphere. A transport calculation must determine the optical depth
\begin{equation}
\tau_{\bar A}(E,r)
=\int_r^\infty dr'\,
\frac{\Gamma_{\rm abs}(E,r')}{v_{\bar A}(E,r')},
\qquad
\tau_{\bar A}(E,r_{\rm ph})\simeq\frac{2}{3},
\label{eq:vector-optical-depth}
\end{equation}
and integrate the emergent spectrum at $r_{\rm ph}$~\cite{ChangEssigMcDermott2017}. The simple cross section above omits the radial temperature, density, composition, in-medium mixing, and all competing production and absorption channels. We therefore retain $g_\mu^{\rm crit}\simeq4.1\times10^{-5}$ only as a mean-free-path transition estimate. We do not identify the interval above it as automatically allowed, nor do we claim that the SN1987A luminosity constraint is fully evaded. A full Boltzmann or radiative-transfer calculation is required to obtain either boundary of an excluded window.}

\begin{table*}[t]
\caption{
\label{tab:couplings_summary}
Summary of the effective phenomenological limits and conditional regimes used in this KK-inspired model. The macroscopic, microscopic, and constitutive-response coefficients are treated as independent inputs in the restricted calculations shown here; a common microscopic matching and a global constraint analysis remain to be supplied.
}
\renewcommand{\arraystretch}{1.5}
\begin{ruledtabular}
\small
\begin{tabular}{p{3.2cm} p{2.2cm} p{2.8cm} p{2.8cm} p{5.5cm}}
\textbf{Sector / Regime}
&
\textbf{Effective Coupling}
&
\textbf{Environment}
&
\textbf{Derived Result}
&
\textbf{Justification \& Physical Limit}
\\
\hline

\textbf{Macroscopic \newline (Binary Pulsars)}
&
Universal $\alpha_B$
&
{\color{blue}
Local
$B_{\rm EM}(r)$,
$T(r)$, and
$\mathcal R_B[\mathcal E(r)]$
}
&
{
Conditional
$1\sigma$ sensitivity
$\alpha_B\lesssim7.8\times10^{-5}$}
&
{\color{blue}
Conditional one-sigma sensitivity in the environmental light, long-range branch. It assumes the phenomenological Proca-luminosity ansatz,
$C_V=1$ and $\mathcal R_V=1$ for the quoted number,
$a/\lambda\ll1$,
$n\Omega>\mu c$ for the contributing harmonics,
$k_nL_m\gg1$, universal compact-object vector charge, and negligible effective scalar charge. It is not a bound on the unsuppressed Fermilab-calibrated branch.
}
\\

\textbf{Microscopic \newline (Particle Physics)}
&
{\color{blue}
Net
$g_\mu^{\rm phys}
=
g_\mu^Y-\epsilon e$
}
&
{\color{blue}
Fermilab reference environment,
$B_{\rm EM,F}\simeq1.45\,\mathrm{T}$
}
&
{
$\left|g_\mu^{\rm phys}\right|
\lesssim
4.4\times10^{-4}$
}
&
{\color{blue}
Conservative $(g-2)_\mu$ ceiling in the regime
$m_v\ll m_\mu$, independent of magnetic amplification. The value
$\Xi_{B,F}\simeq2.5\times10^{-5}\,\mathrm{eV}^{-2}$ is an illustrative constitutive calibration, not a loop constraint. The decomposition
$\Xi_{B,F}=\xi\epsilon^2$ is not claimed to satisfy the independent electron, nucleon, stellar, laboratory-force, or fifth-force limits.
}
\\

\textbf{Stellar Interiors \newline (Astrophysics)}
&
{\color{blue}
$g_f^{\rm phys}$,
$c_T$, and
$\Xi_B(\mathcal E)$
}
&
{\color{blue}
Local
$T(r)$,
$B_{\rm EM}(r)$, and
$\mathcal R_B[\mathcal E(r)]$
profiles
}
&
Conditional restoration and opacity estimate
&
{\color{blue}
Restoration requires
Eq.~\eqref{eq:stellar-restoration-condition}; it cannot be inferred from temperature alone. The estimate
$g_\mu^{\rm crit}\simeq4.1\times10^{-5}$ marks only the dimensional core-opacity crossover. Trapping does not imply zero exotic luminosity, and a photospheric Boltzmann or radiative-transfer calculation is required for a supernova luminosity bound.
}
\\

\end{tabular}
\end{ruledtabular}
\end{table*}

\section{Conclusions}

{\color{blue}
In this work, we developed a Kaluza--Klein-inspired phenomenological
framework containing an environment-dependent massive spin-1
gravitational mode. The standard dimensional reduction is supplemented
by an additional phenomenologically charged four-dimensional complex
symmetry-breaking sector, not by a charged zero mode of a five-dimensional
scalar. Its response to a physical
electromagnetic background is described by the quasistatic constitutive
coefficient $\Xi_B(\mathcal E)$, while its thermal response is controlled
by $c_T$. The resulting local vector mass
$m_v(B_{\rm EM},T;\mathcal E)$ allows the framework to organize
complementary macroscopic, microscopic, and stellar limits without
assuming that a single environment-independent parameter point has
already been shown to satisfy every constraint.

In the \textbf{compact-binary reference limit}, we derived the tensor
and unscreened-scalar reference quadrupole expressions and adopted a
phenomenological Proca-luminosity ansatz for the massive-vector channel.
The tensor-radiation coupling $G_T$ was distinguished from the
conservative orbital coupling $G_{\rm LR}$, and the eccentric vector
threshold was implemented harmonic by harmonic. The calculation assumes
a universal effective macroscopic vector charge, a negligible effective
neutron-star scalar charge, a vector range much longer than the orbit,
and a locally valid WKB expansion. In the fully active branch, the timing
ratio is proportional to
$(1-\alpha_B)^{2/3}(1+C_V\alpha_B\mathcal R_V)$. For the reference
normalization $C_V=1$ and the fully active limit $\mathcal R_V=1$, this gives
the conditional one-sigma sensitivity $\alpha_B\lesssim7.8\times10^{-5}$.
The result is not general or necessarily conservative because
$C_V\mathcal R_V\simeq2/3$ cancels the leading timing correction.

This timing result applies only to a response-suppressed or thermally
restored environmental light branch. An unsuppressed continuation of the
Fermilab magnetic response,
$\mathcal R_B(\mathcal E_{\rm DP})=1$, would make the vector both too
short ranged and too massive to be emitted at the relevant
Double-Pulsar harmonics. The quoted sensitivity is therefore not a bound
on the unsuppressed Fermilab-calibrated magnetic branch. At a
$1\,\mu\mathrm{G}$ field, the dominant-harmonic light branch instead requires
approximately $\mathcal R_B(\mathcal E_{\rm DP})\lesssim2\times10^{-12}$. No microscopic calculation establishing this environmental
evolution from the Fermilab calibration $R_B(E_F)=1$
is provided in the present work.
Furthermore,
neither the scalar nor the vector charge of either neutron star has been
calculated from the nonlinear stellar field equations.

In the \textbf{magnetized laboratory reference limit}, the Fermilab
configuration illustratively calibrates
$\Xi_{B,F}\simeq2.5\times10^{-5}\,\mathrm{eV}^{-2}$ and
$m_{v,F}\simeq10^{-2}\,\mathrm{eV}$. This is a quasistatic constitutive
response rather than the prediction of an ordinary Wilson coefficient
valid at muon energies. In the regime $m_v\ll m_\mu$, the muon magnetic
moment constrains the net physical coupling
$g_\mu^{\rm phys}=g_\mu^Y-\epsilon e$ independently of the magnetic mass
amplification. We quote the deliberately conservative phenomenological
ceiling $|g_\mu^{\rm phys}|\lesssim4.4\times10^{-4}$, while the current
one-sigma allowance is tighter.

The illustrative decomposition
$\Xi_{B,F}=\xi\epsilon^2$, with
$\xi=2.5\times10^7\,\mathrm{eV}^{-2}$ and $\epsilon=10^{-6}$, is not
claimed to satisfy the independent kinetic-mixing constraints.
Light-vector, electron, nucleon, stellar, laboratory-force,
equivalence-principle, and fifth-force constraints require a joint
environmental recast. Consequently, $\alpha_B$, $g_f^Y$, $\epsilon$,
and the constitutive response remain inputs of restricted
phenomenological limits rather than a demonstrated globally viable
microscopic parameter point.

In the \textbf{stellar thermal regime}, restoration occurs only where
$c_TT^2(r)>\mu_\phi^2+
\Xi_B[\mathcal E(r)]B_{\rm EM}^2(r)/2$. It therefore cannot be asserted
for a magnetized neutron star or proto-neutron star without specifying
the local profiles $T(r)$, $B_{\rm EM}(r)$, and
$\mathcal R_B[\mathcal E(r)]$. The mass-weighted electron and nucleon
charges describe only the Yukawa-aligned components, whereas the
physical production and absorption rates may also depend on kinetic
mixing and in-medium polarization effects.

For SN1987A, the estimate
$g_\mu^{\rm crit}\simeq4.1\times10^{-5}$ identifies only an
order-of-magnitude transition between optically thin and optically thick
core propagation. It does not imply vanishing exotic luminosity or
complete evasion of the supernova constraint, because a trapped vector
can diffuse outward and emerge from a photospheric region. Determining
an excluded luminosity window requires a Boltzmann or radiative-transfer
calculation using the full stellar profile.

Overall, the normalization-specific conditional macroscopic sensitivity
$\alpha_B\lesssim7.8\times10^{-5}$ for $C_V=\mathcal R_V=1$ and the conservative microscopic
ceiling $|g_\mu^{\rm phys}|\lesssim4.4\times10^{-4}$ lie at approximately
the same order of magnitude. This numerical proximity is only a
coincidence between independent effective coefficients; it is neither a
consistency test nor evidence that the two coefficients originate from
one underlying interaction.

The physical radial scalar mode $h$ is ultralight rather than heavy,
with the illustrative vacuum value
$m_{h,0}=\sqrt{2}\mu_\phi\simeq1.4\times10^{-20}\,\mathrm{eV}$. It is
omitted from the radiation calculation through the restricted-sector
assumption $\delta h=0$, not by integrating it out. Its cosmological
abundance, stability, isocurvature constraints, structure-formation
effects, and stellar production have not been calculated, and no
fuzzy-dark-matter or cosmological interpretation is claimed here.

A detector-level prediction will require the nonlinear environmental
source solution and compact-object charges, propagation through the
line-of-sight profile $m_v[B_{\rm EM}(x),T(x);\mathcal E(x)]$, including
regions where the local-WKB approximation may fail, and the response of
detector matter to the material-dependent direct vector force. Standard
metric-polarization antenna patterns and massive spin-2 propagation
bounds cannot be transferred directly to the independent spin-1 field
considered here.

Finally, the no-tuned-cancellation Yukawa-aligned benchmark gives the
conditional ceiling $\Delta a_\tau^Y\lesssim\mathcal O(10^{-6})$. This
is not a prediction for the net tau coupling in the presence of an
arbitrary kinetic-mixing contribution. Testing it would require tau
magnetic-moment sensitivity approaching that scale together with
independent control of the electromagnetic-current contribution.
}

\section*{Acknowledgements}

EB acknowledges the support of Istituto Nazionale di Fisica Nucleare (INFN), Iniziativa Specifica MOONLIGHT2. The work of S.B. is supported by the Institute for Basic Science (IBS-R018-D3).

\begin{table*}[t]
\centering
\small
\caption{Detailed comparison of gravitational-wave field content in alternative theories of gravity. Columns T, V, and S denote tensor, vector, and scalar field modes, respectively. The symbols denote
$\checkmark=$ present,
$(\checkmark)=$ present but conditionally suppressed or omitted from the observable sector, and
$\times=$ absent.
{\color{blue}For an independent vector field, its presence in the spectrum does not by itself determine a metric antenna pattern or detector observability.}}
\label{tab:gw_polarization_detailed}
\renewcommand{\arraystretch}{1.5}
\begin{tabular}{p{0.20\textwidth} c c c p{0.65\textwidth}}
\toprule
\textbf{Theory of Gravity}
&
\textbf{T}
&
\textbf{V}
&
\textbf{S}
&
\textbf{Physical Interpretation \& Distinguishing Features}
\\
\midrule

\textbf{General Relativity}
&
$\checkmark$
&
$\times$
&
$\times$
&
Only two transverse-traceless tensor modes $(+,\times)$. Baseline for the gravitational tests considered here.
\\
\midrule

\textbf{4D/6D Minkowski}
&
$\checkmark$
&
$\times$
&
$\times$
&
Non-compactified extra dimensions $\rightarrow$ no discrete low-energy Kaluza--Klein tower.
\\
\midrule

\textbf{Einstein--Aether}
&
$\checkmark$
&
$\checkmark$
&
$(\checkmark)$
&
Lorentz violation through a unit timelike vector field. Tensor, vector, and scalar propagation depends on the theory parameters.
\\
\midrule

\textbf{5D Kaluza--Klein}
&
$\checkmark$
&
$\checkmark$
&
$(\checkmark)$
&
{\color{blue}
\textbf{This work (KK-inspired phenomenological framework):}
The spectrum contains tensor modes, an independent environment-dependent massive vector, the radion, and the physical radial field $h$. The binary-pulsar calculation assumes negligible effective scalar charge and imposes $\delta h=0$ as a restricted-sector condition. The observable vector response requires a separate detector-force calculation.
}
\\
\midrule

\textbf{Randall--Sundrum (II)}~\cite{Randall1999}
&
$\checkmark$
&
$\times$
&
$\times$
&
Warped extra dimension; the graviton zero mode is localized on the brane, giving GR-like low-energy behavior.
\\
\midrule

\textbf{DGP Braneworld}~\cite{Dvali_2000}
&
$\checkmark$
&
$(\checkmark)$
&
$(\checkmark)$
&
Gravity leaks into the higher-dimensional bulk; the detailed lower-spin content and observability are branch and scale dependent.
\\
\midrule

\textbf{Brans--Dicke}
&
$\checkmark$
&
$\times$
&
$\checkmark$
&
A scalar--tensor theory in which the additional scalar produces a breathing-type metric response when unscreened.
\\
\midrule

$f(R)$ \textbf{gravity}
&
$\checkmark$
&
$\times$
&
$\checkmark$
&
Dynamically equivalent to a scalar--tensor description under suitable conditions, with an additional scalar degree of freedom.
\\
\midrule

\textbf{Bimetric theory}
&
$\checkmark$
&
$(\checkmark)$
&
$(\checkmark)$
&
Contains interacting massive and massless spin-2 sectors; its polarization content is model dependent.
\\
\midrule

\textbf{Four-Vector Gravity}
&
$\times$
&
$\checkmark$
&
$\times$
&
{\color{blue}
A vector-mediated force has model-dependent generation, propagation, and detector response. Massive spin-2 graviton bounds cannot be transferred directly; a theory-specific comparison with binary and direct-force data is required.
}
\\
\bottomrule
\end{tabular}
\end{table*}
\appendix

\section{Scalar Radiative Degeneracy and the Observable Gravitational Constant}
\label{app:scalar_degeneracy}

{\color{blue}
This appendix concerns only the massless, unscreened reference equation with a unit reference scalar charge. The full chameleon action and field equation are given in Sec.~II; they contain an environment-dependent effective mass, and the exterior neutron-star scalar charge must be found from a nonlinear relativistic solution. Therefore none of the expressions below is used as a prediction for the physical scalar flux of the Double Pulsar.}

In this appendix, we quantify the leading timing-only degeneracy between the unscreened
scalar quadrupole and a constant rescaling of the tensor prediction. This degeneracy
does not make the breathing polarization universally unobservable. Since both the scalar and tensor
quadrupole moments are sourced identically in the unscreened reference calculation, i.e., $Q^{(S)}_{ij} =
Q^{(T)}_{ij} = I_{ij}$, the ratio of the scalar radiated power to the tensor radiated power
is given by:
\begin{equation}
  \kappa \equiv \frac{\dot E_S}{\dot E_T}
= \frac{1}{6\phi_0^2 A} = \frac{1}{18}.
\end{equation}
It is critical to note that $\kappa$ is a pure reference-theory constant, entirely independent of all
orbital parameters ($a, e, \omega$). Consequently, the total radiated power of an unscreened binary
with unit scalar charge would be:
\begin{equation}
    \dot{E}_{\rm total} = \dot{E}_T \!\left(1 + \frac{1}{18}\right).
\end{equation}

From the standard Peters-Mathews formula~\cite{PhysRev.131.435}, the orbital period decay rate
scales as $\dot{P}_b \propto G_{\rm bare}^{5/3}$. Therefore, this strictly constant multiplicative
factor can be absorbed in timing data by defining a reference observable gravitational constant:
\begin{equation}
   G_{\rm obs}^{(\rm rad)}
= G_{\rm bare}\left(1+\frac{1}{18}\right)^{3/5}
\simeq 1.033\,G_{\rm bare}
\end{equation}

The main pulsar analysis uses a vector-dominated compact-binary limit with negligible
effective compact-object scalar charge and a timing-calibrated baseline $G_{\rm bin}$. The
quantity $G_{\rm obs}^{\rm(rad)}$ above is therefore a timing-only reparametrization of the
unscreened scalar calculation rather than the gravitational constant used in the reported
bounds.

{\color{blue}
No estimate of a residual scalar monopole is quoted. In the chameleon theory, any time-dependent monopole depends on the nonlinear, body-dependent scalar charges and their orbital evolution; it cannot be derived from the conserved-source reference equation or from the dimensional estimate previously given. The appendix establishes only the unscreened quadrupole normalization and its timing-only degeneracy.}

\FloatBarrier
\bibliography{references}

@article{AnPospelovPradler2013,
  author        = {An, Haipeng and Pospelov, Maxim and Pradler, Josef},
  title         = {New stellar constraints on dark photons},
  journal       = {Phys. Lett. B},
  volume        = {725},
  pages         = {190--195},
  year          = {2013},
  doi           = {10.1016/j.physletb.2013.07.008},
  eprint        = {1302.3884},
  archivePrefix = {arXiv},
  primaryClass  = {hep-ph}
}

@article{ChangEssigMcDermott2017,
  author        = {Chang, Jae Hyeok and Essig, Rouven and McDermott, Samuel D.},
  title         = {Revisiting Supernova 1987A constraints on dark photons},
  journal       = {JHEP},
  volume        = {01},
  pages         = {107},
  year          = {2017},
  doi           = {10.1007/JHEP01(2017)107},
  eprint        = {1611.03864},
  archivePrefix = {arXiv},
  primaryClass  = {hep-ph}
}

@article{LIGOdarkphotonO3,
  author        = {{LIGO Scientific Collaboration} and {Virgo Collaboration} and {KAGRA Collaboration}},
  title         = {Constraints on dark photon dark matter using data from {LIGO}'s and {Virgo}'s third observing run},
  journal       = {Phys. Rev. D},
  volume        = {105},
  number        = {6},
  pages         = {063030},
  year          = {2022},
  doi           = {10.1103/PhysRevD.105.063030},
  eprint        = {2105.13085},
  archivePrefix = {arXiv},
  primaryClass  = {astro-ph.CO}
}

@article{RedondoRaffelt2013,
  author        = {Redondo, Javier and Raffelt, Georg},
  title         = {Solar constraints on hidden photons re-visited},
  journal       = {JCAP},
  volume        = {08},
  pages         = {034},
  year          = {2013},
  doi           = {10.1088/1475-7516/2013/08/034},
  eprint        = {1305.2920},
  archivePrefix = {arXiv},
  primaryClass  = {hep-ph}
}

@article{BraxDaviJha:2017,
  title         = {Neutron Stars in Screened Modified Gravity: Chameleon vs Dilaton},
  author        = {Brax, Philippe and Davis, Anne-Christine and Jha, Rahul},
  journal       = {Phys. Rev. D},
  volume        = {95},
  number        = {8},
  pages         = {083514},
  year          = {2017},
  doi           = {10.1103/PhysRevD.95.083514},
  eprint        = {1702.02983},
  archivePrefix = {arXiv},
  primaryClass  = {astro-ph.CO}
}

@article{DeAguiarMendes:2020,
  title         = {Highly compact neutron stars and screening mechanisms: Equilibrium and stability},
  author        = {de Aguiar, R. F. P. and Mendes, R. F. P.},
  journal       = {Phys. Rev. D},
  volume        = {102},
  number        = {2},
  pages         = {024064},
  year          = {2020},
  doi           = {10.1103/PhysRevD.102.024064},
  eprint        = {2006.10080},
  archivePrefix = {arXiv},
  primaryClass  = {gr-qc}
}

@article{PhysRevD.57.2061,
  title = {Bounding the mass of the graviton using gravitational-wave observations of inspiralling compact binaries},
  author = {Will, Clifford M.},
  journal = {Phys. Rev. D},
  volume = {57},
  issue = {4},
  pages = {2061--2068},
  numpages = {0},
  year = {1998},
  month = {Feb},
  publisher = {American Physical Society},
  doi = {10.1103/PhysRevD.57.2061},
  url = {https://link.aps.org/doi/10.1103/PhysRevD.57.2061}
}

@article{Damour:1993hw,
    author = "Damour, Thibault and Esposito-Farese, Gilles",
    title = "{Nonperturbative strong field effects in tensor - scalar theories of gravitation}",
    journal = "Phys. Rev. Lett.",
    volume = "70",
    pages = "2220--2223",
    year = "1993",
    doi = "10.1103/PhysRevLett.70.2220"
}

@article{Aliberti:2025WP25,
  author = {Aliberti, R. and others},
  title  = {The anomalous magnetic moment of the muon in the Standard Model: an update},
  eprint = {2505.21476},
  archivePrefix = {arXiv},
  journal = {arXiv preprint},
  year   = {2025}
}

@article{Aguillard:2025FinalGm2,
  author = {Aguillard, D. P. and others},
  collaboration = {Muon g-2},
  title  = {Measurement of the Positive Muon Anomalous Magnetic Moment to 127 ppb},
  journal = {Phys. Rev. Lett.},
  doi    = {10.1103/7clf-sm2v},
  eprint = {2506.03069},
  archivePrefix = {arXiv},
  year   = {2025}
}

@article{Candelas:1984zz,
    author   = {Candelas, P. and Weinberg, S.},
    title    = {{Calculation of Gauge Couplings and Compact Circumferences from Self-consistent Dimensional Reduction}},
    journal  = {Nucl. Phys. B},
    volume   = {237},
    year     = {1984},
    pages    = {397-441},
    doi      = {10.1016/0550-3213(84)90001-4}
}

@article{Battista_2022,
   title={Gravitational waves at the first post-Newtonian order with the Weyssenhoff fluid in Einstein–Cartan theory},
   volume={82},
   ISSN={1434-6052},
   url={http://dx.doi.org/10.1140/epjc/s10052-022-10558-9},
   DOI={10.1140/epjc/s10052-022-10558-9},
   number={7},
   journal={The European Physical Journal C},
   publisher={Springer Science and Business Media LLC},
   author={Battista, Emmanuele and De Falco, Vittorio},
   year={2022},
   month=july }

@article{proca1936theorie,
  title = {Sur la th{\'e}orie ondulatoire des {\'e}lectrons positifs et n{\'e}gatifs},
  author = {Proca, Alexandru},
  journal = {Journal de Physique et le Radium},
  series = {VII},
  volume = {7},
  number = {8},
  pages = {347--353},
  year = {1936},
  publisher = {EDP Sciences}
}

@article{proca1937particules,
  title = {Particules libres photons et particules},
  author = {Proca, Alexandru},
  journal = {Journal de Physique et le Radium},
  series = {VII},
  volume = {8},
  number = {1},
  pages = {23--28},
  year = {1937},
  publisher = {EDP Sciences}
}

@article{Ramazanoglu:2017xbl,
    author = "Ramazano\u{g}lu, Fethi M.",
    title = "{Spontaneous growth of vector fields in gravity}",
    journal = "Phys. Rev. D",
    volume = "96",
    number = "6",
    pages = "064009",
    year = "2017",
    doi = "10.1103/PhysRevD.96.064009",
    eprint = "1706.01079",
    archivePrefix = "arXiv",
    primaryClass = "gr-qc"
}

@article{Annulli:2019fzq,
    author = "Annulli, Lorenzo and Cardoso, Vitor and Gualtieri, Leonardo",
    title = "{Electromagnetism and hidden vector fields in modified gravity theories: Spontaneous and induced vectorization}",
    journal = "Phys. Rev. D",
    volume = "99",
    number = "4",
    pages = "044038",
    year = "2019",
    doi = "10.1103/PhysRevD.99.044038",
    eprint = "1901.02461",
    archivePrefix = "arXiv",
    primaryClass = "gr-qc"
}

@article{Shklovskii1970,
  author  = {Shklovskii, I. S.},
  title   = {Possible causes of the secular increase in pulsar periods},
  journal = {Soviet Astronomy},
  volume  = {13},
  pages   = {562--565},
  year    = {1970},
  adsurl  = {https://ui.adsabs.harvard.edu/abs/1970SvA....13..562S}
}

@article{Barausse:2012da,
    author = "Barausse, Enrico and Palenzuela, Carlos and Ponce, Marcelo and Lehner, Luis",
    title = "{Neutron-star mergers in scalar-tensor theories of gravity}",
    journal = "Phys. Rev. D",
    volume = "87",
    number = "8",
    pages = "081506",
    year = "2013",
    doi = "10.1103/PhysRevD.87.081506",
    eprint = "1212.5053",
    archivePrefix = "arXiv",
    primaryClass = "gr-qc"
}

@article{Weisberg_2016,
    author  = {Weisberg, J. M. and Huang, Y.},
    title   = {Relativistic Binary Pulsar B1913+16: Thirty Years of Observations and Analysis},
    journal = {The Astrophysical Journal},
    volume  = {829},
    number  = {1},
    pages   = {55},
    year    = {2016},
    doi     = {10.3847/0004-637X/829/1/55}
}

@book{will2018theory,
  title={Theory and Experiment in Gravitational Physics},
  author={Will, Clifford M},
  year={2018},
  publisher={Cambridge University Press}
}

@article{Nordstrom:1913,
    author = {Nordstr\"om, Gunnar},
    title = "{Zur Theorie der Gravitation vom Standpunkt des Relativit\"atsprinzips}",
    journal = {Annalen der Physik},
    volume = {347},
    number = {13},
    pages = {533--554},
    year = {1913},
    doi = {10.1002/andp.19133471303}
}

@article{Fierz:1939ix,
    author = {Fierz, Markus and Pauli, Wolfgang},
    title = "{On relativistic wave equations for particles of arbitrary spin in an electromagnetic field}",
    journal = {Proceedings of the Royal Society of London. Series A. Mathematical and Physical Sciences},
    volume = {173},
    number = {953},
    pages = {211--232},
    year = {1939},
    doi = {10.1098/rspa.1939.0140}
}

@article{Dyson:1920cwa,
    author = {Dyson, F. W. and Eddington, A. S. and Davidson, C.},
    title = "{A Determination of the Deflection of Light by the Sun's Gravitational Field, from Observations Made at the Total Eclipse of May 29, 1919}",
    journal = {Philosophical Transactions of the Royal Society of London. Series A},
    volume = {220},
    pages = {291--333},
    year = {1920},
    doi = {10.1098/rsta.1920.0009}
}

@article{Sirunyan2019,
  author        = {{CMS Collaboration}},
  title         = {Observation of $\gamma\gamma \to \tau\tau$ in proton--proton
                   collisions and limits on the anomalous electromagnetic
                   moments of the $\tau$ lepton},
  journal       = {Reports on Progress in Physics},
  volume        = {87},
  number        = {10},
  pages         = {107801},
  year          = {2024},
  doi           = {10.1088/1361-6633/ad6fcb},
  eprint        = {2406.03975},
  archivePrefix = {arXiv},
  primaryClass  = {hep-ex}
}

@article{Dvali_2000,
   title={4D gravity on a brane in 5D Minkowski space},
   volume={485},
   ISSN={0370-2693},
   url={http://dx.doi.org/10.1016/S0370-2693(00)00669-9},
   DOI={10.1016/s0370-2693(00)00669-9},
   number={1–3},
   journal={Physics Letters B},
   publisher={Elsevier BV},
   author={Dvali, Gia and Gabadadze, Gregory and Porrati, Massimo},
   year={2000},
   month=jul, pages={208–214} }

@article{Trestini:2025st,
    author = {Trestini, David},
    title = {Gravitational waves from quasielliptic compact binaries in scalar-tensor theory to one-and-a-half post-Newtonian order},
    journal = {Class. Quant. Grav.},
    volume = {42},
    year = {2025},
    pages = {155016},
    doi = {10.1088/1361-6382/adedf5},
    eprint = {2410.12898},
    archivePrefix = {arXiv},
    primaryClass = {gr-qc}
}

@article{Vagnozzi_2021,
   title={Direct detection of dark energy: The XENON1T excess and future prospects},
   volume={104},
   ISSN={2470-0029},
   url={http://dx.doi.org/10.1103/PhysRevD.104.063023},
   DOI={10.1103/physrevd.104.063023},
   number={6},
   journal={Physical Review D},
   publisher={American Physical Society (APS)},
   author={Vagnozzi, Sunny and Visinelli, Luca and Brax, Philippe and Davis, Anne-Christine and Sakstein, Jeremy},
   year={2021},
   month=sep }

@article{Abdallah2004,
  author = {Abdallah, J. and others},
  collaboration = {DELPHI Collaboration},
  title = {Study of tau-pair production in photon-photon collisions at LEP and limits on the anomalous magnetic and electric dipole moments of the tau lepton},
  journal = {The European Physical Journal C},
  volume = {35},
  pages = {159--170},
  year = {2004},
  doi = {10.1140/epjc/s2004-01852-6}
}

@article{Heisenberg_2014,
   title={Generalization of the Proca Action},
   volume={2014},
   ISSN={1475-7516},
   url={http://dx.doi.org/10.1088/1475-7516/2014/05/015},
   DOI={10.1088/1475-7516/2014/05/015},
   number={05},
   journal={Journal of Cosmology and Astroparticle Physics},
   publisher={IOP Publishing},
   author={Heisenberg, Lavinia},
   year={2014},
   month=may, pages={015–015} }

@article{ATLAS2023,
    author         = "{ATLAS Collaboration}",
    title          = "{Observation of the $\gamma\gamma \to \tau\tau$ process in Pb+Pb collisions and constraints on the $\tau$-lepton anomalous magnetic moment with the ATLAS detector}",
    journal        = "Physical Review Letters",
    volume         = "131",
    pages          = "151802",
    year           = "2023",
    doi            = "10.1103/PhysRevLett.131.151802",
    eprint         = "2204.13478",
    archivePrefix  = "arXiv",
    primaryClass   = "hep-ex"
}

@misc{yuan2025directdetectionsolarchameleons,
      title={Direct detection of solar chameleons with electron recoil data from XENONnT}, 
      author={Guan-Wen Yuan and Anne-Christine Davis and Maurizio Giannotti and Sunny Vagnozzi and Luca Visinelli and Julia K. Vogel},
      year={2025},
      eprint={2511.01655},
      archivePrefix={arXiv},
      primaryClass={hep-ph},
      url={https://arxiv.org/abs/2511.01655}, 
}

@article{Weinberg:1964ew,
    author = {Weinberg, Steven},
    title = "{Photons and Gravitons in S-Matrix Theory: Derivation of Charge Conservation and Equality of Gravitational and Inertial Mass}",
    journal = {Physical Review},
    volume = {135},
    issue = {4B},
    pages = {B1049--B1056},
    year = {1964},
    doi = {10.1103/PhysRev.135.B1049}
}

@book{landau1975classical,
  title={The Classical Theory of Fields},
  author={Landau, Lev D and Lifshitz, Evgeny M},
  volume={2},
  year={1975},
  publisher={Butterworth-Heinemann}
}

@book{jordan1955schwerkraft,
  title={Schwerkraft und Weltall: Grundlagen der theoretischen Kosmologie},
  author={Jordan, Pascual},
  year={1955},
  publisher={Friedrich Vieweg \& Sohn},
  address={Braunschweig}
}

@article{Nishizawa2009,
   title={Probing nontensorial polarizations of stochastic gravitational-wave backgrounds with ground-based laser interferometers},
   volume={79},
   ISSN={1550-2368},
   url={http://dx.doi.org/10.1103/PhysRevD.79.082002},
   DOI={10.1103/physrevd.79.082002},
   number={8},
   journal={Physical Review D},
   publisher={American Physical Society (APS)},
   author={Nishizawa, Atsushi and Taruya, Atsushi and Hayama, Kazuhiro and Kawamura, Seiji and Sakagami, Masa-aki},
   year={2009},
   month=apr }

@article{Cembranos:2026v1,
    author = "Cembranos, Jose A. R. and Cendal, {\'A}lvaro and Villarrubia-Rojo, Hector",
    title = "{Effects of massive spin-2 fields on gravitational wave propagation}",
    eprint = "2601.15201",
    archivePrefix = "arXiv",
    primaryClass = "gr-qc",
    month = "1",
    year = "2026",
    journal = "arXiv preprint"
}

@article{Punturo2010,
  title = {The Einstein Telescope: A third-generation gravitational wave observatory},
  author = {Punturo, M. et al.},
  journal = {Class. Quantum Grav.},
  volume = {27},
  pages = {194002},
  year = {2010},
  doi = {10.1088/0264-9381/27/19/194002}
}

@article{DamourTaylor1991,
  author = {Damour, Thibault and Taylor, J. H.},
  title = {On the orbital period change of the binary pulsar PSR 1913+16},
  journal = {The Astrophysical Journal},
  year = {1991},
  volume = {366},
  pages = {501--511},
  month = {jan},
  doi = {10.1086/169585}
}

@book{Misner:1973Gravitation,
  author    = {C. W. Misner and K. S. Thorne and J. A. Wheeler},
  title     = {Gravitation},
  publisher = {W. H. Freeman},
  address   = {San Francisco},
  year      = {1973}
}

@article{PhysRev.131.435,
  title = {Gravitational Radiation from Point Masses in a Keplerian Orbit},
  author = {Peters, P. C. and Mathews, J.},
  journal = {Phys. Rev.},
  volume = {131},
  issue = {1},
  pages = {435--440},
  numpages = {0},
  year = {1963},
  month = {Jul},
  publisher = {American Physical Society},
  doi = {10.1103/PhysRev.131.435},
  url = {https://link.aps.org/doi/10.1103/PhysRev.131.435}
}

@article{Kaluza1921,
  author  = {Kaluza, Theodor},
  title   = {Zum Unitätsproblem der Physik},
  journal = {Sitzungsberichte der Preussischen Akademie der Wissenschaften, Physikalisch-Mathematische Klasse},
  year    = {1921},
  pages   = {966--972}
}

@article{Klein1926,
  author  = {Klein, Oskar},
  title   = {Quantentheorie und fünfdimensionale Relativitätstheorie},
  journal = {Zeitschrift für Physik},
  volume  = {37},
  year    = {1926},
  pages   = {895--906}
}

@article{Salam:1981xd,
    author = "Salam, Abdus and Strathdee, J. A.",
    title = "{On Kaluza-Klein Theory}",
    reportNumber = "IC-81-211",
    doi = "10.1016/0003-4916(82)90291-3",
    journal = "Annals Phys.",
    volume = "141",
    pages = "316--352",
    year = "1982"
}

@article{Overduin_1997,
   title={Kaluza-Klein gravity},
   volume={283},
   ISSN={0370-1573},
   url={http://dx.doi.org/10.1016/S0370-1573(96)00046-4},
   DOI={10.1016/s0370-1573(96)00046-4},
   number={5–6},
   journal={Physics Reports},
   publisher={Elsevier BV},
   author={Overduin, J.M. and Wesson, P.S.},
   year={1997},
   month=apr, pages={303–378} }

@article{Abbott2016,
  author       = {B. P. Abbott and others},
  collaboration= {LIGO Scientific Collaboration and Virgo Collaboration},
  title        = {Observation of Gravitational Waves from a Binary Black Hole Merger},
  journal      = {Physical Review Letters},
  volume       = {116},
  pages        = {061102},
  year         = {2016},
  doi          = {10.1103/PhysRevLett.116.061102}
}

@article{Finn2002,
  title = {Bounding the mass of the graviton using binary pulsar observations},
  author = {Finn, Lee Samuel and Sutton, Patrick J.},
  journal = {Phys. Rev. D},
  volume = {65},
  pages = {044022},
  year = {2002},
  doi = {10.1103/PhysRevD.65.044022}
}

@article{Goldhaber1974,
  title = {Mass of the graviton},
  author = {Goldhaber, A. S. and Nieto, M. M.},
  journal = {Phys. Rev. D},
  volume = {9},
  pages = {1119},
  year = {1974},
  doi = {10.1103/PhysRevD.9.1119}
}

@article{Appelquist1987,
  title = {Modern Kaluza--Klein Theories},
  author = {Appelquist, T. and Chodos, A. and Freund, P. G. O.},
  journal = {Addison-Wesley},
  year = {1987}
}

@article{DeFalco:2024,
    author = {De Falco, Vittorio and Battista, Emmanuele and Usseglio, Davide and Capozziello, Salvatore},
    title = {Radiative losses and radiation-reaction effects at the first post-Newtonian order in Einstein–Cartan theory},
    journal = {Eur. Phys. J. C},
    volume = {84},
    number = {2},
    pages = {137},
    year = {2024},
    doi = {10.1140/epjc/s10052-024-12496-z},
    eprint = {2401.13374},
    archivePrefix = {arXiv},
    primaryClass = {gr-qc}
}

@article{Hulse1975,
  title={Discovery of a pulsar in a binary system},
  author={Hulse, Russell A. and Taylor, Joseph H.},
  journal={The Astrophysical Journal},
  volume={195},
  pages={L51--L53},
  year={1975}
}

@article{Nishizawa2016,
  title = {Generalized framework for testing gravity with gravitational-wave propagation. I. Formulation},
  author = {Nishizawa, Atsushi},
  journal = {Phys. Rev. D},
  volume = {97},
  issue = {10},
  pages = {104037},
  numpages = {15},
  year = {2018},
  month = {May},
  publisher = {American Physical Society},
  doi = {10.1103/PhysRevD.97.104037},
  url = {https://link.aps.org/doi/10.1103/PhysRevD.97.104037}
}

@article{Battista:2023nbody,
    author = {Battista, Emmanuele and De Falco, Vittorio and Usseglio, Davide},
    title = {First post-Newtonian N-body problem in Einstein–Cartan theory with the Weyssenhoff fluid: Lagrangian and first integrals},
    journal = {Eur. Phys. J. C},
    volume = {83},
    number = {2},
    pages = {112},
    year = {2023},
    doi = {10.1140/epjc/s10052-023-11256-9},
    eprint = {2301.08954},
    archivePrefix = {arXiv},
    primaryClass = {gr-qc}
}

@article{Berti:2015itd,
    author = {Berti, Emanuele and others},
    title = {Testing General Relativity with Present and Future Astrophysical Observations},
    journal = {Class. Quant. Grav.},
    volume = {32},
    pages = {243001},
    year = {2015},
    doi = {10.1088/0264-9381/32/24/243001},
    eprint = {1501.07274},
    archivePrefix = {arXiv},
    primaryClass = {gr-qc}
}

@article{Jusufi:2024aop,
    author = {Jusufi, Kimet and Ali, Ahmed Farag and Yasser, Abdelrahman and Inan, Nader and Ellithi, A. Y.},
    title = {Modified gravity/entropic gravity correspondence due to graviton mass},
    journal = {Annals of Physics},
    volume = {468},
    pages = {169717},
    year = {2024},
    doi = {10.1016/j.aop.2024.169717}
}

@article{Wagle2019,
    author = {Wagle, P. and Saffer, A. and Yunes, N.},
    title = {Polarization modes of gravitational waves in quadratic gravity},
    journal = {Phys. Rev. D},
    volume = {100},
    pages = {124007},
    year = {2019}
}

@article{Lu2020,
    author = {Lu, J. and Li, J. and Guo, H. and Zhuang, Z. and Zhao, X.},
    title = {Linearized physics and gravitational-waves polarizations in the Palatini formalism of GBD theory},
    journal = {Phys. Lett. B},
    volume = {811},
    pages = {135985},
    year = {2020}
}

@article{Moretti2019,
    author = {Moretti, F. and Bombacigno, F. and Montani, G.},
    title = {Gauge invariant formulation of metric f(R) gravity for gravitational waves},
    journal = {Phys. Rev. D},
    volume = {100},
    pages = {084014},
    year = {2019}
}

@article{Dong2024,
    author = {Dong, Y. Q. and Liu, Y. Q. and Liu, Y. X.},
    title = {Polarization modes of gravitational waves in generalized Proca theory},
    journal = {Phys. Rev. D},
    volume = {109},
    pages = {024014},
    year = {2024}
}

@article{Bamba2013,
    author = {Bamba, K. and Capozziello, S. and De Laurentis, M. and Nojiri, S. and Saez-Gomez, D.},
    title = {No further gravitational wave modes in f(T) gravity},
    journal = {Phys. Lett. B},
    volume = {727},
    pages = {194},
    year = {2013}
}

@article{Bahamonde2021,
    author = {Bahamonde, S. and Hohmann, M. and Caruana, M. and Dialektopoulos, K. F. and Gakis, V. and Levi Said, J. and Saridakis, E. N. and Sultana, J.},
    title = {Gravitational-wave propagation and polarizations in the teleparallel analog of Horndeski gravity},
    journal = {Phys. Rev. D},
    volume = {104},
    pages = {084082},
    year = {2021}
}

@article{Gong2018_Horava,
    author = {Gong, Y. and Hou, S. and Papantonopoulos, E. and Tzortzis, D.},
    title = {Gravitational waves and the polarizations in Horava gravity after GW170817},
    journal = {Phys. Rev. D},
    volume = {98},
    pages = {104017},
    year = {2018}
}

@article{Liang2022,
    author = {Liang, D. and Xu, R. and Lu, X. and Shao, L.},
    title = {Polarizations of Gravitational Waves in the Bumblebee Gravity Model},
    journal = {Phys. Rev. D},
    volume = {106},
    pages = {124019},
    year = {2022}
}

@article{Nojiri2020,
    author = {Nojiri, S. and Odintsov, S. D. and Oikonomou, V. K. and Popov, A. A.},
    title = {Propagation of gravitational waves in Chern-Simons axion F(R) gravity},
    journal = {Phys. Dark Univ.},
    volume = {28},
    pages = {100514},
    year = {2020}
}

@article{Eardley:1973zz,
  title = {Gravitational-Wave Observations as a Tool for Testing Relativistic Gravity},
  author = {Eardley, Douglas M. and Lee, David L. and Lightman, Alan P.},
  journal = {Phys. Rev. D},
  volume = {8},
  issue = {10},
  pages = {3308--3321},
  numpages = {0},
  year = {1973},
  month = {Nov},
  publisher = {American Physical Society},
  doi = {10.1103/PhysRevD.8.3308},
  url = {https://link.aps.org/doi/10.1103/PhysRevD.8.3308}
}

@article{Bernard:2022noq,
    author = {Bernard, Laura and Blanchet, Luc and Trestini, David},
    title = {Gravitational waves in scalar-tensor theory to one-and-a-half post-Newtonian order},
    eprint = {2201.10924},
    archivePrefix = {arXiv},
    primaryClass = {gr-qc},
    doi = {10.1088/1475-7516/2022/08/008},
    journal = {JCAP},
    volume = {08},
    pages = {008},
    year = {2022}
}

@article{Randall1999,
  title = {A Large Mass Hierarchy from a Small Extra Dimension},
  author = {Randall, Lisa and Sundrum, Raman},
  journal = {Phys. Rev. Lett.},
  volume = {83},
  pages = {3370},
  year = {1999},
  doi = {10.1103/PhysRevLett.83.3370}
}

@article{PhysRevLett.116.221101,
  title = {Tests of General Relativity with GW150914},
  author = {Abbott, B. P. and others},
  collaboration = {LIGO Scientific and Virgo Collaborations},
  journal = {Phys. Rev. Lett.},
  volume = {116},
  issue = {22},
  pages = {221101},
  numpages = {19},
  year = {2016},
  month = {May},
  publisher = {American Physical Society},
  doi = {10.1103/PhysRevLett.116.221101},
  url = {https://link.aps.org/doi/10.1103/PhysRevLett.116.221101}
}

@article{Will2014,
  author = {Will, Clifford M.},
  title = {The Confrontation between General Relativity and Experiment},
  journal = {Living Reviews in Relativity},
  year = {2014},
  volume = {17},
  pages = {4}
}

@article{deRham2014,
  author = {de Rham, Claudia},
  title = {Massive Gravity},
  journal = {Living Reviews in Relativity},
  volume = {17},
  pages = {7},
  year = {2014}
}

@article{GWTC1_2019,
  title = {GWTC-1: A Gravitational‑Wave Transient Catalog of Compact Binary Mergers Observed by LIGO and Virgo during the First and Second Observing Runs},
  author = {B. P. Abbott et al. (LIGO Scientific Collaboration and Virgo Collaboration)},
  journal = {Phys. Rev. X},
  volume = {9},
  pages = {031040},
  year = {2019}
}

@article{GWTC2_2021,
  title = {GWTC-2: Compact Binary Coalescences Observed by LIGO and Virgo during the First Half of the Third Observing Run},
  author = {Abbott, R. et al.},
  collaboration = {LIGO Scientific Collaboration and Virgo Collaboration},
  journal = {Phys. Rev. X},
  volume = {11},
  issue = {2},
  pages = {021053},
  numpages = {52},
  year = {2021},
  month = {Jun},
  publisher = {American Physical Society},
  doi = {10.1103/PhysRevX.11.021053},
  url = {https://link.aps.org/doi/10.1103/PhysRevX.11.021053}
}

@article{Abac:2024KAGRA,
  author        = {Abac, A. G. and others},
  collaboration = {LIGO Scientific, Virgo, and KAGRA},
  title         = {Ultralight vector dark matter search
                   using data from the {KAGRA O3GK} run},
  journal       = {Phys. Rev. D},
  volume        = {110},
  number        = {4},
  pages         = {042001},
  year          = {2024},
  doi           = {10.1103/PhysRevD.110.042001},
  eprint        = {2403.03004},
  archivePrefix = {arXiv},
  primaryClass  = {astro-ph.CO}
}

@article{Boccaletti:2026HVP,
  author  = {Boccaletti, A. and Borsanyi, Sz. and Cotellucci, A.
             and Davier, M. and Fodor, Z. and Frech, F.
             and G{\'e}rardin, A. and Giusti, D. and Kotov, A. Yu.
             and Lellouch, L. and Lippert, Th. and Lupo, A.
             and Malaescu, B. and Mutzel, S. and Portelli, A.
             and Risch, A. and Sj{\"o}, M. and Stokes, F.
             and Szabo, K. K. and Toth, B. C. and Wang, G. and Zhang, Z.},
  title   = {Hybrid calculation of hadronic vacuum polarization
             in muon {$g-2$} to 0.48\%},
  journal = {Nature},
  volume  = {653},
  pages   = {373--377},
  year    = {2026},
  doi     = {10.1038/s41586-026-10449-z}
}

@article{Blanchet2014,
  title = {Gravitational Radiation from Post-Newtonian Sources and Inspiralling Compact Binaries},
  author = {Luc Blanchet},
  journal = {Living Reviews in Relativity},
  volume = {17},
  pages = {2},
  year = {2014},
  doi = {10.12942/lrr-2014-2},
  url = {https://www.livingreviews.org/lrr-2014-2}
}

@article{LISAcollaboration2017,
  author  = {Amaro-Seoane, Pau and others},
  title   = {Astrophysics with the Laser Interferometer Space Antenna},
  journal = {Living Reviews in Relativity},
  volume  = {26},
  number  = {1},
  pages   = {2},
  year    = {2023},
  doi     = {10.1007/s41114-022-00041-y},
  eprint  = {2203.06016},
  archivePrefix = {arXiv},
  primaryClass  = {gr-qc}
}

@article{Liu2022_HigherDimGW,
  title = {Classification of Gravitational Waves in Higher‑dimensional Space‑time and Possibility of Observation},
  author = {Yu‑Qiang Liu and Yu‑Qi Dong and Yu‑Xiao Liu},
  journal = {European Physical Journal C},
  volume = {83},
  pages = {857},
  year = {2023},
  doi = {10.1140/epjc/s10052-023-11944-7},
  arXiv = {2206.15333}
}

@article{PhysRevD.112.084080,
  title = {Tests of general relativity with GWTC-3},
  author = {Abbott, R. and others},
collaboration = {The LIGO Scientific Collaboration, the Virgo Collaboration, and the KAGRA Collaboration},
  journal = {Phys. Rev. D},
  volume = {112},
  issue = {8},
  pages = {084080},
  numpages = {44},
  year = {2025},
  month = {Oct},
  publisher = {American Physical Society},
  doi = {10.1103/PhysRevD.112.084080},
  url = {https://link.aps.org/doi/10.1103/PhysRevD.112.084080}
}

@article{Jusufi2025AharonovBohm,
  author        = {Jusufi, Kimet and Yasser, Abdelrahman and Battista, Emmanuele and Inan, Nader},
  title         = {Signatures of modified gravity from the gravitational Aharonov--Bohm effect},
  journal       = {JCAP},
  volume        = {05},
  pages         = {089},
  year          = {2025},
  doi           = {10.1088/1475-7516/2025/05/089},
  eprint        = {2502.07613},
  archivePrefix = {arXiv},
  primaryClass  = {gr-qc}
}

@article{Jusufi2025KK,
  author       = {K. Jusufi and G. G. Luciano and A. Sheykhi and D. Samart},
  title        = {Dark Universe Inspired by the Kaluza--Klein Gravity and Impact on Primordial Gravitational Waves},
  journal      = {Journal of High Energy Astrophysics},
  volume       = {47},
  pages        = {100373},
  year         = {2025},
  eprint       = {2411.14176},
  archivePrefix= {arXiv},
  primaryClass = {gr-qc}
}

@article{Alexander2018,
  author       = {S. Alexander and E. McDonough and R. Sims and N. Yunes},
  title        = {Hidden-Sector Modifications to Gravitational Waves from Binary Inspirals},
  journal      = {Classical and Quantum Gravity},
  volume       = {35},
  number       = {23},
  pages        = {235012},
  year         = {2018},
  doi          = {10.1088/1361-6382/aaeb5c}
}

@book{Maggiore2008,
  author    = {Michele Maggiore},
  title     = {Gravitational Waves: Theory and Experiments},
  volume    = {1},
  publisher = {Oxford University Press},
  year      = {2008},
  address   = {Oxford}
}

@article{Inan2024,
  author       = {Nader Inan and Ahmed Farag Ali and Kimet Jusufi and Abdelrahman Yasser},
  title        = {Graviton mass due to dark energy as a superconducting medium--theoretical and phenomenological aspects},
  journal      = {Journal of Cosmology and Astroparticle Physics},
  volume       = {2024},
  number       = {08},
  pages        = {012},
  year         = {2024},
  doi          = {10.1088/1475-7516/2024/08/012}
}

@article{Kramer_2021,
   title={Strong-Field Gravity Tests with the Double Pulsar},
   volume={11},
   ISSN={2160-3308},
   url={http://dx.doi.org/10.1103/PhysRevX.11.041050},
   DOI={10.1103/physrevx.11.041050},
   number={4},
   journal={Physical Review X},
   publisher={American Physical Society (APS)},
   author={Kramer, M. and others},
   year={2021},
   month=dec 
}

@article{Aoyama:2020ynm,
    author = "Aoyama, T. and others",
    title = "{The anomalous magnetic moment of the muon in the Standard Model}",
    eprint = "2006.04822",
    archivePrefix = "arXiv",
    primaryClass = "hep-ph",
    doi = "10.1016/j.physrep.2020.07.006",
    journal = "Phys. Rept.",
    volume = "887",
    pages = "1--166",
    year = "2020"
}

@article{Caputo:2021,
    author = {Caputo, Andrea and Raffelt, Georg and Vitagliano, Edoardo},
    title = "{Muonic boson limits: Supernova redux}",
    journal = {Physical Review D},
    volume = {104},
    number = {4},
    pages = {043011},
    year = {2021},
    doi = {10.1103/PhysRevD.104.043011}
}

@book{Raffelt:1996wa,
    author = "Raffelt, Georg G.",
    title = "{Stars as laboratories for fundamental physics: The astrophysics of neutrinos, axions, and other weakly interacting particles}",
    isbn = "978-0-226-70272-8",
    publisher = "University of Chicago Press",
    address = "Chicago, USA",
    year = "1996"
}

@article{ArkaniHamed:1999dc,
    author = "Arkani-Hamed, Nima and Schmaltz, Martin",
    title = "{Hierarchies without symmetries from extra dimensions}",
    eprint = "hep-ph/9903417",
    archivePrefix = "arXiv",
    doi = "10.1103/PhysRevD.61.033005",
    journal = "Phys. Rev. D",
    volume = "61",
    pages = "033005",
    year = "2000"
}

@article{Muong-2:2006rrc,
    author = "Bennett, G. W. and others",
    collaboration = "Muon g-2",
    title = "{Final Report of the Muon E821 Anomalous Magnetic Moment Measurement at BNL}",
    doi = "10.1103/PhysRevD.73.072003",
    journal = "Phys. Rev. D",
    volume = "73",
    pages = "072003",
    year = "2006"
}

@article{Parker:2018vye,
    author = "Parker, R. H. and Yu, C. and Zhong, W. and Estey, B. and M{\"u}ller, H.",
    title = "{Measurement of the fine-structure constant as a test of the Standard Model}",
    doi = "10.1126/science.aap7706",
    journal = "Science",
    volume = "360",
    pages = "191",
    year = "2018"
}

@article{Morel:2020dww,
    author = "Morel, L. and Yao, Z. and Cl\'ement, P. and Guellati-Kh\'elifa, S.",
    title = "{Determination of the fine-structure constant with an accuracy of 81 parts per trillion}",
    doi = "10.1038/s41586-020-2964-7",
    journal = "Nature",
    volume = "588",
    number = "7836",
    pages = "61--65",
    year = "2020"
}

@article{Leveille:1977rc,
    author = "Leveille, J. P.",
    title = "{The Second Order Weak Correction to (g-2) of the Muon in Arbitrary Gauge Models}",
    doi = "10.1016/0550-3213(78)90051-2",
    journal = "Nucl. Phys. B",
    volume = "137",
    pages = "63--76",
    year = "1978"
}

@book{Kapusta:2006,
  author    = {Kapusta, Joseph I. and Gale, Charles},
  title     = {Finite-Temperature Field Theory: Principles and Applications},
  publisher = {Cambridge University Press},
  year      = {2006},
  address   = {Cambridge, England}
}

@article{Dolan:1974st,
  author  = {Dolan, L. and Jackiw, R.},
  title   = {Symmetry behavior at finite temperature},
  journal = {Phys. Rev. D},
  volume  = {9},
  pages   = {3320--3341},
  year    = {1974},
  doi     = {10.1103/PhysRevD.9.3320}
}

@article{Weinberg:1974hy,
  author  = {Weinberg, Steven},
  title   = {Gauge and Global Symmetries at High Temperature},
  journal = {Phys. Rev. D},
  volume  = {9},
  pages   = {3357--3378},
  year    = {1974},
  doi     = {10.1103/PhysRevD.9.3357}
}

@article{Miransky:2015ava,
  author  = {Miransky, V. A. and Shovkovy, I. A.},
  title   = {Quantum field theory in a magnetic field: From quantum chromodynamics to graphene and Dirac semimetals},
  journal = {Phys. Rept.},
  volume  = {576},
  pages   = {1--209},
  year    = {2015},
  eprint  = {1503.00732},
  archivePrefix = {arXiv},
  primaryClass = {hep-ph},
  doi     = {10.1016/j.physrep.2015.02.003}
}

@article{Gusynin:1994re,
  author  = {Gusynin, V. P. and Miransky, V. A. and Shovkovy, I. A.},
  title   = {Catalysis of dynamical flavor symmetry breaking by a magnetic field in 2+1 dimensions},
  journal = {Phys. Rev. Lett.},
  volume  = {73},
  pages   = {3499--3502},
  year    = {1994},
  doi     = {10.1103/PhysRevLett.73.3499}
}

@article{Elmfors:1994iw,
  author  = {Elmfors, P. and Persson, D. and Skagerstam, B. S.},
  title   = {Real time thermal propagators and the QED effective action for an external magnetic field},
  journal = {Astropart. Phys.},
  volume  = {3},
  pages   = {339--360},
  year    = {1995},
  doi     = {10.1016/0927-6505(94)00043-Q}
}

@article{Khoury:2003rn,
  author = {Khoury, Justin and Weltman, Amanda},
  title = {Chameleon cosmology},
  journal = {Phys. Rev. D},
  volume = {69},
  pages = {044026},
  year = {2004},
  doi = {10.1103/PhysRevD.69.044026}
}

@article{Khoury:2003aq,
  author = {Khoury, Justin and Weltman, Amanda},
  title = {Chameleon fields: Awaiting surprises for tests of gravity in space},
  journal = {Phys. Rev. Lett.},
  volume = {93},
  pages = {171104},
  year = {2004},
  doi = {10.1103/PhysRevLett.93.171104}
}

@article{Hinterbichler:2010es,
  author = {Hinterbichler, Kurt and Khoury, Justin},
  title = {Symmetron Fields: Screening Long-Range Forces Through Local Symmetry Restoration},
  journal = {Phys. Rev. Lett.},
  volume = {104},
  pages = {231301},
  year = {2010},
  doi = {10.1103/PhysRevLett.104.231301}
}

@article{Linde:1978px,
  author  = {Linde, A. D.},
  title   = {Phase Transitions in Gauge Theories and Cosmology},
  journal = {Rept. Prog. Phys.},
  volume  = {42},
  pages   = {389--437},
  year    = {1979},
  doi     = {10.1088/0034-4885/42/3/001}
}

@article{Arnold:1992rz,
  author  = {Arnold, P. B. and Espinosa, O.},
  title   = {The Effective potential and first order phase transitions: Beyond leading-order},
  journal = {Phys. Rev. D},
  volume  = {47},
  pages   = {3546--3562},
  year    = {1993},
  doi     = {10.1103/PhysRevD.47.3546}
}
\end{document}